\PassOptionsToPackage{prologue,usenames,dvipsnames,table}{xcolor}
\PassOptionsToPackage{bookmarks,unicode,colorlinks=true}{hyperref}

\documentclass[acmsmall,screen,nonacm]{acmart}
\makeatletter
\let\hyxmp@parse@acmart\relax
\newcommand{\arxiv@contactinfo}{%
  \begingroup
    \let\arxiv@contacthref\href
    \renewcommand{\href}[2]{\mbox{\arxiv@contacthref{##1}{##2}}}%
    \@mkauthorsaddresses
  \endgroup}
\authorsaddresses{\arxiv@contactinfo}
\makeatother

\floatstyle{ruled}
\newfloat{algorithm}{tbp}{loa}
\floatname{algorithm}{Algorithm}
\floatstyle{plain}

\AtBeginDocument{}

\usepackage{stmaryrd} 
\usepackage{tabularx} 
\usepackage{subcaption} 
\usepackage{tikz-cd} 
\usepackage{pgfplots} 
\pgfplotsset{compat=1.18}
\usetikzlibrary{arrows.meta,calc,shapes.geometric} 

\usepackage{booktabs}
\usepackage{multirow} 
\usepackage{tabularx}
\usepackage{array}
\usepackage{nicefrac}

\usepackage{thm-restate} 
\makeatletter
\@ifundefined{newcounteralias}{}{%
  \renewcommand\thmt@autorefsetup{%
    \@xa\def\csname\thmt@envname autorefname\@xa\endcsname\@xa{\thmt@thmname}%
  }%
}
\makeatother

\usepackage[capitalise]{cleveref}
\crefname{figure}{Fig.}{Figs.}
\Crefname{figure}{Fig.}{Figs.}
\Crefname{appendix}{Appx.}{Appx.}
\crefname{lemma}{Lem.}{Lem.}
\creflabelformat{lemma}{#2\textup{#1}#3}
\crefname{example}{Exmp.}{Exmp.}
\creflabelformat{example}{#2\textup{#1}#3}
\crefname{section}{Sect.}{Sect.}
\creflabelformat{section}{#2\textup{#1}#3}
\crefname{definition}{Def.}{Def.}
\creflabelformat{definition}{#2\textup{#1}#3}
\crefname{theorem}{Thm.}{Thm.}
\creflabelformat{theorem}{#2\textup{#1}#3}

\crefdefaultlabelformat{#2\textup{#1}#3}

\theoremstyle{plain}
\newtheorem*{thm*}{Theorem}
\newtheorem*{exmp*}{Example}
\newtheorem*{counterexmp*}{Counterexample}

\newtheoremstyle{ourstyle}{}{}{\itshape}{}{\bfseries}{.}{ }{\thmname{#1}\thmnumber{ #2}\thmnote{ (#3)}}
\theoremstyle{ourstyle}

\newtheorem{theorem}{Theorem}
\newtheorem{definition}[theorem]{Definition}
\newtheorem{lemma}[theorem]{Lemma}

\newtheoremstyle{exmpstyle}{}{}{}{}{\bfseries}{.}{ }{\thmname{#1}\thmnumber{ #2}\thmnote{ (#3)}}
\theoremstyle{exmpstyle}

\newtheorem{example}[theorem]{Example}

\newtheoremstyle{rmkstyle}{}{}{}{}{\bfseries}{.}{ }{\thmname{#1}\thmnote{ (#3)}}
\theoremstyle{rmkstyle}

\newcommand{\Naturals}{\mathbb N}
\newcommand{\Reals}{\mathbb R}
\newcommand{\Rationals}{\mathbb Q}
\newcommand{\CoeffField}{\mathbb K}
\newcommand{\nnreals}{\Reals_{\geq0}}
\newcommand{\ennreals}{\Reals^{\infty}_{\geq0}}
\newcommand{\fps}[2]{#1[[#2]]}
\newcommand{\polyring}[2]{#1[#2]}
\newcommand{\ratfield}[2]{#1(#2)}

\newcommand{\progvars}{\mathsf{Vars}}
\newcommand{\states}{S}
\newcommand{\statevars}{\mathbf X}
\newcommand{\inputvars}{\mathbf U}
\newcommand{\indets}{\mathbf Z}
\newcommand{\statevar}[1]{X_{#1}}
\newcommand{\inputvar}[1]{U_{#1}}
\newcommand{\params}{\boldsymbol\theta}
\newcommand{\zerovec}{\mathbf0}
\newcommand{\onesvec}{\mathbf1}
\newcommand{\oneseries}{\mathbf1}

\newcommand{\gf}[1]{F_{#1}}
\newcommand{\sem}[1]{\llbracket #1\rrbracket}
\newcommand{\liftsem}[1]{\widehat{\sem{#1}}}
\newcommand{\om}[2]{\operatorname{OM}_{#1}^{#2}}
\newcommand{\som}[1]{\Omega_{#1}}
\newcommand{\univinput}{\Delta}
\newcommand{\kernel}[1]{K_{#1}}
\newcommand{\loopstep}{T}
\newcommand{\liftloopstep}{\widehat{\loopstep}}

\newcommand{\symexec}[1]{\operatorname{Sym}_{#1}}
\newcommand{\symguard}[1]{\mathcal T_{#1}}

\NewDocumentCommand{\restrict}{s O{} m m}{%
  \IfBooleanTF{#1}{\left.#3\right|_{#4}}{#3#2\vert_{#4}}}
\NewDocumentCommand{\evalat}{s m m}{%
  \IfBooleanTF{#1}{\left.#2\right|_{#3}}{#2|_{#3}}}
\newcommand{\coeff}[2]{[#1]#2}
\newcommand{\mass}[2][]{#1\lvert#2#1\rvert}
\newcommand{\contract}{\rhd}
\newcommand{\hadamard}{\odot}
\newcommand{\coeffle}{\preceq}
\newcommand{\coeffge}{\succeq}
\DeclareMathOperator{\lfp}{lfp}
\newcommand{\subst}[3]{#1[#2/#3]}

\newcommand{\equivparams}[2]{\mathcal E(#1,#2)}
\newcommand{\synconstraints}[1]{\mathcal E_{#1}}
\newcommand{\syncondition}{\Phi_{\mathrm{syn}}}
\newcommand{\nonnegcondition}{\Phi_{\mathrm{pos}}}
\newcommand{\fmcondition}{\Phi_{\mathrm{fm}}}
\newcommand{\certcondition}{\Phi_{\mathrm{cert}}}
\newcommand{\feedbackgf}{\Phi}

\newcommand{\kw}[1]{\mathtt{#1}}
\newcommand{\pvar}[1]{\mathit{#1}}

\newcommand{\caseloop}[1]{L_{\mathrm{#1}}}
\newcommand{\caseprogramtitle}[2]{\textit{$\caseloop{#1}$: #2}}
\newcommand{\codeindent}{\hspace{0.7em}}

\newlength{\rqlabelwidth}
\newcommand{\researchquestion}[2]{%
  \par\smallskip\begingroup
  \settowidth{\rqlabelwidth}{\textbf{#1:}\enspace}%
  \hangindent=\rqlabelwidth\hangafter=1
  \noindent\makebox[\rqlabelwidth][l]{\textbf{#1:}\enspace}#2\par
  \endgroup}

\newcommand{\defeq}{{}\triangleq{}}
\newcommand{\ddefeq}{~{}\defeq{}~}
\newcommand{\eeq}{~{}={}~}
\newcommand{\dcoloneq}{~{}\mathrel{:=}{}~}

\def\triangleforqed{\hbox{$\lhd$}}
\makeatletter
\DeclareRobustCommand{\qedT}{%
	\ifmmode
	\eqno \def\@badmath{$$}
	\let\eqno\relax \let\leqno\relax \let\veqno\relax
	\hbox{\triangleforqed}%
	\else
	\leavevmode\unskip\penalty9999 \hbox{}\nobreak\hfill
	\quad\hbox{\triangleforqed}%
	\fi
}
\makeatother

\begin{document}
\title{Probabilistic Loop Kernels: Exact Inference and Equivalence}

\providecommand{\zjudepartment}{}
\providecommand{\fengdepartment}{}
\providecommand{\zhoudepartment}{}

\author{Bohan Ma}
\orcid{0009-0007-7036-997X}
\affiliation{%
  \zjudepartment
  \institution{Zhejiang University}
  \city{Hangzhou}
  \country{China}}
\email{bohanma@zju.edu.cn}

\author{Mingqi Yang}
\orcid{0009-0004-5304-6763}
\affiliation{%
  \zjudepartment
  \institution{Zhejiang University}
  \city{Hangzhou}
  \country{China}}
\email{mingqiyang@zju.edu.cn}

\author{Mingshuai Chen}
\correspondingauthor
\orcid{0000-0001-9663-7441}
\affiliation{%
  \zjudepartment
  \institution{Zhejiang University}
  \city{Hangzhou}
  \country{China}}
\email{m.chen@zju.edu.cn}

\author{Shenghua Feng}
\correspondingauthor
\orcid{0000-0002-5352-4954}
\affiliation{
  \fengdepartment
  \institution{Institute of Software, Chinese Academy of Sciences}
  \city{Beijing}
  \country{China}}
\email{fengshenghua@iscas.ac.cn}

\author{Li Zhou}
\correspondingauthor
\orcid{0000-0002-9868-8477}
\affiliation{
  \zhoudepartment
  \institution{Institute of Software, Chinese Academy of Sciences}
  \city{Beijing}
  \country{China}}
\email{zhouli@iscas.ac.cn}

\author{Jianwei Yin}
\orcid{0000-0003-4703-7348}
\affiliation{%
  \zjudepartment
  \institution{Zhejiang University}
  \city{Hangzhou}
  \country{China}}
\email{zjuyjw@zju.edu.cn}

\begin{abstract}
We present \emph{probabilistic loop kernels}, a compact symbolic representation of the input--output behavior of discrete probabilistic loops. By combining occupation measures with second-order generating functions, a single kernel encodes the loop's output distribution for \emph{every} initial state. This yields a unified approach to two central tasks: \emph{exact inference} under arbitrary input distributions and \emph{equivalence verification} of probabilistic loops on all inputs. We prove that rational kernels are \emph{strictly more expressive} than the loop-free specifications that existing generating-function methods use as equivalence witnesses. We develop a sound template-based method for synthesizing rational kernels. For inference, the kernels yield output distributions as \emph{D-finite series}, including nonrational distributions that arise even from rational inputs and rational kernels. For equivalence, they enable a \emph{fully automated} approach to verifying (parameterized) equivalence between probabilistic loops.
\end{abstract}



\maketitle

\setlength{\floatsep}{1\baselineskip}
\setlength{\textfloatsep}{1\baselineskip}
\setlength{\intextsep}{1\baselineskip}

\section{Introduction}
\label{sec:introduction}

Probabilistic programs~\cite{GordonHenzingerNoriRajamani2014,Kozen1981,DBLP:journals/corr/abs-1809-10756,saheb1978probabilistic} extend deterministic programs with stochastic operations such as random sampling, probabilistic choice, and conditioning on observations. Combined with ordinary control flow, these operations provide a common language for randomized algorithms and models of uncertain systems. They have been used to model communication protocols~\cite{BohnenkampStokHermannsVaandrager2003}, reason about cryptographic mechanisms~\cite{GordonHenzingerNoriRajamani2014}, and verify differential privacy~\cite{BartheGaboardiGregoireHsuStrub2016}. In statistics and machine learning, they support Bayesian modeling and inference~\cite{GehrMisailovicVechev2016}, with applications in scenario generation \cite{scenic-mlj22} as well as image interpretation and speech recognition~\cite{GordonHenzingerNoriRajamani2014}.

Whereas a deterministic program can be viewed as a state transformer mapping an input state to an output state, a probabilistic program acts as a \emph{distribution transformer} \`a la Kozen~\cite{Kozen1981}: it maps each distribution over initial states to a (sub)distribution over final states, with any missing mass accounting for nontermination. Two complementary tasks are central to reasoning about such programs: (I) \emph{Exact inference} computes the output distribution induced by a given input distribution, providing exact answers to quantitative queries~\cite{GehrMisailovicVechev2016,HoltzenVanDenBroeckMillstein2020,KlinkenbergBlumenthalChenHaaseKatoen2024,ZaiserMurawskiOng2023}, such as probabilities, expectations, moments, and concentrations. (II) \emph{Equivalence verification} asks whether two implementations produce the same output distribution for every initial distribution, a central concern of probabilistic refinement and relational verification~\cite{McIverMorgan2005,BartheGregoireHsuStrub2017,GregersenEtAl2024}. Both tasks thus concern the distribution transformer: exact inference evaluates it on a given input, whereas equivalence verification compares two transformers on all inputs. This calls for a symbolic representation of the transformer itself.

Kozen defines this transformer by induction on the program structure~\cite{Kozen1981}. In particular, a loop is interpreted as the least fixed point of a \emph{higher-order} functional on distribution transformers, whose fixed-point equation expresses that unrolling the loop once does not change its behavior. This definition, however, does not directly yield a symbolic representation: the unknown is an entire transformer rather than a single distribution, and its least fixed point is in general reached only in the limit of infinitely many unrollings. Semantics based on \emph{probability generating functions} (PGFs) \cite{klinkenberg2020generating,ChenKatoenKlinkenbergWinkler2022,ZaiserMurawskiOng2023,KlinkenbergBlumenthalChenHaaseKatoen2024} encode distributions with infinite support symbolically, but do not by themselves remove this difficulty, as loops still denote least fixed points over transformers. 
Unbounded loops thus remain a central obstacle to both exact inference and equivalence verification.



\paragraph{Exact inference.}
\citet{HaaseEtAl2026} address this obstacle with \emph{occupation measures}~\cite{Pitman_1977,DBLP:journals/siamcomp/SharirPH84}. For a given input distribution~$\mu$, the occupation measure records the expected number of visits to each state at the loop head; its restriction to exit states, i.e., states violating the loop guard, is the output distribution. Since the occupation measure is the least fixed point of an equation over measures, this replaces the higher-order fixed-point problem over distribution transformers with a lower-order one. Building on this characterization, they synthesize occupation measures from rational generating-function templates and certify exact outputs under suitable conditions on, e.g., finiteness. The simplification, however, comes with two limitations: (i) The fixed-point equation depends on~$\mu$: unlike Kozen's transformer, the synthesized occupation measure describes the loop's behavior on $\mu$ alone, so every new input distribution requires a new synthesis run; (ii) The rational templates restrict synthesis to rational occupation measures, and hence to rational outputs, even though occupation-measure semantics itself is not restricted to rational functions.

\paragraph{Equivalence verification.}
Relational techniques establish equivalence by constructing probabilistic couplings between the executions of two programs~\cite{BartheGregoireHsuStrub2017,GregersenEtAl2024}. Generating functions offer a symbolic alternative that compares output distributions directly. \citet{ChenKatoenKlinkenbergWinkler2022} introduce \emph{second-order PGFs} (SOPs), which encode all point-mass inputs in a single generating function. For the language of rectangular discrete probabilistic programs (ReDiP), they show that it is decidable whether a universally almost-surely terminating loop with a loop-free body is equivalent to a given \emph{loop-free specification}, i.e., a loop-free ReDiP program describing the intended behavior. \citet{KlinkenbergBlumenthalChenHaaseKatoen2024} extend this approach to conditioning and synthesize the parameters of user-supplied loop-free specifications, thereby enabling exact Bayesian inference for loopy programs. These methods can also establish the equivalence of two loops indirectly, by proving both equivalent to a common loop-free specification. This indirect approach, however, has two drawbacks: (i)~the user must still supply the structure of the specification, since parameter synthesis only determines its parameters; and (ii)~the approach fails for loops that admit no equivalent loop-free ReDiP program.

\smallskip
The following example illustrates the aforementioned limitations for both tasks.

\begin{figure}[t]
\centering
\captionsetup[subfigure]{font=footnotesize,skip=2pt}
\pgfmathsetlengthmacro{\fairraceplotwidth}{0.34\linewidth}
\pgfplotsset{fair race axis/.style={
    width=\fairraceplotwidth,
    height=2.7cm,
    font=\scriptsize,
    axis lines=box,
    xtick pos=left,
    ytick pos=left,
    tick align=inside,
    major tick length=2pt,
    axis line style={black,line width=0.4pt},
    tick style={black!45,line width=0.3pt},
    ticklabel style={text=black!65},
    xmin=-0.5, xmax=9.6,
    xtick={0,1,...,9},
    scaled y ticks=false,
    yticklabel style={/pgf/number format/fixed},
    label style={font=\scriptsize},
    xlabel style={yshift=3pt},
    grid=none,
    clip=false,
},fair race bars/.style={
    ybar,
    bar width=0.90,
    mark=none,
    draw=blue,
    fill=blue!20,
    line width=0.4pt,
}}
\begin{subfigure}[t]{0.3\linewidth}
\centering
\begin{minipage}[t][52.3pt][t]{\linewidth}\vspace{0pt}
\centering\footnotesize
$\begin{array}{@{}l@{}}
    \kw{while}\ (a>0\wedge b>0)\ \{\\
    \quad c := c+1;\\
    \quad\{a:=a-1\}\,[\nicefrac{1}{2}]\,\{b:=b-1\}\\
    \}
\end{array}$
\end{minipage}
\caption{fair game}
\label{fig:fair-race-program}
\end{subfigure}\hfill
\begin{subfigure}[t]{0.31\linewidth}
\centering
\begin{tikzpicture}[baseline=(current axis.north)]
\begin{axis}[
    fair race axis,
    ymin=-0.075, ymax=0.85,
    ytick={0,0.2,0.4,0.6,0.8},
    xlabel={$k$},
    ylabel={$\Pr(a,\!b=k)$},
]
\addplot+[fair race bars] coordinates {
    (1,{1/2}) (2,{1/4}) (3,{1/8})
    (4,{1/16}) (5,{1/32}) (6,{1/64})
    (7,{1/128}) (8,{1/256}) (9,{1/512})
};
\node[anchor=north east, fill=white, scale=0.8, inner sep=2pt]
    at (rel axis cs:0.98,0.98)
    {$\displaystyle \gf{\mu}=\frac{\statevar{a}\statevar{b}}{2-\statevar{a}\statevar{b}}$};
\end{axis}
\end{tikzpicture}
\caption{input distribution}
\label{fig:fair-race-input}
\end{subfigure}\hfill
\begin{subfigure}[t]{0.37\linewidth}
\centering
\begin{tikzpicture}[baseline=(current axis.north)]
\begin{axis}[
    fair race axis,
    ymin=-0.0375, ymax=0.425,
    ytick={0,0.1,0.2,0.3,0.4},
    xlabel={$k$},
    ylabel={$\Pr(c=k)$},
]
\addplot+[fair race bars] coordinates {
    (1,{1/4}) (3,{1/16}) (5,{3/128})
    (7,{5/512}) (9,{35/8192})
};
\node[anchor=north east, fill=white, inner sep=2pt,
      scale=0.8, transform shape, font=\scriptsize]
    at (rel axis cs:0.98,0.98)
    {
     \pdfliteral direct{q 0 G 0.06 w 2 Tr}%
     $\displaystyle F_c(\statevar{c})=\frac{\statevar{c}}{4\sqrt{1-\statevar{c}^2/2}}$%
     \pdfliteral direct{Q}};
\end{axis}
\end{tikzpicture}
\caption{output distribution of $c$ ($a=0,b=1)$}
\label{fig:fair-race-output}
\end{subfigure}
\caption{The fair game program and its input/output distributions.}
\label{fig:introduction-fair-race}
\Description{The Fair Game removes stones from two piles with equal probability and is shown alongside two bar charts.}
\end{figure}
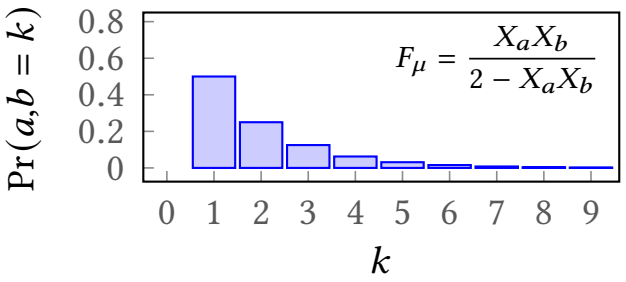
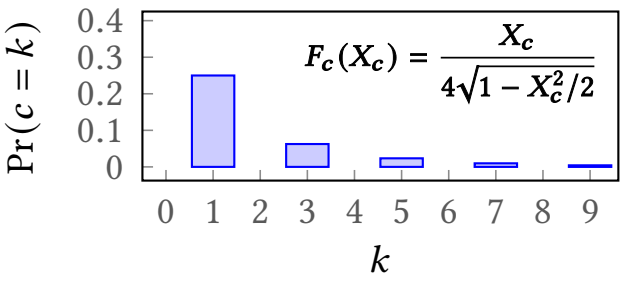

\begin{example}[Fair game]
Consider the program in \cref{fig:fair-race-program}, which models a simple fair game: In each round, a stone is removed from one of two piles, chosen with equal probability, until one pile becomes empty. A counter~$c$, initially zero, records the number of rounds. Suppose that the initial state is distributed according to the input PGF
\begin{align*}
    \gf{\mu}(\statevars) \eeq \frac{\statevar{a}\statevar{b}}{2-\statevar{a}\statevar{b}} \eeq \sum_{k\geq1}\frac{1}{2^k} \cdot \statevar{a}^k\statevar{b}^k\,,
\end{align*}%
where the formal indeterminates $\statevar{a}$ and $\statevar{b}$ correspond to $a$ and $b$, respectively. The two piles thus have equal, geometrically distributed sizes: the coefficient $2^{-k}$ of $\statevar{a}^k\statevar{b}^k$ is the probability of the initial state with $a=b=k$ and $c=0$ (\cref{fig:fair-race-input}). Although this input PGF is \emph{rational}, the output distribution of $c$, restricted to final states with $a=0$ and $b=1$, has the \emph{nonrational} PGF $\statevar{c}/(4\sqrt{1-\statevar{c}^2/2})$ (\cref{fig:fair-race-output}). Since restriction preserves rationality, the occupation measure for this input cannot be rational either; hence, synthesis based on rational templates~\cite{HaaseEtAl2026} cannot compute this output. Moreover, since loop-free ReDiP programs map rational input PGFs to rational output PGFs~\cite{ChenKatoenKlinkenbergWinkler2022}, the game has no equivalent loop-free ReDiP specification, so the SOP-based methods above cannot verify its equivalence to another loop.
\qedT
\end{example}

\begin{figure}[t]
\centering
\resizebox{\linewidth}{!}{%
\begingroup%
\definecolor{LKink}{HTML}{273746}%
\definecolor{LKmuted}{HTML}{74818A}%
\definecolor{LKline}{HTML}{A6B1B8}%
\definecolor{LKteal}{HTML}{2C887F}%
\definecolor{LKblue}{HTML}{487EAE}%
\definecolor{LKviolet}{HTML}{8064A6}%
\definecolor{LKorange}{HTML}{D69754}%
\definecolor{DistributionAxis}{HTML}{53616A}%
\definecolor{DistributionTick}{HTML}{8D979E}%
\definecolor{InputFill}{HTML}{79A5C1}%
\definecolor{InputEdge}{HTML}{487D9D}%
\definecolor{OutputFill}{HTML}{DEA774}%
\definecolor{OutputEdge}{HTML}{B77C44}%
\definecolor{LKsemanticsGroup}{HTML}{F1F5F4}%
\definecolor{LKapplicationsGroup}{HTML}{F4F4F7}%
\definecolor{LKsourcePanel}{HTML}{F7F2E9}%
\definecolor{LKkernelPanel}{HTML}{E2EFEB}%
\definecolor{LKinferencePanel}{HTML}{E5EFF6}%
\definecolor{LKequivalencePanel}{HTML}{EDE8F4}%

\def\LKKernelFormulaSize{10.2}%
\def\LKInferenceFormulaSize{8.8}%
\def\LKEquivalenceFormulaSize{8.8}%

\begin{tikzpicture}[
  x=1cm,y=1cm,
  line cap=butt,line join=miter,
  every node/.style={inner sep=0pt,outer sep=0pt,text=LKink},
  lk title/.style={font=\sffamily\bfseries\fontsize{10.5}{12}\selectfont},
  lk note/.style={font=\sffamily\fontsize{8.5}{10}\selectfont,text=LKmuted},
  lk group title/.style={font=\sffamily\bfseries\fontsize{9.6}{11.2}\selectfont,
    text=LKink},
  lk math/.style={font=\fontsize{12}{14}\selectfont},
  lk flow/.style={draw=LKmuted,line width=.80pt,
    sharp corners,line cap=butt,line join=miter,
    -{Stealth[length=1.9mm,width=1.3mm]}},
  lk edge/.style={draw=LKmuted,line width=.65pt,
    sharp corners,line cap=butt,line join=miter,
    -{Stealth[length=1.5mm,width=1.1mm]}},
  distribution axes/.style={
    draw=DistributionAxis,line width=.43pt,
    line cap=butt,line join=miter,
    -{Triangle[length=.64mm,width=.45mm]}},
  distribution ticks/.style={
    draw=DistributionTick,line width=.30pt,line cap=butt},
  pics/lk input distribution/.style={code={
    \path[use as bounding box] (-.025,-.035) rectangle (1.545,.905);
    \foreach \h [count=\i from 0] in {.39,.79,1.39,1.05,.61,.23}{
      \pgfmathsetmacro{\bx}{.14+.22*\i}
      \pgfmathsetmacro{\by}{.49*\h}
      \path[fill=InputFill,draw=InputEdge,line width=.34pt,line join=miter]
        (\bx,0)
        -- (\bx,{\by-.009})
        arc[start angle=180,end angle=90,radius=.009]
        -- ({\bx+.127},\by)
        arc[start angle=90,end angle=0,radius=.009]
        -- ({\bx+.136},0) -- cycle;
    }
    \foreach \i in {0,...,5}{
      \draw[distribution ticks]
        ({.208+.22*\i},0) -- ++(0,-.018);
    }
    \foreach \h in {.22,.44,.66}{
      \draw[distribution ticks] (0,\h) -- ++(-.019,0);
    }
    \draw[distribution axes] (0,0)--(1.52,0);
    \draw[distribution axes] (0,0)--(0,.875);
  }},
  pics/lk output distribution/.style={code={
    \path[use as bounding box] (-.025,-.035) rectangle (1.545,.905);
    \foreach \h [count=\i from 0] in {1.38,1.01,.73,.49,.30,.15}{
      \pgfmathsetmacro{\bx}{.14+.22*\i}
      \pgfmathsetmacro{\by}{.49*\h}
      \path[fill=OutputFill,draw=OutputEdge,line width=.34pt,line join=miter]
        (\bx,0)
        -- (\bx,{\by-.009})
        arc[start angle=180,end angle=90,radius=.009]
        -- ({\bx+.127},\by)
        arc[start angle=90,end angle=0,radius=.009]
        -- ({\bx+.136},0) -- cycle;
    }
    \foreach \i in {0,...,5}{
      \draw[distribution ticks]
        ({.208+.22*\i},0) -- ++(0,-.018);
    }
    \foreach \h in {.22,.44,.66}{
      \draw[distribution ticks] (0,\h) -- ++(-.019,0);
    }
    \draw[distribution axes] (0,0)--(1.52,0);
    \draw[distribution axes] (0,0)--(0,.875);
  }},
  pics/lk matrix/.style={code={
    \foreach \i/\j/\p in {
      0/0/75,1/0/28,2/0/46,
      0/1/22,1/1/68,2/1/36,
      0/2/48,1/2/34,2/2/82}{
      \path[fill=LKteal!\p!white,rounded corners=.35pt]
        (\i*.225,\j*.225) rectangle ++(.187,.187);
    }
    \draw[LKteal!70,line width=.5pt]
      (-.04,-.045)--(-.10,-.045)--(-.10,.682)--(-.04,.682)
      (.677,-.045)--(.737,-.045)--(.737,.682)--(.677,.682);
  }}
]
\path[use as bounding box] (-.24,.08) rectangle (16.55,5.55);

\path[fill=LKsemanticsGroup]
  (-.18,.22) rectangle (9.08,5.41);
\path[fill=LKapplicationsGroup]
  (9.86,.22) rectangle (16.38,5.41);

\node[lk group title] at (4.45,5.13) {Second-order occupation-measure semantics};
\node[lk group title] at (13.12,5.13) {Applications};

\path[fill=LKsourcePanel]
  (0,.35) rectangle (4.68,4.85);
\path[fill=LKkernelPanel]
  (5.32,.35) rectangle (8.86,4.85);
\path[fill=LKinferencePanel]
  (10.03,2.78) rectangle (16.20,4.85);
\path[fill=LKequivalencePanel]
  (10.03,.35) rectangle (16.20,2.42);

\node[lk title] at (1.27,4.46) {Loop $L$};
\node[diamond,aspect=1.4,draw=LKmuted,fill=white,
      minimum width=.62cm,minimum height=.46cm,
      line width=.7pt,lk math] (guard) at (1.26,3.73) {$\varphi$};
\node[draw=LKmuted,fill=LKline!10,rounded corners=2pt,
      minimum width=.88cm,minimum height=.48cm,
      line width=.7pt,lk math] (body) at (1.26,2.96) {$C$};
\draw[lk edge] (1.26,4.17)--(guard.north);
\draw[lk edge] (guard.south)--(body.north);
\draw[draw=LKmuted,line width=.65pt,line cap=round,line join=round,
      -{Stealth[length=1.5mm,width=1.1mm]}]
  (body.south)
  .. controls (1.22,2.48) and (.42,2.45) .. (.33,3.13)
  .. controls (.29,3.48) and (.53,3.70) .. (guard.west);
\draw[lk edge] (guard.east)--(2.08,3.73);
\fill[LKmuted] (2.16,3.73) circle (1.35pt);
\node[lk note,font=\fontsize{8}{9}\selectfont]
  at (1.91,4.00) {$\neg\varphi$};

\node[lk title] at (1.27,2.03) {All inputs $\Delta$};
\foreach \x/\y in {.77/.69,.61/.83,.45/.97}{
  \path[fill=white,draw=LKline,line width=.6pt,rounded corners=2pt]
    (\x,\y) rectangle ++(1.35,.72);
}
\begin{scope}[shift={(.62,1.12)}]
  \draw[distribution axes] (0,0)--(1.02,0);
  \draw[distribution axes] (0,0)--(0,.50);
  \draw[distribution ticks] (.56,0)--++(0,-.020);
  \draw[distribution ticks] (0,.37)--++(-.020,0);
  \path[fill=InputFill,draw=InputEdge,line width=.34pt,line join=miter]
    (.46,0)--(.46,.355)
    arc[start angle=180,end angle=90,radius=.012]
    --(.65,.367)
    arc[start angle=90,end angle=0,radius=.012]
    --(.662,0)--cycle;
\end{scope}

\draw[lk flow] (2.44,3.73)--(2.99,3.73)--(2.99,2.76)--(3.37,2.76);
\draw[lk flow] (2.44,1.33)--(2.99,1.33)--(2.99,2.44)--(3.37,2.44);
\node[font=\fontsize{15}{17}\selectfont] at (3.82,2.60) {$\som{L}$};
\node[lk note] at (3.82,2.05) {Occupation};
\draw[lk flow,draw=LKteal] (4.32,2.60)--(5.19,2.60);
\node[font=\fontsize{10}{12}\selectfont,text=LKteal]
  at (4.88,2.98) {$\restrict[\big]{}{\neg\varphi}$};

\node[lk title,text=LKteal,
      font=\sffamily\bfseries\fontsize{12}{14}\selectfont]
  at (7.09,4.43) {Loop kernel};
\node[font=\fontsize{\LKKernelFormulaSize}{12}\selectfont,text=LKteal]
  at (7.09,3.91) {$\kernel{L}(\inputvars,\statevars)$};
\node[lk note,text=LKteal,rotate=90] at (5.64,2.17) {inputs};

\begin{scope}[shift={(6.08,1.66)},scale=1.17]
  \foreach \i/\j/\p in {
    0/0/73,1/0/28,2/0/44,3/0/18,
    0/1/24,1/1/65,2/1/34,3/1/52,
    0/2/45,1/2/30,2/2/80,3/2/37}{
    \path[fill=LKteal!\p!white,rounded corners=.8pt]
      (\i*.42,\j*.42) rectangle ++(.355,.355);
  }
  \foreach \y in {.1775,.5975,1.0175}
    \node[text=LKteal,font=\fontsize{11}{11}\selectfont]
      at (1.91,\y) {$\cdots$};
  \foreach \x in {.1775,.5975,1.0175,1.4375}
    \node[text=LKteal,font=\fontsize{11}{11}\selectfont]
      at (\x,-.205) {$\vdots$};
  \node[text=LKteal,font=\fontsize{11}{11}\selectfont]
    at (1.88,-.17) {$\ddots$};
  \draw[LKteal!75,line width=.8pt]
    (-.07,-.44)--(-.19,-.44)--(-.19,1.265)--(-.07,1.265)
    (2.035,-.44)--(2.155,-.44)--(2.155,1.265)--(2.035,1.265);
\end{scope}
\node[lk note,text=LKteal] at (7.28,.91) {outputs};

\draw[LKteal,line width=.80pt] (8.86,2.60)--(9.34,2.60);
\draw[lk flow,draw=LKblue] (9.34,2.60) |- (9.93,3.77);
\draw[lk flow,draw=LKviolet] (9.34,2.60) |- (9.93,1.31);

\node[lk title,text=LKblue,anchor=west]
  at (10.38,4.46) {Exact inference};
\pic at (10.44,3.28) {lk input distribution};
\draw[lk flow,draw=LKblue!80] (12.02,3.76)--(12.54,3.76);
\pic at (12.83,3.44) {lk matrix};
\draw[lk flow,draw=LKblue!80] (13.75,3.76)--(14.37,3.76);
\pic at (14.45,3.28) {lk output distribution};
\node[font=\fontsize{\LKInferenceFormulaSize}{10.5}\selectfont]
  at (13.10,3.06) {$G=\gf{\mu}\contract \kernel{L}$};

\node[lk title,text=LKviolet,anchor=west]
  at (10.38,2.03) {Equivalence checking};
\pic at (11.23,.98) {lk matrix};
\pic at (14.33,.98) {lk matrix};
\node[text=LKviolet,font=\fontsize{21}{23}\selectfont]
  at (13.10,1.31) {$=$};
\node[font=\fontsize{\LKEquivalenceFormulaSize}{10.5}\selectfont,
      anchor=base] at (11.55,.58) {$L_1\equiv L_2$};
\node[font=\fontsize{\LKEquivalenceFormulaSize}{10.5}\selectfont,
      anchor=base] at (13.13,.58) {$\Longleftrightarrow$};
\node[font=\fontsize{\LKEquivalenceFormulaSize}{10.5}\selectfont,
      anchor=base] at (14.65,.58) {$\kernel{L_1}=\kernel{L_2}$};

\end{tikzpicture}%
\endgroup%
}
\caption{%
  Loop kernels connect occupation semantics to exact inference and equivalence
  checking. Restricting the second-order occupation measure $\som{L}$ to exit
  states gives $\kernel{L}$. Contracting a kernel with an input PGF yields the output
  PGF; equality of two kernels establishes equivalence for every initial state.}
\ifdefined\Description
  \Description{The second-order occupation measure semantics group contains a loop, all
    initial inputs, their occupation measure, and the resulting loop kernel.
    The applications group uses the kernel for exact inference and
    equivalence checking.}
\fi
\label{fig:loop-kernel-overview}
\end{figure}
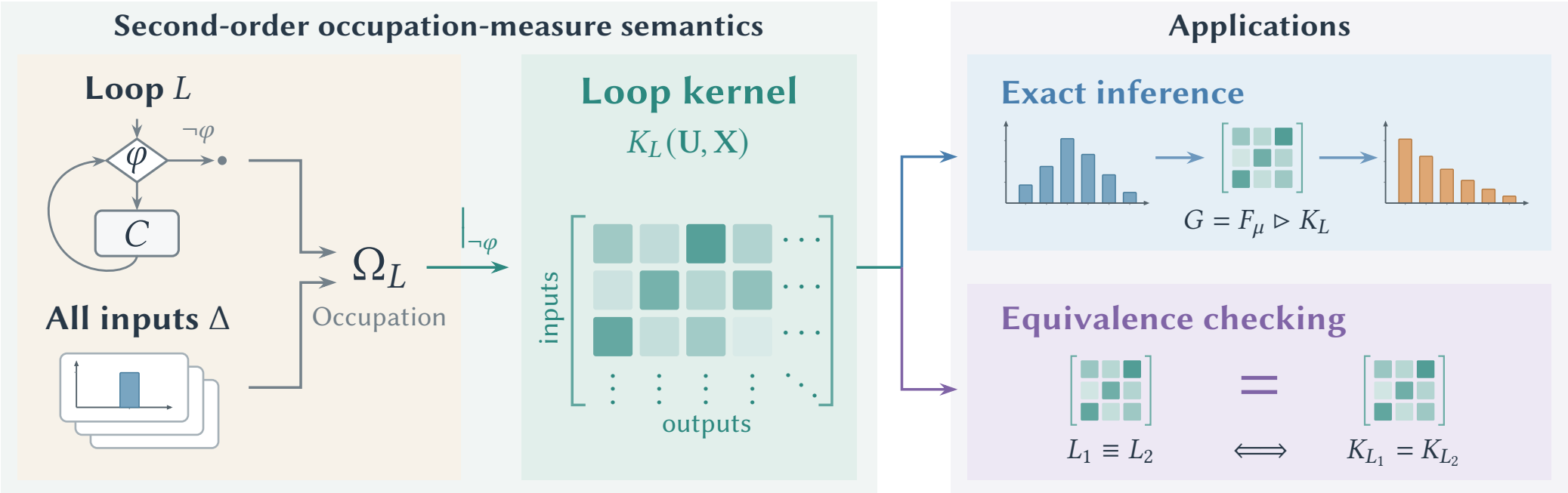

\vspace*{-.5\baselineskip}

\paragraph{Our approach.}
To overcome these limitations, we propose to \emph{marry SOPs with occupation measures}: We lift occupation measures to second order, so that a single measure tracks the visits from \emph{all} initial states simultaneously. Restricting this second-order measure to exit states yields a \emph{probabilistic loop kernel}---a compact symbolic representation of the loop's input--output behavior. This simple yet effective construction supports \emph{exact inference of nonrational output distributions}. Moreover, rational kernels provide a loop abstraction \emph{strictly more expressive than loop-free ReDiP specifications}, thus enabling automated equivalence proofs beyond that fragment. Turning this idea into a sound symbolic method poses two challenges: (C1) to synthesize loop kernels automatically and to certify that a candidate is indeed the least occupation fixed point for all inputs, even in the presence of symbolic parameters; and (C2) to compute exact outputs from a kernel when rationality is lost, as in the fair game, where both the kernel and the input are rational but the output is not.

In response to these challenges, we develop a framework for constructing loop kernels and using them for exact inference and equivalence verification, as outlined in \cref{fig:loop-kernel-overview}. The universal encoding $\univinput=\prod_{v}1/(1-\inputvar{v}\statevar{v})$ represents all point-mass inputs at once, where the fresh indeterminates $\inputvars=(\inputvar{v})_{v}$ mark the initial value of each program variable~$v$. Starting from~$\univinput$, we define a second-order occupation measure~$\som{L}$ whose restriction to exit states, the loop kernel~$\kernel{L}$, captures the loop's complete distribution transformer. To address Challenge~(C1), we extend the rational-template synthesis of \citet{HaaseEtAl2026} from a fixed input to~$\som{L}$, whose templates additionally involve~$\inputvars$, for ReDiP loops with loop-free bodies.
A universal certificate then establishes that a candidate is the least occupation fixed point; as a by-product, it proves universal positive almost-sure termination (UPAST), i.e., termination in finite expected time from every initial state. Applying this certificate requires showing that the candidate is nonnegative and has finite mass for every initial state. For nonnegativity, we generalize the structural tests of \citet{HaaseEtAl2026}; for finite mass, we show that this infinite family of checks reduces to a single \emph{univariate root condition}, which is decidable and admits an exact extension to symbolic parameters.

The resulting kernel~$\kernel{L}$ supports the two applications on the right of \cref{fig:loop-kernel-overview}. For exact inference, we define \emph{kernel contraction}~$\gf{\mu}\contract\kernel{L}$, which extracts from~$\kernel{L}$ the output distribution for a given input distribution~$\mu$ without reanalyzing the loop. To address Challenge~(C2), we propose to compute contractions within the class of \emph{D-finite} series, i.e., series satisfying finite systems of linear differential equations with polynomial coefficients. This class contains all rational series as well as many nonrational ones, such as the output of the fair game, and is closed under kernel contraction.
For equivalence verification, we characterize equivalence on all inputs by \emph{kernel equality}, which for synthesized rational kernels reduces to an identity of rational functions. This characterization extends to restricted inputs and partial observations, as well as to parameterized loops, for which it determines the parameter values under which two loops are equivalent.

\paragraph{\bf Contributions}
The main results of this paper are the following:
\begin{itemize}
    \item We introduce \emph{probabilistic loop kernels} via second-order occupation measures and prove that they agree with Kozen's semantics on every initial distribution. We further give a \emph{universal certificate} for the least occupation fixed point, which also establishes UPAST (\cref{sec:universal-loop-semantics}).

    \item We define \emph{kernel contraction}, which yields the exact output for every input distribution, and give a sound and complete procedure that, for effectively represented D-finite inputs and kernels, computes a finite differential system for the output together with exact initial coefficients determining it uniquely, even if it is \emph{nonrational} (\cref{sec:kernel-to-output-distributions}).

    \item We characterize loop equivalence by \emph{kernel equality} and prove that rational kernels are \emph{strictly more expressive} than loop-free ReDiP specifications. Combined with kernel synthesis, this yields---to the best of our knowledge---the first \emph{fully automated method for verifying (parameterized) equivalence between infinite-state probabilistic loops}
    (\cref{sec:verifying-loop-equivalence,sec:automatic-kernel-synthesis}).\footnote{The two loops need not be structurally aligned: unlike coupling-based approaches such as~\cite{AlbarghouthiHsu2018}, which synchronize the two loops at their heads, kernel equality relates only outputs, not iterations; see \cref{sec:related-work} for a detailed comparison.}

    \item We develop a sound \emph{template-based synthesis} of rational kernels for ReDiP loops with loop-free bodies. For nonnegative candidates, its certification decides finite mass for all initial states at once, exactly even for symbolic parameters (\cref{sec:automatic-kernel-synthesis}).
\end{itemize}

\section{An Overview Example}
\label{sec:overview}


We illustrate our approach on two implementations of a race between two counters. For each implementation, we synthesize and certify a loop kernel; we then compare the two kernels to establish equivalence and reuse the common kernel for exact inference. The example also shows that both tasks lie beyond the reach of existing generating-function methods.


\paragraph{An asymmetric race.}
Two counters $a, b \in \mathbb{N}$ race to zero while $c \in \mathbb{N}$ counts the attempts. Loop $L_1$ performs one attempt per iteration: it decrements $a$ with probability $1/2$, $b$ with probability $1/4$, and nothing otherwise, generalizing the fair game in \cref{fig:fair-race-program}. Loop $L_2$ skips the idle attempts by sampling the waiting time until the next decrement directly.

\begin{center}
    \small
    \begin{minipage}[t]{0.49\linewidth}
        \centering
        $\begin{array}[t]{@{}l@{}}
            L_1:\ \kw{while}\ (a>0\wedge b>0)\ \{\\
            \quad \quad \quad c:=c+1;\\
            \quad \quad \quad \{a:=a-1\}\,[1/2] \,\{\\
            \quad \quad \quad \{b:=b-1\}\,[1/2] \,\{\kw{skip}\}\,\}\
            \}
        \end{array}$
    \end{minipage}\hfill
    \begin{minipage}[t]{0.49\linewidth}
        \centering
        $\begin{array}[t]{@{}l@{}}
            L_2:\ \kw{while}\ (a>0\wedge b>0)\ \{\\
            \quad \quad \quad c\mathrel{+}=\kw{Geometric}(3/4)+1;\\
            \quad \quad \quad \{a:=a-1\}\,[2/3] \,\{b:=b-1\}\\
            \quad \quad \}
        \end{array}$
    \end{minipage}
\end{center}


\noindent Here $\{C_1\}\,[p]\,\{C_2\}$ executes $C_1$ with probability $p$ and $C_2$ otherwise, and $\mathrm{Geometric}(p)$ is the distribution on $\mathbb{N}$ with $\Pr(k) = p\,(1-p)^k$; all draws are independent.

\paragraph{From loops to kernels.} To capture a loop's behavior on all inputs at once, we tag every run with its initial state. For each variable $v \in \{a,b,c\}$, the input marker $U_v$ records its initial value and $X_v$ its current value. The \emph{universal input}
\[
\Delta \eeq \prod\nolimits_{v \in \{a,b,c\}} \frac{1}{1 - U_v X_v}
\eeq \sum\nolimits_{m,n,\ell \geq 0} (U_aX_a)^m\,(U_bX_b)^n\,(U_cX_c)^\ell
\]
contains one term for each initial state $(m,n,\ell)$, pairing its label $U_a^m U_b^n U_c^\ell$ with its point mass $X_a^m X_b^n X_c^\ell$. Since program statements act only on $\mathbf{X}$, the labels persist throughout execution. The \emph{second-order occupation measure} $\Omega_L$ records in the coefficient of $\mathbf{U}^\sigma \mathbf{X}^\tau$ the expected number of visits to $\tau$ at the loop head by runs starting in~$\sigma$. Restricting it to exit states, where $a = 0$ or $b = 0$, gives the \emph{loop kernel} $K_L$, whose $\mathbf{U}^\sigma$ coefficient is the output PGF from~$\sigma$ (\cref{sec:universal-loop-semantics}).

\paragraph{Synthesis and certification} The measure $\Omega_L$ is the least solution of the occupation equation, which places every initial state at the loop head and then applies one guarded iteration of the body. We solve this equation with rational templates. Because the body never modifies $\mathbf{U}$, we treat the input markers as constants in the coefficient field $\mathbb{R}(\mathbf{U})$, and symbolically executing one iteration reduces the equation to polynomial constraints on the template coefficients (\cref{sec:automatic-kernel-synthesis}). A solution, however, need not be the \emph{least} one: it may assign spurious mass to states from which the loop never terminates. Our universal certificate (\cref{thm:universal-certificate}) rules out such solutions: any nonnegative solution with finite mass for every initial state is the least fixed point, and it also shows that the loop terminates in finite expected time from every state. By \cref{thm:coefficientwise-finite-mass}, checking finite mass for all initial states at once reduces to a univariate root condition: after substituting $t$ for every $X_v$, the reduced denominator at $\mathbf{U} = \mathbf{0}$ must have no root in $(0,1]$. For both loops, this denominator is $4 - t$. The two occupation measures do differ, since $\Omega_{L_1}$ also counts idle visits such as $(1,1,1)$. These visits, however, occur only at guard states and thus vanish once we restrict to exit states.

\paragraph{Kernels decide equivalence} Both loops yield the same kernel
\begin{equation*}
\kernel{L} \eeq \frac{1-\inputvar{a}\inputvar{b}\statevar{a}\statevar{b} - \xi\,(r\inputvar{a} + s \inputvar{b}) + \xi\, \inputvar{a}\inputvar{b}\,(r \statevar{b} + s \statevar{a})}
{(1-\inputvar{a}\statevar{a})(1-\inputvar{b}\statevar{b})(1-\inputvar{c}\statevar{c})\bigl(1-\xi\,(r\inputvar{a} + s \inputvar{b})\bigr)}
\end{equation*}
where $\xi = 3\statevar{c}/(4 - \statevar{c})$, $r = 2/3$, and $s = 1/3$. The kernel mirrors the informal argument: $\xi$ is the PGF of $\mathrm{Geometric}(3/4) + 1$, the number of attempts per decrement, and $r$ and $s$ are the probabilities that a decrement hits $a$ or $b$. For instance, the coefficient of $\inputvar{a}\inputvar{b}$, which corresponds to the initial state $(1,1,0)$, is $\xi\,(r\statevar{b} + s\statevar{a})$: the race takes a $\xi$-distributed number of attempts and leaves $b = 1$ with probability $2/3$ or $a = 1$ with probability $1/3$. By \cref{thm:kernel-equivalence}, $K_{L_1} = K_{L_2}$ establishes $L_1 \equiv L_2$: equal coefficients give equal outputs from every initial state, and weighting these states extends the equality to every input distribution. In contrast, existing generating-function methods~\cite{ChenKatoenKlinkenbergWinkler2022,KlinkenbergBlumenthalChenHaaseKatoen2024} relate two loops only indirectly: they require a loop-free program equivalent to both, which serves as an intermediate link between them and, as we show below, does not exist for loop $L_1$ and $L_2$.

\paragraph{Kernels support inference} Now suppose the initial state is random: it is $(n,n,0)$ with probability $2^{-(n+1)}$, so its PGF, written in the input markers, is $F_\mu(\inputvars) = 1/(2 - \inputvar{a}\inputvar{b})$. Kernel contraction, denoted by $F_\mu \contract K_L$, weights the output PGF of each initial state by that state's probability and sums the results (\cref{sec:kernel-to-output-distributions}), without analyzing the loop again. The complete output PGF is 
\begin{equation*}
G(\statevar{a},\statevar{b},\statevar{c}) \eeq \gf{\mu}\contract \kernel{L}
\eeq \frac12+\frac{\statevar{c}A}{4D}
      \left(\frac{\statevar{a}}{A-\statevar{c}\statevar{a}}+\frac{2\statevar{b}}{A-2\statevar{c}\statevar{b}}\right)
\end{equation*}
where $A=4-\statevar{c}+D$ and $D=\sqrt{16-8\statevar{c}-3\statevar{c}^2}$, with $D = 4$ at $\statevar{c} = 0$. The constant $1/2$ accounts for the initial state $(0,0,0)$, which exits immediately; the other two terms describe exits with $b = 0$ and with $a = 0$, respectively. Although both the input and the kernel are rational, the output is not: restricting to exits with $a = 1$ and $b = 0$ gives the generating function $\statevar{c}/(4D)$ for $c$, and $D^2 = (4 + X_c)(4 - 3X_c)$ has two simple roots. Consequently, no rational occupation measure exists for this input, and the input-specific rational templates of \citet{HaaseEtAl2026} cannot capture it. \Cref{sec:kernel-to-output-distributions} represents such outputs as \emph{D-finite series}, each specified by a finite system of linear differential equations together with initial coefficients that single out the intended solution.

\paragraph{Beyond loop-free specifications}  This output also lies beyond existing methods based on generating functions. Input-specific rational templates~\cite{HaaseEtAl2026} cannot represent the occupation measure for this input, since its exit restriction would then be rational. Likewise, loop-free ReDiP programs map rational input PGFs to rational outputs~\cite{ChenKatoenKlinkenbergWinkler2022}, so neither loop has an equivalent loop-free ReDiP specification, as SOP-based equivalence checking requires~\cite{ChenKatoenKlinkenbergWinkler2022,KlinkenbergBlumenthalChenHaaseKatoen2024}. A single rational kernel nevertheless proves the equivalence and supports exact inference. Conversely, every loop with an equivalent loop-free ReDiP program has a rational kernel, so rational kernels are strictly more expressive than such specifications (\cref{thm:rational-kernel-expressiveness}).

\suppressfloats[t]

\section{Preliminaries}
\label{sec:preliminaries}


Throughout, we fix a finite set $\progvars = \{x_1, \ldots, x_d\}$ of program variables ranging over~$\Naturals$. A \emph{state} is a valuation $\sigma \in \states:=\Naturals^d$, and $\sigma[x \mapsto n]$ denotes the state that agrees with~$\sigma$ except that $x$ has value~$n$. Subtraction on~$\Naturals$ is truncated at zero, i.e. $m \mathbin{\dot{-}} n := \max(m - n, 0)$; we write $m - n$ when the context rules out a negative result.

\subsection{Generating Functions}
\label{sec:prelim-gf}

A \emph{generating function} (GF) encodes a sequence of numbers as the coefficients of a formal power series~\cite{Wilf2006}. To index coefficients by program states, we use one indeterminate per variable, $\statevars=(\statevar{1},\ldots,\statevar{d})$, and write $\statevars^\sigma=\prod_i \statevar{i}^{\sigma_i}$, where $\sigma_i$ is the value of~$x_i$ in~$\sigma$.
A GF over states then has the form
$
  F(\statevars)=\sum_{\sigma\in \states}f_\sigma\statevars^\sigma ,
$
and $\coeff{\statevars^\sigma}{F}=f_\sigma$ extracts the coefficient of~$\statevars^\sigma$.
Since indeterminates merely mark positions, GFs are formal objects whose manipulation requires no analytic convergence.
Series with real coefficients form the ring $\fps{\Reals}{\statevars}$ under coefficientwise addition and Cauchy product.


A \emph{subdistribution} is a map $\mu:\states\to\nnreals$ with $\sum_\sigma\mu(\sigma)\leq1$. Its \emph{probability generating function} (PGF) $\gf{\mu}(\statevars)=\sum_{\sigma\in \states}\mu(\sigma)\statevars^\sigma$~\cite{ChenKatoenKlinkenbergWinkler2022,KlinkenbergBlumenthalChenHaaseKatoen2024} records the probability of each state~$\sigma$ as the coefficient of~$\statevars^\sigma$; in particular, the point mass~$\delta_\sigma$ has PGF~$\statevars^\sigma$. PGFs can describe distributions with infinite support by finite expressions. For instance, the geometric distribution $\mu(n)=2^{-(n+1)}$ on $\Naturals$ has the PGF
\begin{equation*}
    \gf{\mu}(X) \eeq \nicefrac12+\nicefrac14X+\nicefrac18X^2+\cdots \eeq (2-X)^{-1}~,
\end{equation*}
whose coefficients $\coeff{X^n}{\gf{\mu}}=2^{-(n+1)}$ recover the individual probabilities. The \emph{mass} $\mass{F}:=\sum_\sigma\coeff{\statevars^\sigma}{F}=F(\onesvec)$ is the total weight of $F$; a PGF has mass at most one, with equality exactly for probability distributions. For a predicate $\varphi$, the \emph{restriction} $\restrict{F}{\varphi} := \sum_{\sigma \models \varphi} f_\sigma\, \statevars^\sigma$ keeps exactly the terms whose states satisfy~$\varphi$.
Finally, $F\coeffle H$ denotes the coefficientwise order, i.e., $[\statevars^\sigma]F \leq [\statevars^\sigma]H$ for all $\sigma \in S$.


\paragraph{Rational closed forms.}
We write $\polyring{\Reals}{\statevars}$ and $\ratfield{\Reals}{\statevars}$ for the ring of polynomials and the field of rational functions in $\statevars$. A \emph{rational closed form} is a quotient $R=P/Q$ of polynomials $P,Q\in\polyring{\Reals}{\statevars}$ with $Q(\zerovec)\neq0$. This condition makes $Q$ invertible in $\fps{\Reals}{\statevars}$, so $R$ represents a unique formal power series~$F$, namely the solution of $QF = P$, which is the expansion of~$R$ at the origin~\cite{Wilf2006}. Equalities between rational closed forms and series are always understood through this expansion, and a series is \emph{rational} if it admits a rational closed form. The geometric PGF above is rational; such closed forms allow infinite series to be manipulated symbolically through finite expressions.


\subsection{Probabilistic Programs and Occupation Measures}
\label{sec:prelim-pgcl}
\label{sec:prelim-om}

\paragraph{Syntax} We use a discrete pGCL-style language~\cite{McIverMorgan2005} with assignments, sampling, probabilistic choice, conditionals, and loops, as listed in \cref{tab:pgcl-semantics}. Here $E:\states\to\Naturals$ is an arithmetic expression, $\varphi$ a predicate, and $p\in[0,1]$. The sampling statement draws a new value of $x$ from a probability distribution $\mathcal D_\sigma$ on $\Naturals$ that may depend on the current state $\sigma$; $\{C_1\}\,[p]\,\{C_2\}$ executes $C_1$ with probability $p$ and $C_2$ otherwise.

\paragraph{Semantics} Occupation measures count expected visits to states, and these counts may exceed one or even be infinite. We therefore work over the extended nonnegative reals $\ennreals := \nnreals \cup \{\infty\}$, with the convention $0 \cdot \infty = 0$, and identify each nonnegative measure with its generating series in $\fps{\ennreals}{\statevars}$. Ordered coefficientwise by $\coeffle$, this set
is a complete lattice. With coefficientwise sums and the Cauchy product, $\fps{\ennreals}{\statevars}$ is also a complete semiring. Mass, restriction, and marginalization are defined as before. \cref{tab:pgcl-semantics} gives the transformers $\sem{C}$ on this domain, following the occupation-measure semantics of~\cite{HaaseEtAl2026}. These transformers are additive, homogeneous with respect to finite nonnegative scalars, and preserve suprema of increasing chains~\cite{HaaseEtAl2026}. Consequently, every input decomposes into point masses:
\begin{equation}
    \sem{C}(\gf{\mu})
    \eeq\sum\nolimits_{\sigma\in \states}\mu(\sigma)\,\sem{C}(\statevars^\sigma)\,,
    \label{eq:dirac-decomposition}
\end{equation}
where the sum is understood coefficientwise, as the supremum of its finite partial sums. For finite-mass $F$, we have $\mass{\sem{C}(F)}\leq\mass{F}$, with equality if $C$ is loop-free. For a subdistribution input $\mu$, the deficit $\mass{\gf{\mu}}-\mass{\sem{C}(\gf{\mu})}$ is the probability of nontermination. We write $\sem{C}(\mu)$ for the subdistribution whose PGF is $\sem{C}(\gf{\mu})$. On subdistributions, $\sem{C}$ agrees with the standard distribution-transformer semantics~\cite[Theorem~2]{HaaseEtAl2026}.


\begin{table}[t]
    \centering
    \footnotesize
    \setlength{\tabcolsep}{4pt}
    \renewcommand{\arraystretch}{1.2}
    \caption{Program constructs and their semantics on $F\in\fps{\ennreals}{\statevars}$, where $f_\sigma=\coeff{\statevars^\sigma}{F}$.}
    \label{tab:pgcl-semantics}
    \begin{tabularx}{0.8\textwidth}{@{}>{\centering\arraybackslash}p{0.30\textwidth}>{\centering\arraybackslash}X@{}}
        \toprule
        Program $C$ & Semantics $\sem{C}(F)$ \\
        \midrule
        $\kw{skip}$
            & $F$ \\
        $x:=E$
            & $\sum_{\sigma}f_\sigma\,\statevars^{\sigma[x\mapsto E(\sigma)]}$ \\
        $x\sim\mathcal D$
            & $\sum_{\sigma,n}f_\sigma\,\mathcal D_\sigma(n)\,\statevars^{\sigma[x\mapsto n]}$ \\
        $C_1;C_2$
            & $\sem{C_2}\!\left(\sem{C_1}(F)\right)$ \\
        $\{C_1\}\,[p]\,\{C_2\}$
            & $p\,\sem{C_1}(F)+(1-p)\,\sem{C_2}(F)$ \\
        $\kw{if}\ (\varphi)\ \{C_1\}\ \kw{else}\ \{C_2\}$
            & $\sem{C_1}(\restrict{F}{\varphi})+\sem{C_2}(\restrict{F}{\neg\varphi})$ \\
        $\kw{while}\ (\varphi)\ \{C\}$
            & $\restrict*{\lfp_H\bigl(F+\sem{C}(\restrict{H}{\varphi})\bigr)}{\neg\varphi}$ \\
        \bottomrule
    \end{tabularx}
\end{table}


Consider a loop $L=\kw{while}(\varphi)\{C\}$ and an input $F$. Its \emph{occupation measure} records visits to the loop head. With $\loopstep(H)=\sem{C}(\restrict{H}{\varphi})$ denoting one guarded iteration, we define
\begin{equation}
    \om{L}{F}
    \dcoloneq \lfp\nolimits_H\bigl(F+\loopstep(H)\bigr)
    \eeq \sum\nolimits_{n\geq0}\loopstep^n(F)\,,
    \label{eq:occupation-measure}
\end{equation}
where the least fixed point is taken with respect to $\preceq$, and the sum arises from Kleene iteration from zero since $\loopstep$ preserves suprema of increasing chains. For a subdistribution input, $\coeff{\statevars^\tau}{\loopstep^n(F)}$ is the probability of being at $\tau$ at the loop head after $n$ completed iterations. Hence $\coeff{\statevars^\tau}{\om{L}{F}}$ is the expected number of visits to $\tau$, including initial and exit visits. Since exit states are visited exactly once upon termination, we obtain $\sem{L}(F)=\restrict{\om{L}{F}}{\neg\varphi}$, matching the loop rule of \cref{tab:pgcl-semantics}.

For example, from initial state $n$, the loop $L=\kw{while}(x>0)\{x:=x-1\}$ visits each $j\leq n$ once. Under the geometric input $F(X)=1/(2-X)$, state $j$ is therefore visited $\sum_{n\geq j}2^{-(n+1)}=2^{-j}$ times in expectation, so $\om{L}{F}(X)=2/(2-X)$. Its mass~$2$ is the expected number of loop-head visits, whereas the output $\sem{L}(F)=1$ is the point mass at $x=0$.

\section{Probabilistic Loop Kernels}
\label{sec:universal-loop-semantics}

\cref{sec:prelim-om} characterizes a loop's output through its occupation measure for a fixed input. To compare loops on all inputs, or to reuse a loop's semantics across inputs, we need a characterization that does not depend on a particular input. In this section, we capture the occupation measures from all initial states in a single object and restrict it to exit states, obtaining a \emph{loop kernel}.


\subsection{Encoding All Initial Distributions}
\label{sec:universal-inputs}


We adopt the second-order PGFs (SOPs) of \cite{ChenKatoenKlinkenbergWinkler2022}, which use a second set of indeterminates to index a family of PGFs. Let $\inputvars=(\inputvar{1},\ldots,\inputvar{d})$ be fresh \emph{input markers}, one per program variable. For $x=x_j\in\progvars$, we write $\inputvar{x} = \inputvar{j}$ and $\statevar{x} = \statevar{j}$. The \emph{universal input} is the Dirac-input SOP of \cite{ChenKatoenKlinkenbergWinkler2022}:
\begin{equation}
    \univinput(\inputvars,\statevars)
    \eeq \sum\nolimits_{\sigma\in \states}\inputvars^{\sigma}\statevars^{\sigma}
    \eeq \prod\nolimits_{j=1}^{d}\frac{1}{1-\inputvar{j}\statevar{j}}~.
    \label{eq:universal-input}
\end{equation}
Each coefficient $\coeff{\inputvars^{\sigma}}{\univinput}=\statevars^{\sigma}$ is the PGF of the point mass at $\sigma$. During execution, $\inputvars$ retains this initial-state label while $\statevars$ tracks the current state.


More generally, we read each series $H\in\fps{\ennreals}{\inputvars,\statevars}$ as a family of measures indexed by initial states. We write $H=\sum_{\sigma\in\states}\inputvars^{\sigma}H_\sigma$, where $H_\sigma=\coeff{\inputvars^{\sigma}}{H}\in\fps{\ennreals}{\statevars}$. In an SOP, these coefficients are PGFs of subdistributions. Here, $H_\sigma$ may have mass greater than one and even infinite coefficients; the extended nonnegative reals of \cref{sec:prelim-om} accommodate both.



For a program $C$, the \emph{lifted transformer} $\liftsem{C}$ acts on each input coefficient separately:
\begin{equation}
    \coeff{\inputvars^{\sigma}}{\liftsem{C}(H)}
    \eeq \sem{C}\bigl(\coeff{\inputvars^{\sigma}}{H}\bigr)~.
    \label{eq:lifted-transformer}
\end{equation}
Restriction acts likewise: $\coeff{\inputvars^{\sigma}}{(\restrict{H}{\varphi})}=\restrict{(\coeff{\inputvars^{\sigma}}{H})}{\varphi}$. Both operations thus leave the input labels unchanged. They inherit additivity, homogeneity, and preservation of increasing suprema from \cref{sec:prelim-pgcl}. Consequently, the labels persist through any number of loop iterations.


\subsection{Second-Order Occupation Measures}
\label{sec:second-order-om}


Consider a loop $L=\kw{while}(\varphi)\{C\}$, and let $\liftloopstep(H)=\liftsem{C}(\restrict{H}{\varphi})$ denote the lifted guarded iteration. The \emph{second-order occupation measure} of $L$ is
\begin{equation}
    \som{L}
    \ddefeq \lfp\nolimits_{H}\bigl(\univinput+\liftloopstep(H)\bigr)
    \eeq \sum\nolimits_{n\geq0}\liftloopstep^{n}(\univinput)~.
    \label{eq:second-order-om}
\end{equation}
The first summand places every initial state at the loop head, and the second applies one loop iteration to the visits in guard states. As in \cref{sec:prelim-om}, the least fixed point is taken with respect to $\preceq$, and the sum is the supremum of its Kleene iterates from zero.


\begin{restatable}[Coefficientwise occupation semantics]{theorem}{restateCoefficientwiseOccupation}
\label{thm:second-order-om}
For every initial state $\sigma\in \states$,
\begin{equation*}
    \coeff{\inputvars^{\sigma}}{\som{L}}
    \eeq \om{L}{\statevars^\sigma}~.
\end{equation*}
\end{restatable}


\cref{thm:second-order-om} transfers the fixed-input occupation semantics to all initial states simultaneously. It assumes no termination property. If the expected number of visits to some loop-head state from $\sigma$ is infinite, the corresponding coefficient of $\som{L}$ is simply $\infty$.

\subsection{Loop Kernels}
\label{sec:universal-kernels}
The second-order occupation measure counts visits to both guard states and exit states. Keeping only the exit visits yields the loop's output from every initial state.

\begin{definition}[Loop kernel]
\label{def:loop-kernel}
The \emph{loop kernel} of $L$ is $\kernel{L}:=\restrict{\som{L}}{\neg\varphi}$.
\end{definition}

\begin{restatable}[Kernel adequacy]{theorem}{restateKernelAdequacy}
\label{thm:kernel-adequacy}
For every initial state $\sigma\in \states$, the coefficient of $\inputvars^{\sigma}$ in the loop kernel is the output PGF of $L$ from $\sigma$:
\begin{equation*}
    \coeff{\inputvars^{\sigma}}{\kernel{L}}
    \eeq \sem{L}(\statevars^\sigma)~.
\end{equation*}
In particular, its mass is the probability that $L$ terminates from $\sigma$.
\end{restatable}

Kernels can also be formed with some initial values fixed. For $J\subseteq\progvars$ and $\mathbf{r}\in\Naturals^{J}$, write $\inputvars_J^{\mathbf{r}}:=\prod_{x\in J}\inputvar{x}^{r_x}$, and define $\statevars_J^{\mathbf{r}}$ analogously. The coefficient $\coeff{\inputvars_J^{\mathbf{r}}}{\kernel{L}}$ is then a kernel over the remaining inputs, whose input indeterminates stay free. The lifted operations act coefficientwise, so this kernel can also be computed directly. We may obtain the distribution upon termination by replacing $\univinput$ in \cref{eq:second-order-om} with $\coeff{\inputvars_J^{\mathbf{r}}}{\univinput}=\statevars_J^{\mathbf{r}}\prod_{x\in\progvars\setminus J}(1-\inputvar{x}\statevar{x})^{-1}$ and restricting the resulting least fixed point to $\neg\varphi$. The variables in $J$ are fixed only initially; they remain part of the program state and may change during execution.


\begin{example}[Fixing an initial variable]
\label{ex:restricted-kernel}
Consider a program with variables $a,b,c$ and the loop $L:=\kw{while}(a>0)\{\ (\{a:=0\}\,[p] \,\{a:=a+1\});\ b:=b+1\ \}$, where $p\in[0,1]$ and $c$ is unchanged. Fix the initial value $a=1$ while $b,c$ range over $\Naturals$. The corresponding input encoding and kernel are
\begin{equation*}
    \coeff{\inputvar{a}}{\univinput} \eeq \frac{\statevar{a}}{(1-\inputvar{b}\statevar{b})(1-\inputvar{c}\statevar{c})}\,,
    \qquad
    \coeff{\inputvar{a}}{\kernel{L}} \eeq \frac{p\statevar{b}}{(1-(1-p)\statevar{b})(1-\inputvar{b}\statevar{b})(1-\inputvar{c}\statevar{c})}~.
\end{equation*}
For each initial state $(1,m,n)$, the final state $(0,m+1+j,n)$ has probability $p(1-p)^j$ for $j\geq0$. If $p=0$, the loop diverges and $\coeff{\inputvar{a}}{\kernel{L}}=0$. \qedT
\end{example}

\subsection{Certifying the Least Fixed Point}
\label{sec:universal-certificate}

The least fixed point in \cref{eq:second-order-om} need not be the only nonnegative solution. Consider $L=\kw{while}(x>0)\{\kw{skip}\}$, whose runs from $x\geq1$ never leave the loop. Since $\loopstep(cX)=cX$, the series $\som{L}+cX$ is a fixed point for every $c\geq0$. \citet{HaaseEtAl2026} give three sufficient conditions under which an occupation superinvariant yields the exact output distribution for a given input. We lift this certificate to second-order occupation measures and obtain two stronger guarantees: exactness of the entire occupation measure, and \emph{universal positive almost-sure termination} (UPAST), i.e., a finite expected number of loop-head visits from every initial state.


\begin{samepage}
\begin{restatable}[Universal least-fixed-point certificate]{theorem}{restateUniversalCertificate}
\label{thm:universal-certificate}
Let $L=\kw{while}(\varphi)\{C\}$, where $C$ is loop-free. Suppose $R\in\fps{\ennreals}{\inputvars,\statevars}$ satisfies the following conditions:
\begin{enumerate}
    \item $R$ is an occupation superinvariant:
    $\univinput+\liftsem{C}(\restrict{R}{\varphi})\coeffle R$.
    \item Every input coefficient has finite mass:
    $\mass[\big]{\coeff{\inputvars^{\sigma}}{R}}<\infty$ for every $\sigma\in \states$.
    \item Every input coefficient has unit exit mass:
    $\mass[\big]{\coeff{\inputvars^{\sigma}}{(\restrict{R}{\neg\varphi})}}=1$ for every $\sigma\in \states$.
\end{enumerate}
Then $R=\som{L}$ and, in particular, $\restrict{R}{\neg\varphi}=\kernel{L}$. Moreover, Conditions~1 and~2 alone imply that $L$ is UPAST, and under these two conditions, Condition~3 holds if and only if Condition~1 holds with equality.
\end{restatable}
\end{samepage}

Unlike the fixed-input certificate of~\cite{HaaseEtAl2026}, \cref{thm:universal-certificate} identifies $\som{L}$ itself, not only its exit restriction. For a fixed input, a certified candidate may still carry spurious mass on nonterminating states unreachable from that input. Requiring finite mass from every initial state forces termination everywhere and thus rules out such mass. When only some initial variables are fixed, the conditions still certify the exit kernel but need not identify the least occupation measure. Since Condition~1 gives $\som{L}\coeffle R$ by Park induction, Condition~2 bounds the expected loop-head visits from every initial state, strengthening the fixed-input PAST guarantee to UPAST.

\section{From Loop Kernels to Output Distributions}
\label{sec:kernel-to-output-distributions}


A loop kernel records the output of a loop from every initial state. Exact inference, however, starts from a \emph{distribution} over initial states. This section shows how to obtain the corresponding output from the kernel alone, without analyzing the loop again. \cref{sec:kernel-contraction} defines this operation, \emph{kernel contraction}, and proves that it agrees with the distribution-transformer semantics. Section 5.2 then shows how to compute contractions exactly from finite symbolic representations, supporting inputs with infinite support and allowing both input and output PGFs to be nonrational.

\subsection{Kernel Contraction}
\label{sec:kernel-contraction}


Let $\mu$ be an input subdistribution on $\states$. To align its probabilities with the input labels of the kernel, we write its PGF in the input markers, $\gf{\mu}(\inputvars)=\sum_{\sigma\in \states}\mu(\sigma)\inputvars^{\sigma}$, and $\gf{\mu}(\statevars)$ denotes the same series in the state indeterminates. Write the loop kernel as $\kernel{L}(\inputvars,\statevars)=\sum_{\sigma,\tau\in \states}k_{\sigma,\tau}\inputvars^{\sigma}\statevars^{\tau}$. By \cref{thm:kernel-adequacy}, $k_{\sigma,\tau}$ is the probability that $L$ terminates in $\tau$ from $\sigma$. The output under $\mu$ is therefore obtained by weighting the output from each initial state $\sigma$ by $\mu(\sigma)$ and summing over $\sigma$.

\begin{definition}[Kernel contraction]
\label{def:kernel-contraction}
The \emph{contraction} of the input PGF $\gf{\mu}$ with $\kernel{L}$ is the following nonnegative sum:
\begin{equation}
    \gf{\mu}\contract \kernel{L}
    \dcoloneq \sum\nolimits_{\sigma\in \states}
       \bigl(\coeff{\inputvars^{\sigma}}{\gf{\mu}}\bigr)
       \bigl(\coeff{\inputvars^{\sigma}}{\kernel{L}}\bigr)
    \eeq \sum\nolimits_{\tau\in \states}\left(\sum\nolimits_{\sigma\in \states}
        \mu(\sigma)k_{\sigma,\tau}\right)\statevars^{\tau}~,
    \label{eq:kernel-contraction}
\end{equation}
\end{definition}

In probabilistic terms, contraction composes the input subdistribution $\mu$ with the substochastic transition kernel $(k_{\sigma,\tau})_{\sigma,\tau\in\states}$ of the loop.

\begin{restatable}[Correctness of kernel contraction]{theorem}{restateKernelContractionCorrectness}
\label{thm:kernel-contraction}
For every loop $L$ and every input subdistribution $\mu$, the contraction $\gf{\mu}\contract \kernel{L}$ is well-defined and
\begin{equation}
    \gf{\mu}\contract \kernel{L}
    \eeq \sem{L}(\gf{\mu}(\statevars))~.
    \label{eq:kernel-contraction-correctness}
\end{equation}
\end{restatable}


\cref{thm:kernel-contraction} decouples loop analysis from inference: a kernel is synthesized and certified once, then contracted with any number of inputs.


For symbolic computation, we separate the two steps in \cref{eq:kernel-contraction}: pairing each coefficient of $\gf{\mu}$ with the coefficient of $\kernel{L}$ that carries the same input label, and summing over the labels. For series $A(\inputvars)$ and $B(\inputvars,\statevars)$, the \emph{partial Hadamard product} in $\inputvars$ performs the pairing:
\begin{equation*}
    A\hadamard_{\inputvars}B
    \dcoloneq \sum\nolimits_{\sigma\in \states}
        (\coeff{\inputvars^{\sigma}}{A})(\coeff{\inputvars^{\sigma}}{B})
        \inputvars^{\sigma}~.
\end{equation*}
The product keeps the matched input labels, and evaluating at $\inputvars=\onesvec$ sums them out:
\begin{equation}
    \gf{\mu}\contract \kernel{L}
    \eeq \evalat*{(\gf{\mu}\hadamard_{\inputvars}\kernel{L})}{\inputvars=\onesvec}~.
    \label{eq:kernel-partial-hadamard}
\end{equation}
For infinite-support inputs, evaluation at $\inputvars=\onesvec$ is understood coefficientwise in $\statevars$. Note that \cref{eq:kernel-partial-hadamard} prescribes no particular representation of the kernel or the input; in \cref{sec:effective-kernel-contraction}, we instantiate it with D-finite series to compute output distributions exactly, even for infinite-support inputs whose output PGFs are not rational.

\subsection{Effective Kernel Contraction via D-finite Series}
\label{sec:effective-kernel-contraction}


\cref{eq:kernel-partial-hadamard} expresses contraction as a partial Hadamard product followed by evaluation at $\inputvars=\onesvec$. Since partial Hadamard products need not preserve rationality, even rational input PGFs and kernels can yield nonrational output PGFs.

\begin{example}[Beyond rational output distributions]
\label{ex:nonrational-kernel-contraction}
Consider the following loop $L$, it terminates from every state after $\min(a,b)$ iterations, and its kernel is rational::
\begin{equation*}
    \begin{array}{@{}l@{}}
        \kw{while}\ (a>0\wedge b>0)\ \{\\
        \quad a:=a-1; \ b:=b-1;\\
        \quad c:=c+1\
        \}
    \end{array}
    \quad\Longrightarrow\quad
    \kernel{L}\eeq \frac{1-\inputvar{a}\inputvar{b}\statevar{a}\statevar{b}}{1-\inputvar{a}\inputvar{b}\statevar{c}}
         \cdot\prod\nolimits_{i\in\{a,b,c\}}\frac{1}{1-\inputvar{i}\statevar{i}}~.
\end{equation*}
Consider the rational probability input $\gf{\mu}(\inputvars)=1/(3-\inputvar{a}-\inputvar{b})$, under which $c=0$ and $(a,b)=(m,n)$ with probability $\binom{m+n}{m}/3^{m+n+1}$. The loop exits with $a=b=0$ exactly when the initial values of $a$ and $b$ agree, and then $c$ equals their common value. The corresponding slice of the output PGF is
\begin{equation*}
    \evalat*{(\gf{\mu}\contract \kernel{L})}{\statevar{a}=\statevar{b}=0}
    \eeq \sum\nolimits_{n\geq0}\frac{\binom{2n}{n}}{3^{2n+1}}\statevar{c}^n
    \eeq \frac{1}{\sqrt{9-4\statevar{c}}}~.
\end{equation*}
Since the substitution $\statevar{a}=\statevar{b}=0$ maps rational series to rational series, the complete output PGF is not rational either. In particular, no rational occupation measure exists for this input. \qedT
\end{example}

We therefore need a class of series that contains rational functions and remains closed under kernel contraction. D-finite series provide such a class.


\begin{definition}[D-finite series]
\label{def:dfinite}
Let $\CoeffField\subseteq\Reals$ be a field and $\indets=(Z_1,\ldots,Z_m)$. A series $G\in\fps{\Reals}{\indets}$ is \emph{D-finite over $\CoeffField$} if, for every $i\in\{1,\ldots,m\}$, there is a nonzero linear differential operator
\begin{equation*}
    L_i\eeq \sum_{k=0}^{r_i}p_{i,k}(\indets)\,\partial_{Z_i}^{\,k}\,,
    \qquad \text{with} \ \ p_{i,k}\in\polyring{\CoeffField}{\indets}\ \text{and} \ r_i \in \Naturals,
    \qquad \text{s.t.} \ \ L_iG \eeq 0~.
\end{equation*}
The operators $L_1,\ldots,L_m$ form an \emph{annihilating system} for $G$. Each $L_i$ differentiates only in $Z_i$, although its coefficients may involve all variables.
\end{definition}

The differential equations witnessing D-finiteness do not, in general, uniquely determine $G$. In symbolic computation, a D-finite series is therefore represented by an annihilating system together with the values of finitely many of its coefficients, called \emph{initial coefficients}, that select $G$ among the formal power-series solutions of the system~\cite{Kauers2023}. They play the role of initial conditions for a differential equation. We call such a pair an \emph{effective representation over $\CoeffField$} if the system has coefficients in $\polyring{\CoeffField}{\indets}$ and the initial coefficients lie in $\CoeffField$. Every rational closed form, including every kernel produced by our synthesis, has an effective representation over the field generated by its coefficients. For instance, the slice $G=(9-4\statevar{c})^{-1/2}$ in \cref{ex:nonrational-kernel-contraction} is represented over $\mathbb{Q}$ by $(9-4\statevar{c})\,\partial_{\statevar{c}}G-2G=0$ and $G(0)=1/3$.



\begin{example}[Poisson distribution]
\label{ex:poisson-dfinite}
Let $\mu$ be the Poisson distribution with rate $1$. Its PGF $\gf{\mu}(X)=e^{X-1}$ is annihilated by $\partial_X-1$, whose solutions are $c\,e^X$ for $c\in\Reals$. The initial coefficient $\gf{\mu}(0)=e^{-1}$ selects $c=e^{-1}$, and hence $\coeff{X^n}{\gf{\mu}}=e^{-1}/n!$. The operator has rational coefficients, but the selecting coefficient is transcendental, so an effective representation takes $\CoeffField=\mathbb{Q}(e)$.
\end{example}

D-finite PGFs cover the standard discrete distributions on $\Naturals$, such as the binomial, geometric, negative binomial, and Poisson distributions, and are closed under products, hence under independent combination. Given effective D-finite representations of $\gf{\mu}$ and $\kernel{L}$, we compute a representation of $G=\gf{\mu}\contract\kernel{L}$ in three steps. We outline them here and defer the details to Appendix~\ref{app:kernel-contraction}.
 
\paragraph{Step 1: Annihilating system}
D-finite series are closed under partial Hadamard products~\cite{LIPSHITZ1988373}, and annihilating systems for these products are computable~\cite{ChyzakSalvy1998}. Evaluating the result at $\inputvars=\onesvec$ requires care, as this point may be singular for the computed system. Since the coefficients involved are nonnegative with finite sums (\cref{thm:kernel-contraction}), the annihilating equations nevertheless carry over to the evaluation once common factors of $\inputvar{i}-1$ are removed from the operators. This yields an annihilating system $\mathcal{A}$ for $G$.
 
\paragraph{Step 2: Choosing initial coefficients}
By itself, $\mathcal{A}$ does not determine $G$, we therefore compute a finite set $B\subseteq\states$ of final states such that $G$ is the only solution of $\mathcal{A}$ with the coefficients $\coeff{\statevars^{\tau}}{G}$, $\tau\in B$. These coefficients, which are the probabilities of terminating in the states of $B$, are the initial coefficients of $G$. In general, the indicial-polynomial construction of Chen et al.~\cite{ChenKauersLiZhang2019} can be used to compute a suitable $B$.
 
\paragraph{Step 3: Values of the initial coefficients}
The system $\mathcal{A}$ does not provide the values of the initial coefficients, so we compute them from the semantics. Grouping initial states by their total size, \cref{eq:kernel-contraction} gives, for each $\tau\in B$,
\begin{equation}
    \coeff{\statevars^{\tau}}{G}
    \eeq \sum\nolimits_{n\ge0} c_{\tau,n}\,,
    \qquad\text{where}\quad
    c_{\tau,n}\dcoloneq\sum\nolimits_{\sigma_1+\cdots+\sigma_d=n}\mu(\sigma)\,k_{\sigma,\tau}~.
    \label{eq:contraction-initial-values}
\end{equation}
Each $c_{\tau,n}$ is a finite sum, and the sequence $(c_{\tau,n})_{n}$ is P-recursive, as are its partial sums. Each initial coefficient is thus the limit of a convergent P-recursive sequence specified exactly by a recurrence and finitely many initial terms, hence a \emph{D-finite number} in the sense of Huang and Kauers~\cite{HuangKauers2018}.
 
\begin{restatable}[Sound and complete D-finite kernel contraction]{theorem}{restateEffectiveKernelContraction}
\label{thm:effective-kernel-contraction}
Suppose $\gf{\mu}$ and $\kernel{L}$ have effective D-finite representations over an effective field $\CoeffField\subseteq\Reals$, with $\mu$ a subdistribution and $\kernel{L}$ a loop kernel. There is a terminating procedure (cf. Appendix~\ref{app:kernel-contraction}) that computes a finite annihilating system over $\CoeffField$ and finitely many initial coefficients that uniquely determine the semantic output PGF $G=\gf{\mu}\contract \kernel{L}\in\fps{\Reals}{\statevars}$. 

\end{restatable}
 
Soundness means that the returned data determine exactly the semantic output $G$, and completeness means that the algorithm terminates with such data on every input in the stated class. The proof in Appendix~\ref{app:kernel-contraction} assembles Steps~1--3. The representation supports exact queries: the probability of a final state $\tau$ is obtained as in \cref{eq:contraction-initial-values}. When applicable, existing symbolic solution and recognition methods can further recover closed forms from this representation~\cite{Kauers2023}.

\section{Verifying Loop Equivalence}
\label{sec:verifying-loop-equivalence}


This section shows that loop kernels characterize loop equivalence: two loops produce the same output distribution on every input if and only if their kernels coincide. The characterization extends to fixed inputs and partial observations, and to loops with symbolic parameters, for which it determines the parameter values under which two loops are equivalent.

\subsection{Kernel Equality and Semantic Equivalence}
\label{sec:kernel-equivalence}


We first compare two loops over the same variables $\progvars$ and observe their complete final states.

\begin{definition}[Loop equivalence]
\label{def:loop-equivalence}
Two loops $L_1$ and $L_2$ over the same state space $\states$ are \emph{equivalent}, written $L_1\equiv L_2$, if $\sem{L_1}(\mu)=\sem{L_2}(\mu)$ for every input subdistribution $\mu$ on $\states$.
\end{definition}


Since outputs are subdistributions, equivalent loops in particular have equal probabilities of nontermination on every input. By \cref{eq:dirac-decomposition}, the output on any input is the weighted sum of the outputs on its point masses, so equivalence reduces to agreement from every initial state. The kernel of a loop records its outputs from all initial states at once (\cref{thm:kernel-adequacy}); hence it suffices to compare one kernel per loop.

\begin{restatable}[Kernel characterization of loop equivalence]{theorem}{restateKernelEquivalence}
\label{thm:kernel-equivalence}
For loops $L_1$ and $L_2$ over the same state space,
\begin{equation*}
    L_1 \, \equiv \, L_2 \quad\Longleftrightarrow\quad \kernel{L_1}= \, \kernel{L_2}~,
\end{equation*}
where kernel equality is understood coefficientwise in $\inputvars$ and $\statevars$.
\end{restatable}

\cref{thm:kernel-equivalence} is a semantic characterization. It holds for arbitrary loops, including loops that diverge with positive probability, and is independent of how kernels are represented or how their equality is decided. 


\begin{example}[Negative binomial sampling]
\label{ex:equivalent-loops}
Let $\mathcal{G}$ be the geometric distribution on $\Naturals$ with $\mathcal{G}(k)=2^{-(k+1)}$. Consider two loops over the same variables $a,b$:
\begin{equation*}
    \begin{aligned}
    L_1 &\dcoloneq \kw{while}(a>0)\{\,\{a:=a-1\}\,[\tfrac12] \,\{b:=b+1\}\,\}\,,\\
    L_2 &\dcoloneq \kw{while}(a>0)\{\,b\sim b+\mathcal{G};\ a:=a-1\,\}~.
    \end{aligned}
\end{equation*}
In $L_1$, every decrease of $a$ is preceded by a geometrically distributed number of increments to $b$. Loop $L_2$ samples that number in one iteration; its sampling distribution is shifted by the current value of $b$. The PGF of $\mathcal{G}$ is $(2-\statevar{b})^{-1}$. Starting from $(a,b)=(m,n)$, both loops terminate with $a=0$ and have the output PGF $\statevar{b}^n(2-\statevar{b})^{-m}$. This also covers $m=0$, when neither loop executes. Summing over all initial states yields the common kernel
\begin{equation*}
    \kernel{L_1}\eeq \kernel{L_2}
    \eeq \frac{2-\statevar{b}}{(1-\inputvar{b}\statevar{b})(2-\statevar{b}-\inputvar{a})}~.
\end{equation*}
By \cref{thm:kernel-equivalence}, $L_1\equiv L_2$: the two loops produce the same joint distribution of final states for every input subdistribution. \qedT
\end{example}

Fixing some inputs or observing only some outputs reduces to coefficient extraction and marginalization, respectively. For example, let $P_1$ use variables $a,b,c$ and $P_2$ use $b,c$. To check that both loops yield the same final distribution of $b,c$ for every initial $b,c$ when $P_1$ starts with $a=1$, we require
\begin{equation*}
    \evalat*{\bigl(\coeff{\inputvar{a}}{\kernel{P_1}}\bigr)}{\statevar{a}=1}\eeq \kernel{P_2}~.
\end{equation*}
Here $\coeff{\inputvar{a}}{}$ selects initial states with $a=1$, while setting $\statevar{a}=1$ sums over all possible final values of $a$. This comparison allows $a$ to change during execution. Both sides remain kernels indexed by the unrestricted initial values of $b,c$.

\begin{example}[Equivalence after fixing and hiding a variable]
\label{ex:partial-loop-equivalence}
Let $B_p:=\{c:=c+1\}\,[p] \,\{\kw{skip}\}$. Define the loops
\begin{center}
    \small
    \begin{minipage}[t]{0.49\linewidth}
        \centering
        $\begin{array}[t]{@{}l@{}}
            P_1\dcoloneq \kw{while}\ (b>0)\ \{\\
            \quad \kw{if}\ (a=1)\ \{B_{1/2};\ a:=0\}\\
            \quad \kw{else}\ \{B_{1/4};\ a:=1\};\\
            \quad b:=b-1\
            \}
        \end{array}$
    \end{minipage}\hfill
    \begin{minipage}[t]{0.49\linewidth}
        \centering
        $\begin{array}[t]{@{}l@{}}
            P_2\dcoloneq \kw{while}\ (b>0)\ \{\\
            \quad \kw{if}\ (b\bmod 2=1)\ \{B_{1/2}\}\\
            \quad \kw{else}\ \{B_{1/4}\};\\
            \quad b:=b-1\
            \}
        \end{array}$
    \end{minipage}
\end{center}
Let $f(\statevar{c})=(1+\statevar{c})/2$ and $g(\statevar{c})=(3+\statevar{c})/4$ be the PGFs for $B_{1/2}$ and $B_{1/4}$. From $(a,b,c)=(1,m,n)$, $P_1$ alternates $a$ between $1$ and $0$, using $B_{1/2}$ exactly $\lceil m/2\rceil$ times and $B_{1/4}$ exactly $\lfloor m/2\rfloor$ times. Loop $P_2$ makes the same number of each choice as $b$ runs from $m$ to $1$. Their orders differ for even $m$, yet both loops output $b=0$ and the same marginal PGF $\statevar{c}^n f(\statevar{c})^{\lceil m/2\rceil}g(\statevar{c})^{\lfloor m/2\rfloor}$. Summing over all initial $b,c$ gives
\begin{equation*}
    \evalat*{\bigl(\coeff{\inputvar{a}}{\kernel{P_1}}\bigr)}{\statevar{a}=1}
    \eeq \kernel{P_2}
    \eeq \frac{1+\inputvar{b} f(\statevar{c})}{(1-\inputvar{c}\statevar{c})(1-\inputvar{b}^2 f(\statevar{c})g(\statevar{c}))}~.
\end{equation*}
Setting $\statevar{a} = 1$ marginalizes out the final value of $a$. The initial condition $a=1$ matters: with $a=0,b=1$ in $P_1$ and $b=1$ in $P_2$, the probabilities of incrementing $c$ are $1/4$ and $1/2$, respectively. \qedT
\end{example}

\subsection{Parameterized Loop Equivalence}
\label{sec:parameterized-loop-equivalence}

We now let the loops depend on symbolic parameters, such as choice probabilities, and ask for which parameter values they are equivalent. For $i\in\{1,2\}$, let $L_i(\params_i)$ be a loop whose parameters range over an admissible domain $D_i\subseteq\Reals^{k_i}$. Admissibility requires only that every valuation $\params_i\in D_i$ yields well-defined probabilistic semantics: choice probabilities lie in $[0,1]$, and sampling statements define distributions. It does not require termination. The two loops may differ in syntax and parameter domains, but all their instantiations share the state space $\states$. Each instantiated loop $L_i(\params_i)$ has an ordinary kernel, which we denote by $\kernel{L_i}(\params_i)$. A parameterized kernel is thus a family of kernels, defined pointwise without assuming a common closed form in the parameters.

\begin{definition}[Equivalence parameter relation]
\label{def:equivalence-parameters}
A pair $(\params_1,\params_2)\in D_1\times D_2$ is \emph{equivalent} when $L_1(\params_1)\equiv L_2(\params_2)$, that is, the two instantiated loops agree on every input subdistribution. By \cref{thm:kernel-equivalence}, the relation of all equivalent pairs is
\begin{equation}
    \equivparams{L_1}{L_2}
    \dcoloneq \{(\params_1,\params_2)\in D_1\times D_2
       \mid \kernel{L_1}(\params_1)=\kernel{L_2}(\params_2)\}~.
    \label{eq:parameterized-kernel-equivalence}
\end{equation}
\end{definition}

We aim to describe $\equivparams{L_1}{L_2}$ by an explicit constraint on $(\params_1,\params_2)$. If the loops should share a parameter, we intersect this constraint with an equation between the corresponding coordinates.

\begin{example}[A constraint across different parameter domains]
\label{ex:parameter-relation}
Let $p\in D_1=[0,1]$ and $q\in D_2=[0,\tfrac12]$, and write $B_t:=\{b:=b+1\}\,[t] \,\{\kw{skip}\}$. Consider two loops over $a,b$:
\begin{equation*}
    \begin{aligned}
    L_1(p) &\dcoloneq \kw{while}(a>0)\{\,B_p;\ a:=a-1\,\}\,,\\
    L_2(q) &\dcoloneq \kw{while}(a>0)\{\,\{b:=b+1\}\,[q] \,\{B_{2q}\};\ a:=a-1\,\}~.
    \end{aligned}
\end{equation*}
In each iteration, $L_2(q)$ increments $b$ with probability $r(q):=q+(1-q)2q=3q-2q^2$. With $h_t(\statevar{b}):=1-t+t\statevar{b}$, their kernels are
\begin{equation*}
    \kernel{L_1}(p)\eeq \frac{1}{(1-\inputvar{b}\statevar{b})(1-\inputvar{a} h_p(\statevar{b}))}\,,
    \qquad
    \kernel{L_2}(q)\eeq \frac{1}{(1-\inputvar{b}\statevar{b})(1-\inputvar{a} h_{r(q)}(\statevar{b}))}~.
\end{equation*}
Already for the initial state $(a,b)=(1,0)$, kernel equality requires $p=r(q)$, and this condition makes the two kernels identical. Thus the equivalence constraint is
\begin{equation*}
    \equivparams{L_1}{L_2}
    \eeq \{(p,q)\in[0,1]\times[0,\tfrac12]\mid p=3q-2q^2\}~. \qedT
\end{equation*}
\end{example}


In \cref{ex:parameter-relation}, the closed forms are valid on the entire domains, since both loops perform exactly as many iterations as the initial value of $a$. In general, a symbolic kernel formula may hold only on part of the admissible domain, because termination behavior can change at exceptional values even if the parameter does not occur in the formula. Kernel equality only characterizes equivalence for each admissible parameter pair. 

\section{Automatic Kernel Synthesis}
\label{sec:automatic-kernel-synthesis}


The preceding sections characterized loop kernels and showed how to use them
for inference and equivalence checking. We now ask how such a kernel can be
obtained automatically. Our approach builds on the rational occupation-measure
synthesis of Haase et al.~\cite{HaaseEtAl2026}, replacing the fixed input with
the universal encoding $\univinput$. This generalization requires us to
separate the semantics of a program from the symbolic operations used to solve
its occupation equation. We begin by introducing the synthesis language and
explaining why rational kernels capture behavior that its loop-free fragment
cannot express.

\subsection{ReDiP and Rational Loop Kernels}
\label{sec:redip-rational-kernels}


We use the rectangular discrete probabilistic programming language ReDiP of \citet{ChenKatoenKlinkenbergWinkler2022} and present its syntax, its mathematical semantics on generating functions, and the symbolic operations on rational closed forms that synthesis relies on. \cref{tab:redip-programs} summarizes these components for programs; see Appendix~\ref{app:automatic-kernel-synthesis} for details.

\paragraph{Syntax.}
ReDiP supports constant assignments, decrements truncated at zero, sequential composition, conditionals, and loops. State predicates are Boolean combinations of rectangular tests $x<n$, where $x\in\progvars$ and $n\in\Naturals$. Guards $\varphi$ also allow probabilistic tests $\kw{flip}(p)$, each evaluated using a fresh, independent sample. To make kernel synthesis feasible, we restrict attention to loops with state-predicate guards and loop-free bodies. The increment $x\mathrel{+}=\kw{iid}(D,y)$ draws as many independent samples from $D$ as the current value of $y$ and adds their sum to $x$. Here, $D$ is a probability distribution on $\Naturals$ with rational PGF $d_D$. When $D$ is the point mass at $1$, this operation is equivalent to $x:=x+y$. Constant sample counts are also permitted; together with constant assignments, they allow ordinary sampling and constant increments. We use familiar assignment notation for these derived operations.



\paragraph{Semantics and symbolic operations.}
\cref{tab:redip-programs} presents two interpretations of each statement. The mathematical semantics $\sem{C}$ specializes that of \cref{sec:prelim-pgcl} to $\fps{\ennreals}{\statevars}$. For loop-free~$C$, the symbolic operation $\symexec{C}$ acts on rational closed forms~$R$ intended to represent such series and uses $\symguard{\varphi}$ to handle guards. Loops are handled separately by synthesis. We write $\subst{R}{X}{Y}$ for substituting~$Y$ for~$X$ in~$R$, abbreviate $R_{x,0}:=\subst{R}{\statevar{x}}{0}$, and perform substitutions only in reduced expressions.

\begin{table}[t]
    \centering
    \footnotesize
    \setlength{\tabcolsep}{4pt}
    \renewcommand{\arraystretch}{1.2}
    \caption{ReDiP programs: syntax, mathematical semantics, and symbolic operations, where $x,y\in\progvars$ and $n\in\Naturals$. Here $D$ is a probability distribution on $\Naturals$ with rational PGF $d_D$. The inputs are a series $F\in\fps{\ennreals}{\statevars}$ and a rational expression $R$ intended to represent $F$, with $f_\sigma=\coeff{\statevars^\sigma}{F}$. Symbolic operations are subject to the algebraic definedness conditions of \cref{sec:redip-rational-kernels}.}
    \label{tab:redip-semantics-symbolic}
    \label{tab:redip-programs}
\begin{tabularx}{\linewidth}{@{}>{\raggedright\arraybackslash}p{0.25\linewidth}>{\raggedright\arraybackslash}p{0.36\linewidth}>{\raggedright\arraybackslash}X@{}}
    \toprule
    $C$ & $\sem{C}(F)$ & $\symexec{C}(R)$ \\
    \midrule
    $\kw{skip}$ & $F$ & $R$ \\
    $x:=n$ & $\sum_\sigma f_\sigma\,\statevars^{\sigma[x\mapsto n]}$ & $\statevar{x}^n\subst{R}{\statevar{x}}{1}$ \\
    $x:=x\mathbin{\dot{-}}1$ & $\sum_\sigma f_\sigma\,\statevars^{\sigma[x\mapsto\sigma(x)\mathbin{\dot{-}}1]}$ & $R_{x,0}+\frac{R-R_{x,0}}{\statevar{x}}$ \\
    $x\mathrel{+}=\kw{iid}(D,y)$ & $\sum_\sigma f_\sigma\,\statevars^\sigma d_D(\statevar{x})^{\sigma(y)}$ & $\subst{R}{\statevar{y}}{\statevar{y} d_D(\statevar{x})}$ \\
    \midrule
    $C_1;C_2$ & $\sem{C_2}(\sem{C_1}(F))$ & $\symexec{C_2}(\symexec{C_1}(R))$ \\
    $\kw{if}\ (\varphi)\ \{C_1\}\ \kw{else}\ \{C_2\}$ & $\sem{C_1}(\restrict{F}{\varphi})+\sem{C_2}(\restrict{F}{\neg\varphi})$ & $\symexec{C_1}(\symguard{\varphi}(R))+\symexec{C_2}(\symguard{\neg\varphi}(R))$ \\
    $\kw{while}(\varphi)\{B\}$ & $\restrict*{\lfp_H\bigl(F+\sem{B}(\restrict{H}{\varphi})\bigr)}{\neg\varphi}$ & \emph{Obtained by synthesis.} \\
    \bottomrule
\end{tabularx}
\end{table}

\paragraph{Sound symbolic execution.}
A symbolic computation is \emph{algebraically defined} if every operation is defined and every intermediate result admits a formal power-series expansion at the origin. Algebraic definedness is necessary for soundness but not sufficient: a defined symbolic result can still differ from the semantic one. The assignment $x:=0$ sums coefficients over all values of~$x$, which symbolically amounts to evaluating at $\statevar{x}=1$. For $R=(1-2\statevar{x})^{-1}$, the semantics yields the constant series~$\infty$, whereas $\subst{R}{\statevar{x}}{1}=-1$; for $R=(1-\statevar{x})^{-1}$, the substitution is not even defined. \citet{HaaseEtAl2026} therefore exclude constant assignments from their fragment clReDiP. We keep them, e.g., to reset $\mathit{fail}:=0$ in \cref{ex:case-brp}, and instead require finite mass: if $R$ represents a nonnegative series~$F$ with $\mass{F}<\infty$, then $\symexec{C}(R)$ and $\symguard{\varphi}(R)$ are algebraically defined and equal $\sem{C}(F)$ and $\restrict{F}{\varphi}$, respectively (\cref{lem:sound-symbolic-execution}). This imposes no additional restriction on kernels, since \cref{thm:universal-certificate} already requires finite mass in every input coefficient. Applying the lemma coefficientwise and invoking \cref{thm:universal-certificate} yields (See Appendix for detailed statements and proofs):

\begin{restatable}[Universal kernel certification]{theorem}{restateUniversalSymbolicCertificate}
\label{thm:universal-symbolic-certificate}
Let $L=\kw{while}(\varphi)\{B\}$ have a state-predicate guard and a loop-free ReDiP body. Suppose $R\in\ratfield{\Reals}{\inputvars,\statevars}$ is a rational closed form with a nonnegative expansion and $\mass{\coeff{\inputvars^\sigma}{R}}<\infty$ for every $\sigma\in\states$. If the symbolic computation is algebraically defined and
\begin{equation}
    R\eeq \univinput+\symexec{B}\bigl(\symguard{\varphi}(R)\bigr)\,,
    \label{eq:universal-symbolic-certificate}
\end{equation}
then $R=\som{L}$ and $\symguard{\neg\varphi}(R)=\kernel{L}$.
\end{restatable}

\paragraph{Expressiveness.}
SOP-based equivalence checking~\cite{ChenKatoenKlinkenbergWinkler2022} relates a loop to a loop-free ReDiP specification. Rational kernels subsume such specifications and strictly extend them.


\begin{restatable}[Strict expressiveness of rational loop kernels]{theorem}{restateRationalKernelExpressiveness}
\label{thm:rational-kernel-expressiveness}
Rational closed-form loop kernels are strictly more expressive than the loop-free fragment of ReDiP in representing loop semantics:
\begin{enumerate}
    \item For every loop $L$, if there exists a loop-free ReDiP program $P$ over the same variables that is semantically equivalent to $L$, then $\kernel{L}$ admits a rational closed form.
    \item There exists a ReDiP loop $L$ whose kernel $\kernel{L}$ admits a rational closed form, but no loop-free ReDiP program $P$ over the same variables is semantically equivalent to $L$.
\end{enumerate}
\end{restatable}

Part (1) follows because running $P$ on the rational universal input $\univinput$ yields $\kernel{L}$, and loop-free ReDiP preserves rationality ~\cite{ChenKatoenKlinkenbergWinkler2022}. For part~(2), the simultaneous countdown of \cref{ex:nonrational-kernel-contraction} has a rational kernel but maps a rational input to a nonrational output, which no loop-free ReDiP program can do. Combined with \cref{thm:kernel-equivalence}, rational kernels therefore verify equivalences for which no loop-free specification exists to serve as an intermediate witness, such as those in \cref{ex:case-aloha,ex:case-feedback}.

\subsection{Kernel Synthesis}
\label{sec:kernel-synthesis}

We now search for candidates satisfying \cref{thm:universal-symbolic-certificate} by adapting the rational-template synthesis of \citet{HaaseEtAl2026} to the universal occupation equation.

\paragraph{Input markers as coefficients.}
A direct adaptation would enumerate templates in both $\inputvars$ and $\statevars$. However, program operations leave the input markers unchanged. We can therefore absorb them into the coefficient field $\ratfield{\Reals}{\inputvars}$ and perform symbolic execution in $\ratfield{\ratfield{\Reals}{\inputvars}}{\statevars}$.

\begin{restatable}[Coefficient-field invariance]{theorem}{restateCoefficientFieldInvariance}
\label{thm:coefficient-field-invariance}
Let $C$ be a loop-free ReDiP program over state indeterminates $\statevars$, let $\inputvars$ be fresh input markers, and let $\iota:\ratfield{\Reals}{\inputvars,\statevars}\to\ratfield{\ratfield{\Reals}{\inputvars}}{\statevars}$ be the canonical field isomorphism fixing constants and indeterminates. Whenever symbolic execution is algebraically defined, the following diagram commutes, equivalently:
\begin{equation*}
    \begin{tikzcd}[ampersand replacement=\&, column sep=2.5em, row sep=1.4em]
        \ratfield{\Reals}{\inputvars,\statevars}
            \arrow[r, "\symexec{C}"] \arrow[d, "\iota"']
        \& \ratfield{\Reals}{\inputvars,\statevars} \arrow[d, "\iota"] \\
        \ratfield{\ratfield{\Reals}{\inputvars}}{\statevars}
            \arrow[r, "\symexec{C}"']
        \& \ratfield{\ratfield{\Reals}{\inputvars}}{\statevars}
    \end{tikzcd}
    \qquad
    \iota\circ\symexec{C}
    \eeq \symexec{C}\circ\iota~.
\end{equation*}
The horizontal arrows apply the same symbolic rules in the respective fields. The analogous identity holds for every ReDiP guard $\psi$: $\iota\circ\symguard{\psi}=\symguard{\psi}\circ\iota$.
\end{restatable}

Every rational closed form $R\in\ratfield{\Reals}{\inputvars,\statevars}$ can be written as a quotient of polynomials in $\statevars$ with coefficients in $\ratfield{\Reals}{\inputvars}$. We can therefore build templates using only state-variable monomials, with unknown coefficients that are rational functions of the input markers. Henceforth, we regard the same rational closed form in $\ratfield{\Reals}{\inputvars,\statevars}$ and $\ratfield{\ratfield{\Reals}{\inputvars}}{\statevars}$ as the same object.

\paragraph{Template-based synthesis.}
Fix finite supports $E_N,E_D\subseteq\Naturals^d$, with $\zerovec\notin E_D$, and consider the template
\begin{equation}
    I(\statevars;\mathbf a,\mathbf b)
    \eeq \frac{\sum\nolimits_{\alpha\in E_N}a_\alpha\statevars^\alpha}
           {1+\sum\nolimits_{\beta\in E_D}b_\beta\statevars^\beta}\,,
    \qquad a_\alpha,b_\beta\in\ratfield{\Reals}{\inputvars}~.
    \label{eq:kernel-template}
\end{equation}
The coefficients are unknown elements of $\ratfield{\Reals}{\inputvars}$; we do not prescribe their degrees in $\inputvars$. Normalizing the denominator's constant coefficient to $1$ is possible for every rational closed form, since its denominator is nonzero at the joint origin.

For a ReDiP loop $L=\kw{while}(\varphi)\{B\}$ whose guard is a state predicate and whose body is loop-free, we take a rational template $I$ with unknown coefficients and bounded numerator and denominator degrees, symbolically execute one guarded iteration on it, and impose the fixed-point equation $I=\univinput+\symexec{B}(\symguard{\varphi}(I))$. Clearing denominators and comparing the coefficients of monomials in $\statevars$ yields finitely many polynomial equations over $\ratfield{\Reals}{\inputvars}$. We let $\synconstraints{I}$ consist of these coefficient equations together with all required denominator conditions, including that the denominator of every intermediate expression does not vanish at the joint origin, and seek a valuation $\tau$ of the unknowns that satisfies $\synconstraints{I}$. If the resulting closed form $R=I[\tau]$ is certified to have a nonnegative expansion and finite total mass for every initial state, then its exit restriction $\symguard{\neg\varphi}(R)$ is the loop kernel $\kernel{L}$. Raising the degree bounds eventually covers every finite $\statevars$-support, but successful synthesis also depends on constraint solving and on certifying the candidate. The soundness of this procedure is established by \cref{thm:template-kernel-synthesis} in Appendix~\ref{app:proof-template-kernel-synthesis}.

\begin{example}[Synthesizing a countdown kernel]
\label{ex:countdown-kernel-synthesis}
Consider the loop and its universal input
\begin{equation*}
    L\dcoloneq \kw{while}(a>0)\{a:=a\mathbin{\dot{-}}1\}\,,
    \qquad \univinput\eeq (1-\inputvar{a}\statevar{a})^{-1}~.
\end{equation*}
Consider the rational template $R=c_0/(1+c_1\statevar{a})$ with unknown coefficients $c_0,c_1\in\ratfield{\Reals}{\inputvar{a}}$. 
Then, the occupation equation and its cross-multiplied form read
\begin{equation*}
    \frac{c_0}{1+c_1\statevar{a}}
    \eeq \frac{1}{1-\inputvar{a}\statevar{a}}-\frac{c_0c_1}{1+c_1\statevar{a}}
    \quad\Longrightarrow\quad
    1+c_1\statevar{a}\eeq c_0+c_0c_1-c_0\inputvar{a}\statevar{a}-c_0c_1\inputvar{a}\statevar{a}~.
\end{equation*}
Equating the coefficients of $\statevar{a}$ gives $c_0+c_0c_1=1$ and $c_1=-\inputvar{a}(c_0+c_0c_1)$, hence $c_1=-\inputvar{a}$, $c_0=(1-\inputvar{a})^{-1}$, and the candidate $R=(1-\inputvar{a})^{-1}(1-\inputvar{a}\statevar{a})^{-1}$.
Since the input markers are treated as elements of the coefficient field, exact elimination over $\ratfield{\Reals}{\inputvar{a}}$ yields the template coefficients directly as rational functions of these markers. Such elimination is supported by standard computer algebra systems, e.g., SymPy~\cite{MeurerEtAl2017}.\qedT
\end{example}


\paragraph{Nonnegativity certification.}
Synthesized candidates must still satisfy the nonnegativity and finite-mass conditions of \cref{thm:template-kernel-synthesis}. Deciding whether a rational series has only nonnegative coefficients is hard: it subsumes the classical Positivity Problem for linear recurrence sequences (LRS), which remains open for integer LRS~\cite{ouaknine2014positivity} and has recently been shown undecidable for LRS over multivariate integer polynomials~\cite{DELESCOVES2025255}. Haase et al.~\cite{HaaseEtAl2026} therefore use a sound but incomplete structural test: after normalizing $P/Q$ so that $Q(\zerovec)>0$, if all coefficients of $P$ are nonnegative and all nonconstant coefficients of $Q$ are nonpositive, then $P/Q$ has a nonnegative power-series expansion.

We strengthen this test by automatically searching for a finite decomposition. For a candidate $R\in\ratfield{\Rationals}{\inputvars,\statevars}$, write $\indets=(\inputvars,\statevars)$ and seek
\begin{equation*}
    R\eeq G_1+\cdots+G_m\,,
    \qquad\text{with}\qquad
    G_i(\indets)\eeq \frac{P_i(\indets)}{\prod\nolimits_{j=1}^{r}(1-Q_j(\indets))^{e_{ij}}}\,,
\end{equation*}
where $e_{ij}\in\Naturals$, the polynomials $P_i,Q_j\in\polyring{\Rationals}{\indets}$ have nonnegative coefficients, and $Q_j(\zerovec)=0$. Since $(1-Q_j)^{-1}=\sum_{n\geq0}Q_j^n$, each $G_i$ has a nonnegative formal power-series expansion. Such a decomposition therefore certifies that every coefficient of $R$ is nonnegative, even when the reduced numerator of $R$ has negative coefficients. We obtain candidate factors $1-Q_j$ by normalizing and factoring the denominator of $R$. Once the $Q_j$, the exponents $e_{ij}$, and finite monomial supports for the $P_i$ are fixed, the search reduces to a linear programming (LP) feasibility problem $M\mathbf a=\mathbf b$, $\mathbf a\geq 0$, over the unknown numerator coefficients $\mathbf a$. This problem is solvable in time polynomial in the size of the LP~\cite[Chapter~13]{Schrijver1986}. The bounded search is incomplete, but on our benchmark suite it certifies every candidate for which the structural test above is inconclusive.

\paragraph{Finite-mass certification.}
Once nonnegativity is established, finite mass reduces to a root condition on a univariate polynomial. We introduce a fresh indeterminate $t$ and set $H(\inputvars,t)=R(\inputvars,t,\ldots,t)$. For each initial state $\sigma$, the series $\coeff{\inputvars^\sigma}{H}$ collects the coefficients of $\coeff{\inputvars^\sigma}{R}$ by total degree in $\statevars$, so its coefficients sum to $\mass{\coeff{\inputvars^\sigma}{R}}$. The following criterion checks all of these sums at once.

\begin{samepage}
\begin{restatable}[Coefficientwise finite-mass criterion]{theorem}{restateCoefficientwiseFiniteMass}
\label{thm:coefficientwise-finite-mass}
Let $R\in\ratfield{\Reals}{\inputvars,\statevars}$ be a rational closed form whose expansion at the origin is coefficientwise nonnegative, and write
\begin{equation*}
    R(\inputvars,t,\ldots,t)\eeq \frac{P(\inputvars,t)}{Q(\inputvars,t)}\,,
    \qquad P,Q\in\polyring{\Reals}{\inputvars,t}\,,
\end{equation*}
where $\gcd(P,Q)=1$ and $Q(\zerovec,0)\neq0$. Then
\begin{equation*}
    \bigl(\forall\sigma\in \states:\ \mass{\coeff{\inputvars^\sigma}{R}}<\infty\bigr)
    \quad\Longleftrightarrow\quad
    \bigl(\forall t\in(0,1]:\ Q(\zerovec,t)\neq0\bigr)\,.
\end{equation*}
\end{restatable}
\end{samepage}


The fraction must be reduced jointly in $(\inputvars,t)$, that is, after the state indeterminates are substituted but before $\inputvars$ is set to $\zerovec$. If $Q$ has rational or real algebraic coefficients, the condition is decidable by isolating the real roots of the univariate polynomial $Q(\zerovec,t)$ and evaluating it exactly at $t=1$. Hence, once nonnegativity is certified, finite mass can be certified for all initial states without enumerating them.


For the countdown loop of \cref{ex:countdown-kernel-synthesis}, the two geometric factors of the candidate $R$ certify nonnegativity. Substituting $t$ for $\statevar{a}$ yields the reduced denominator $Q(\inputvar{a},t)=(1-\inputvar{a})(1-\inputvar{a}t)$, so $Q(0,t)=1$ has no roots and the finite-mass criterion holds. By \cref{thm:template-kernel-synthesis}, the loop kernel is therefore the exit restriction $\kernel{L}(\inputvar{a},\statevar{a})=\subst{R}{\statevar{a}}{0}=(1-\inputvar{a})^{-1}$, which sends every initial value of $a$ to the final value $0$ with probability~$1$.

\paragraph{Parameterized synthesis.}
Like the input markers $\inputvars$, symbolic program parameters $\params$ do not change during execution. For programs that depend rationally on their parameters, we therefore extend the coefficient field from $\ratfield{\Reals}{\inputvars}$ to $\ratfield{\Reals}{\inputvars,\params}$ and reuse the same template construction, so the resulting coefficients are rational in both $\inputvars$ and $\params$. Side conditions that arise during solving are kept as restrictions on parameter valuations. Combined with nonnegativity and finite-mass certification, these restrictions yield a sound parameter region: for every valuation in it, the instantiated loop is UPAST and the synthesized loop-kernel formula is correct. Because nonnegativity certification is incomplete, this region need not contain every valid valuation. Appendix~\ref{app:parameterized-finite-mass} details the constraint construction and gives an exact finite-mass check that applies once nonnegativity holds.

\section{Evaluation}
\label{sec:evaluation}
\suppressfloats[t]

We evaluate our approach through three research questions:

\researchquestion{RQ1}{What quantitative distributions can be inferred exactly from synthesized loop kernels, and can the resulting distributions go beyond rational generating functions? (Exact Inference)}
\researchquestion{RQ2}{Can loop kernels automatically verify non-trivial equivalences between probabilistic loops with symbolic parameters, beyond loop-free specifications? (Loop Equivalence)}
\researchquestion{RQ3}{How effectively can our approach automatically synthesize and certify loop kernels for probabilistic programs? (Kernel Synthesis)}
\smallskip

To answer these questions, we implemented our tool SOOM in Python. For kernel synthesis, we use SymPy~\cite{MeurerEtAl2017}, Z3~\cite{deMouraBjorner2008}, and the C++ library GiNaC~\cite{BauerFrinkKreckel2002} to accelerate rational-function arithmetic. The implementation covers candidate generation and both nonnegativity and finite-mass certification. For exact inference, we implement the D-finite kernel-contraction procedure of \cref{sec:kernel-to-output-distributions} using SageMath~\cite{sagemath} and \texttt{ore\_algebra}~\cite{KauersJaroschekJohansson2015}, with SymPy for closed-form simplification and recovery.

We do not report direct comparisons for RQ1 and RQ2 because existing tools do not support the same tasks. For equivalence checking, Prodigy~\cite{ChenKatoenKlinkenbergWinkler2022,KlinkenbergBlumenthalChenHaaseKatoen2024} cannot fully automate loop-to-loop verification without user-supplied loop-free specifications or templates. For inference, the implementation of Haase et al.~\cite{HaaseEtAl2026} lacks a complete end-to-end certified inference pipeline: it synthesizes fixed points and checks nonnegativity heuristically, but does not certify finite mass. Its rational-invariant synthesis also does not cover the nonrational inference tasks studied here.

\subsection{Case Studies: Exact Inference and Loop Equivalence}
\label{sec:case-studies}

We study two communication protocols and a feedback network to answer RQ1 and RQ2. In each case, we synthesize and certify occupation measures, extract exit kernels, and compare them or contract them with an input distribution. Below, $\kernel{L}$ denotes the kernel after fixing the stated entry variables and projecting to the stated observations, as in \cref{sec:kernel-equivalence}. Inference times below exclude kernel synthesis and certification, whose timings are reported in \cref{sec:synthesis-evaluation}.

\begin{example}[Two-user slotted ALOHA~\cite{Roberts1975}]
\label{ex:case-aloha}
Slotted ALOHA is a random-access protocol that lets multiple users transmit packets over a shared communication channel. \cref{fig:case-aloha} compares slot-level and event-level models of two-user slotted ALOHA. Users with backlogs $a,b$ transmit independently with probabilities $p,q$ in each slot; exactly one transmission succeeds, while collisions and idle slots consume time without progress. With no new arrivals, execution stops when either backlog becomes empty. The event-level abstraction samples the waiting time to the next success and selects user $a$ with probability $r$. We ask whether this change of granularity preserves the joint output $(a,b,\pvar{served},\pvar{slots})$.

\begin{figure}[htbp]
\centering
\renewcommand{\arraystretch}{0.9}
\captionsetup{skip=4pt}
\begin{minipage}[t]{0.55\linewidth}
\centering\small
$\begin{array}[t]{@{}l@{}}
\text{\caseprogramtitle{slot}{Slot-level transmission}}\\[2pt]
\kw{while}\ (a>0\wedge b>0)\ \{\\
\codeindent\{\{\kw{skip}\}\,[q]\,\{a:=a-1;\ \pvar{served}\mathrel{+}=1\}\}\,[p]\\
\codeindent\{\{b:=b-1;\ \pvar{served}\mathrel{+}=1\}\,[q]\,\{\kw{skip}\}\};\\
\codeindent\pvar{slots}\mathrel{+}=1;\ \}
\end{array}$
\end{minipage}\hfill
\begin{minipage}[t]{0.43\linewidth}
\centering\small
$\begin{array}[t]{@{}l@{}}
\text{\caseprogramtitle{event}{Event-level abstraction}}\\[2pt]
\kw{while}\ (a>0\wedge b>0)\ \{\\
\codeindent\pvar{slots}\mathrel{+}=\kw{Geometric}(d)+1;\\
\codeindent\{a:=a-1;\ \pvar{served}\mathrel{+}=1\}\,[r]\\
\codeindent\{b:=b-1;\ \pvar{served}\mathrel{+}=1\};\ \}
\end{array}$
\end{minipage}
\caption{ALOHA at slot and event granularity. Initially $\pvar{served}=\pvar{slots}=0$; $a,b$ are free inputs.}
\label{fig:case-aloha}
\Description{Two fully expanded loops compare slot-level transmission with geometric waiting-time sampling. Both update the same backlog and cost variables.}
\end{figure}

On the certified domain $p,q,r\in[0,1]$, $0<d\leq1$, and $p+q-2pq>0$, SOOM recovers
\begin{equation}
    \kernel{\caseloop{slot}}=\kernel{\caseloop{event}}
    \quad\Longleftrightarrow\quad
    d=p+q-2pq\ \land\ dr=p(1-q)~.
    \label{eq:case-aloha-relation}
\end{equation}
These conditions match the waiting-time distribution and sender choice, establishing equivalence for every initial backlog.

Writing $s=1-r$ and $\xi=\statevar{\pvar{served}}d\statevar{\pvar{slots}}/(1-(1-d)\statevar{\pvar{slots}})$, the synthesized common kernel is
\begin{equation}
    \kernel{L}\eeq
    \frac{1-\inputvar{a}\inputvar{b}\statevar{a}\statevar{b}-\xi(r\inputvar{a}+s\inputvar{b})+\xi \inputvar{a}\inputvar{b}(r\statevar{b}+s\statevar{a})}
         {(1-\inputvar{a}\statevar{a})(1-\inputvar{b}\statevar{b})(1-\xi(r\inputvar{a}+s\inputvar{b}))}~.
    \label{eq:case-aloha-kernel}
\end{equation}
For inference, let $a=b=N$ with $\Pr(N=n)=(1-\rho)\rho^n$, giving $\gf{\mu}=(1-\rho)/(1-\rho\inputvar{a}\inputvar{b})$. With $\rho=2/5,r=1/3,d=1/2$ (corresponding to $p=1/3,q=1/2$), contraction computes the common joint output in 0.261\,s:
\begin{equation*}
    \gf{\mu}\contract\kernel{L}
    \eeq \frac35+\frac{2\xi}{25D}
    \left(
        \frac{\statevar{b}}{1-2\xi C\statevar{b}}
        +\frac{2\statevar{a}}{1-4\xi C\statevar{a}}
    \right)\,,
\end{equation*}
where $D=\sqrt{1-16\xi^2/45}$ and $C=2/(15(1+D))$, with the square-root branch satisfying $\evalat{D}{\xi=0}=1$. The constant term represents initially empty queues; the other two terms describe exits with packets remaining in $b$ or $a$, respectively. Thus a rational input and rational kernel yield a nonrational output (RQ1). By rational preservation for loop-free ReDiP, this instance has no equivalent loop-free specification, yet our method automatically verifies the equivalence of the two programs (RQ2). \qedT
\end{example}

\begin{example}[Shared-budget feedback network]
\label{ex:case-feedback}
We consider a two-stage network in which tasks undergo main processing and checking, with checks potentially returning tasks for further processing. Main processing consumes a shared budget; pending checks are drained even after the budget is exhausted. Inspired by the order-independence question for abelian networks~\cite{BondLevine2016}, we compare two loops that give opposite priorities to these stages (\cref{fig:case-feedback}) and ask whether scheduling affects completion or cost.

\begin{figure}[htbp]
\centering
\renewcommand{\arraystretch}{0.9}
\captionsetup{skip=4pt}
\begin{minipage}[t]{0.49\linewidth}
\centering\small
$\begin{array}[t]{@{}l@{}}
\text{\caseprogramtitle{main}{Main-processing priority}}\\[2pt]
\kw{while}\ (g)\ \{\\
\codeindent\kw{if}\ (\pvar{jobs1}>0\wedge\pvar{fuel}>0)\ \{\\
\codeindent\codeindent\pvar{jobs1}\mathrel{-}=1;\ \pvar{fuel}\mathrel{-}=1;\ \pvar{work1}\mathrel{+}=1;\\
\codeindent\codeindent\{\pvar{jobs2}\mathrel{+}=1\}\,[1/2]\,\{\kw{skip}\};\\
\codeindent\}\ \kw{else}\ \{\\
\codeindent\codeindent\pvar{jobs2}\mathrel{-}=1;\ \pvar{work2}\mathrel{+}=1;\\
\codeindent\codeindent\{\pvar{jobs1}\mathrel{+}=1\}\,[1/3]\,\{\kw{skip}\};\ \}\ \}
\end{array}$
\end{minipage}\hfill
\begin{minipage}[t]{0.49\linewidth}
\centering\small
$\begin{array}[t]{@{}l@{}}
\text{\caseprogramtitle{check}{Checking priority}}\\[2pt]
\kw{while}\ (g)\ \{\\
\codeindent\kw{if}\ (\pvar{jobs2}>0)\ \{\\
\codeindent\codeindent\pvar{jobs2}\mathrel{-}=1;\ \pvar{work2}\mathrel{+}=1;\\
\codeindent\codeindent\{\pvar{jobs1}\mathrel{+}=1\}\,[1/3]\,\{\kw{skip}\};\\
\codeindent\}\ \kw{else}\ \{\\
\codeindent\codeindent\pvar{jobs1}\mathrel{-}=1;\ \pvar{fuel}\mathrel{-}=1;\ \pvar{work1}\mathrel{+}=1;\\
\codeindent\codeindent\{\pvar{jobs2}\mathrel{+}=1\}\,[1/2]\,\{\kw{skip}\};\ \}\ \}
\end{array}$
\end{minipage}
\caption{Two priorities in the shared-budget feedback network. Both use $g\equiv(\pvar{jobs1}>0\wedge\pvar{fuel}>0)\vee\pvar{jobs2}>0$. Initially $\pvar{work1}=\pvar{work2}=0$; both queue lengths and the budget are free inputs.}
\label{fig:case-feedback}
\Description{Two side-by-side probabilistic loops give opposite priorities to main processing and checking. Main processing consumes shared fuel and may create a check; checking may return a task to main processing. Both drain pending checks after fuel is exhausted.}
\end{figure}

Both cost counters start at zero, while the initial queue lengths and budget remain arbitrary. SOOM synthesizes and certifies both kernels and establishes $\kernel{\caseloop{main}}=\kernel{\caseloop{check}}$, preserving the complete final state, including remaining tasks, unused budget, and both operation counts. The rational-input, nonrational-output witness in Appendix~\ref{app:feedback-nonrational} rules out an equivalent loop-free ReDiP specification for either loop, yet our method automatically verifies their equivalence (RQ2).

For inference, we retain both costs but care only whether all tasks are completed, rather than the exact remaining task count. Since $\pvar{jobs2}=0$ at every exit, completion is equivalent to $\pvar{jobs1}=0$. We therefore introduce a Boolean variable $\pvar{done}$, mapping successful exits ($\pvar{jobs1}=0$) to $\pvar{done}=1$ and unsuccessful exits ($\pvar{jobs1}\neq0$) to $\pvar{done}=0$, and obtain a new kernel:
\begin{equation*}
    \kernel{L}'\eeq \subst{\kernel{L}}{\statevar{\pvar{jobs1}}}{0}\,\statevar{\pvar{done}}
        +\bigl(\subst{\kernel{L}}{\statevar{\pvar{jobs1}}}{1}-\subst{\kernel{L}}{\statevar{\pvar{jobs1}}}{0}\bigr)~.
\end{equation*}
Here $\kernel{L}$ denotes the kernel after marginalizing $\pvar{fuel}$ and $\pvar{jobs2}$. This transformation is equivalent to appending a conditional assignment $\pvar{done}:=[\pvar{jobs1}=0]$ and marginalizing $\pvar{jobs1}$. Replacing the remaining-count marker with a Boolean marker preserves all input markers and simplifies inference without resynthesizing the loop.

We use correlated initial queue lengths and an independent geometric budget, represented by the nonrational PGF
\begin{equation}
    \gf{\mu}\eeq \frac{1}{(5-4\inputvar{\pvar{fuel}})
        \sqrt{5-2\inputvar{\pvar{jobs1}}-2\inputvar{\pvar{jobs2}}}}~.
    \label{eq:case-feedback-input}
\end{equation}
Write $\statevar{w_1},\statevar{w_2}$ for the markers of $\pvar{work1},\pvar{work2}$. Both loops yield the same exact joint distribution of cost and completion:
\begin{equation}
    \gf{\mu}\contract \kernel{L}'
    \eeq \statevar{\pvar{done}}\feedbackgf+
      \frac{(3-2\statevar{w_2})^{-1/2}-\feedbackgf}
           {5-2\statevar{w_1}(1+\statevar{w_2})}\,,
    \qquad
    \feedbackgf\eeq \sqrt{\frac{15-2\statevar{w_1}\statevar{w_2}}
       {75-20\statevar{w_2}-12\statevar{w_1}-22\statevar{w_1}\statevar{w_2}}}~.
    \label{eq:case-feedback-output}
\end{equation}
Inference takes 0.453\,s. Here the square-root branch satisfies $\feedbackgf(\zerovec)=1/\sqrt5$. The two terms describe completed workloads and budget exhaustion with unfinished tasks, respectively. In particular, $\Pr(\pvar{done}=1)=\sqrt{13/21}$. This case demonstrates exact inference from a correlated nonrational input, yielding a compact algebraic joint output (RQ1). Appendix~\ref{app:feedback-output} gives the input construction and complete final-state distribution. \qedT
\end{example}

\begin{example}[Bounded retransmission protocol~\cite{HelminkSellinkVaandrager1994}]
\label{ex:case-brp}
The bounded retransmission protocol (BRP) sends packets over an unreliable channel, abandoning transmission after $M$ failed attempts on a packet. Each attempt fails with probability $\ell$. \cref{fig:case-brp} compares an attempt-level implementation with a packet-level abstraction whose branch probabilities are unknown. We ask whether kernel equality can determine these probabilities while preserving transmission outcomes and costs.

\begin{figure}[htbp]
\centering
\renewcommand{\arraystretch}{0.9}
\captionsetup{skip=4pt}
\begin{minipage}[t]{0.39\linewidth}
\centering\small
$\begin{array}[t]{@{}l@{}}
\text{\caseprogramtitle{att}{Attempt-level implementation}}\\[2pt]
\kw{while}\ (n>0\wedge\pvar{fail}<M)\ \{\\
\codeindent\pvar{attempts}\mathrel{+}=1;\\
\codeindent\{n:=n-1;\ \pvar{sent}\mathrel{+}=1;\\
\codeindent\codeindent\pvar{fail}:=0\}\,[1-\ell]\\
\codeindent\{\pvar{fail}\mathrel{+}=1\};\ \}
\end{array}$
\end{minipage}\hfill
\begin{minipage}[t]{0.59\linewidth}
\centering\small
$\begin{array}[t]{@{}l@{}}
\text{\caseprogramtitle{pkt}{Packet-level abstraction}}\\[2pt]
\kw{while}\ (n>0\wedge\pvar{ok}=1)\ \{ \ \kw{choose}\ \{\\
\codeindent\codeindent q_1:\ \pvar{attempts}\mathrel{+}=1;\ n:=n-1;\ \pvar{sent}\mathrel{+}=1;\\
\codeindent\codeindent q_2:\ \pvar{attempts}\mathrel{+}=2;\ n:=n-1;\ \pvar{sent}\mathrel{+}=1;\\
\codeindent\codeindent q_3:\ \pvar{attempts}\mathrel{+}=3;\ n:=n-1;\ \pvar{sent}\mathrel{+}=1;\\
\codeindent\codeindent q_F:\ \pvar{attempts}\mathrel{+}=3;\ \pvar{ok}:=0; \ \}\ \}
\end{array}$
\end{minipage}
\caption{BRP implementation and packet abstraction ($M=3$ for equivalence). Initially $\pvar{fail}=0$ in $\caseloop{att}$, $\pvar{ok}=1$ in $\caseloop{pkt}$, and $\pvar{sent}=\pvar{attempts}=0$ in both; $n$ is a free input. The $\kw{choose}$ statement selects one branch with its indicated unconditional probability; the nonnegative weights sum to one.}
\label{fig:case-brp}
\Description{An attempt-level retry loop is compared with a choose program with four packet-level branches: success at attempts one, two, or three, and failure after three attempts.}
\end{figure}

For $M=3$, we compare $\caseloop{att}$ and $\caseloop{pkt}$ on the outputs $(n,\pvar{sent},\pvar{attempts})$ for arbitrary initial $n$, with initialization as in \cref{fig:case-brp}. SOOM synthesizes and certifies both kernels and recovers
\begin{equation}
    q_k\eeq (1-\ell)\ell^{k-1}\quad(k=1,2,3)\,,\qquad q_F\eeq \ell^3~.
    \label{eq:case-brp-relation}
\end{equation}
These conditions are necessary and sufficient for equivalence on every initial packet count and every $\ell\in[0,1]$, establishing that the inferred abstraction preserves both delivery outcomes and transmission costs (RQ2).

For inference, as in \cref{ex:case-feedback}, we retain the costs and map complete delivery ($n=0$) to a Boolean variable $\pvar{success}$, obtaining $\kernel{L}'=\subst{\kernel{L}}{\statevar{n}}{0}\statevar{\pvar{success}}+\bigl(\subst{\kernel{L}}{\statevar{n}}{1}-\subst{\kernel{L}}{\statevar{n}}{0}\bigr)$ without resynthesizing the loop. Write $\statevar{\pvar{att}}$ for the marker of $\pvar{attempts}$. With $M=3$, let $S=(1-\ell)\statevar{\pvar{sent}}\statevar{\pvar{att}}(1+\ell\statevar{\pvar{att}}+\ell^2\statevar{\pvar{att}}^2)$ encode successful transmission of one packet. For a Poisson workload with PGF $\gf{\mu}=e^{\lambda(\inputvar{n}-1)}$, contraction yields the exact joint output
\begin{equation*}
    \gf{\mu}\contract \kernel{L}'
       \eeq \statevar{\pvar{success}}e^{\lambda(S-1)}
          +\ell^3\statevar{\pvar{att}}^3\frac{1-e^{\lambda(S-1)}}{1-S}~.
\end{equation*}
The two terms describe complete delivery and aborted transmission, respectively, retaining both delivered-packet and attempt counts. Both implementations yield this distribution at $\ell=1/4,\lambda=3/2$. Inference takes 0.162\,s. In particular, the success probability is $e^{-\lambda\ell^3}$. This demonstrates reuse of the synthesized kernel for exact joint cost and reliability inference under an infinite-support workload (RQ1). Appendix~\ref{app:brp-program} gives the general formulas and additional validation. \qedT
\end{example}

Together, these cases yield exact joint distributions with algebraic nonrational and exponential representations, answering RQ1. For RQ2, ALOHA and BRP recover exact parameter relations, while the feedback network verifies a change of scheduling priority on arbitrary queues and budgets. ALOHA and the feedback network establish equivalence beyond loop-free ReDiP specifications, exceeding the scope of existing methods based on rational generating functions\cite{ChenKatoenKlinkenbergWinkler2022,KlinkenbergBlumenthalChenHaaseKatoen2024}.\footnote{These procedures provide general guarantees for rational generating functions. Some benchmarks involve nonrational closed forms, but equivalence checking in these cases relies on ad hoc use of the underlying computer algebra system to establish the required symbolic identities.}

\subsection{Automatic Kernel Synthesis}
\label{sec:synthesis-evaluation}

To answer RQ3, we select 30 benchmarks from three sources: 10 from the Prodigy benchmark suites~\cite{KlinkenbergBlumenthalChenHaaseKatoen2024,HaaseEtAl2026}, 11 from Diabolo~\cite{ZaiserMurawskiOng2025}, and 9 from our examples and case studies. The prefixes in \cref{tab:kernel-synthesis-results} identify these sources. The suite covers sampling algorithms, counter-based loops, random walks, communication protocols, and a feedback network. The suite includes free-input and fixed-entry instances, and several instances retain symbolic probabilities. 

\begin{table}[htbp]
    \centering
    \footnotesize
    \setlength{\tabcolsep}{5pt}
    \renewcommand{\arraystretch}{0.95}
    \caption{Kernel synthesis and certification times.}
    \label{tab:kernel-synthesis-results}
    \begin{tabular*}{\textwidth}{@{}>{\fontsize{9}{10}\selectfont}l@{\extracolsep{\fill}}*{3}{>{\fontsize{9}{10}\selectfont}r}@{}}
        \toprule
        \multirow{2}{*}[-0.5ex]{{\normalfont\footnotesize\bfseries benchmark}} & \multicolumn{3}{c}{\textbf{time\_(s)}} \\
        \cmidrule(l){2-4}
        & {\normalfont\footnotesize\bfseries generation} & {\normalfont\footnotesize\bfseries nonnegative} & {\normalfont\footnotesize\bfseries finite\_mass} \\
        \midrule
        \texttt{prodigy/faulty\_decrement} & \texttt{0.508} & \texttt{0.291} & \texttt{0.242} \\
        \texttt{prodigy/geometric\_counter} & \texttt{0.562} & \texttt{0.290} & \texttt{0.295} \\
        \texttt{prodigy/modulo\_geometric} & \texttt{6.225} & \texttt{0.345} & \texttt{0.239} \\
        \texttt{prodigy/dependent\_bernoulli} & \texttt{0.935} & \texttt{0.290} & \texttt{0.339} \\
        \texttt{prodigy/knuth--yao\_die} & \texttt{14.635} & \texttt{0.986} & \texttt{0.343} \\
        \texttt{prodigy/trivial\_iid} & \texttt{0.997} & \texttt{0.350} & \texttt{0.290} \\
        \texttt{prodigy/bit\_flip\_(no\_observe)} & \texttt{2.071} & \texttt{0.895} & \texttt{0.343} \\
        \texttt{prodigy/dueling\_cowboys} & \texttt{0.776} & \texttt{0.296} & \texttt{0.291} \\
        \texttt{prodigy/fast\_dice\_roller} & \texttt{117.272 (TO)} & \texttt{\textemdash} & \texttt{\textemdash} \\
        \texttt{prodigy/symmetric\_random\_walk} & \texttt{3.159} & \texttt{0.291} & \texttt{0.291}$^{\dagger}$ \\
        \midrule
        \texttt{diabolo/coupon\_collector\_(5)} & \texttt{9.218} & \texttt{1.050} & \texttt{0.243} \\
        \texttt{diabolo/c4b\_t303} & \texttt{7.705} & \texttt{1.553} & \texttt{0.399} \\
        \texttt{diabolo/linear01} & \texttt{0.942} & \texttt{0.451} & \texttt{0.337} \\
        \texttt{diabolo/fair\_biased\_coin} & \texttt{1.541} & \texttt{0.616} & \texttt{0.556} \\
        \texttt{diabolo/sub\_geom} & \texttt{0.622} & \texttt{0.567} & \texttt{0.295} \\
        \texttt{diabolo/cav\_example\_7} & \texttt{0.833} & \texttt{0.947} & \texttt{0.460} \\
        \texttt{diabolo/boolean\_resampling\_(ex4)} & \texttt{2.585} & \texttt{0.841} & \texttt{0.352} \\
        \texttt{diabolo/probabilistic\_toggle\_(ex3)} & \texttt{0.347} & \texttt{0.297} & \texttt{0.293} \\
        \texttt{diabolo/three-way\_simple\_loop} & \texttt{0.824} & \texttt{0.397} & \texttt{0.350} \\
        \texttt{diabolo/grid} & \texttt{117.271 (TO)} & \texttt{\textemdash} & \texttt{\textemdash} \\
        \texttt{diabolo/counted\_2d\_random\_walk} & \texttt{117.348 (TO)} & \texttt{\textemdash} & \texttt{\textemdash} \\
        \midrule
        \texttt{ours/geometric\_resample} & \texttt{3.061} & \texttt{0.295} & \texttt{0.400} \\
        \texttt{ours/fair\_game} & \texttt{0.784} & \texttt{0.343} & \texttt{0.299} \\
        \texttt{ours/simultaneous\_countdown} & \texttt{0.834} & \texttt{0.289} & \texttt{0.298} \\
        \texttt{ours/negative\_binomial\_sampling} & \texttt{0.678} & \texttt{0.351} & \texttt{0.288} \\
        \texttt{ours/alternating\_bernoulli} & \texttt{0.947} & \texttt{0.296} & \texttt{0.296} \\
        \texttt{ours/parametric\_bernoulli} & \texttt{1.065} & \texttt{0.297} & \texttt{0.294} \\
        \texttt{ours/aloha} & \texttt{3.286} & \texttt{0.460} & \texttt{0.349} \\
        \texttt{ours/bounded\_retransmission} & \texttt{0.945} & \texttt{0.351} & \texttt{0.290} \\
        \texttt{ours/shared\_budget\_network} & \texttt{6.068} & \texttt{2.452} & \texttt{0.735} \\
        \bottomrule
    \end{tabular*}
\end{table}

\cref{tab:kernel-synthesis-results} reports single-run times for candidate generation, nonnegativity certification, and finite-mass certification. Generation includes fixed-point synthesis and exit-kernel extraction. The time budget for candidate generation is 120\,s. TO denotes a generation timeout, a dash an unexecuted stage, and $\dagger$ a failed certification. The method completes all stages on 26 of the 30 instances, including all 9 of our examples. Among successful runs, generation takes 0.347--14.635\,s, with a median of 0.946\,s. Nonnegativity and finite-mass certification take at most 2.452\,s and 0.735\,s, respectively. The four remaining cases expose different limitations. \texttt{grid} has a rational occupation measure, but the bounded search times out. \texttt{fast\_dice\_roller} and the \texttt{counted\_2d\_random\_walk} have nonrational second-order occupation measures, outside our rational templates; both searches report timeouts. \texttt{symmetric\_random\_walk} passes nonnegativity checks but fails finite-mass certification: it terminates almost surely while having infinite expected running time. For RQ3, these results demonstrate effective synthesis and certification on the selected suite, while distinguishing search limitations from restrictions imposed by rational templates and finite occupation mass.

\section{Related Work}
\label{sec:related-work}

\paragraph{Exact inference.}
PSI~\cite{GehrMisailovicVechev2016}, SPPL~\cite{SaadRinardMansinghka2021}, and Dice~\cite{HoltzenVanDenBroeckMillstein2020} perform exact inference using symbolic integration, sum-product expressions, and weighted model counting, respectively. PSI covers mixed discrete--continuous programs, while Dice targets discrete inference. Their loop analyses rely on bounded unfolding. Beyond bounded computation, PERPL~\cite{ChiangMcDonaldShan2023} compiles recursive programs into polynomial equation systems, while Torres-Ruiz et al.~\cite{TorresRuizEtAl2024} study unbounded iteration over finite state spaces. For infinite-support distributions, Genfer~\cite{ZaiserMurawskiOng2023} uses automatic differentiation of PGFs, Geni~\cite{LiZhang2025Geni} compiles functional programs into generating-function expressions, and Gei{\ss}ler and Winkler~\cite{GeisslerWinkler2025} use weighted automata. Geni also supports stochastic iteration restricted to random sums of i.i.d. terms. For state-dependent loops, Haase et al.~\cite{HaaseEtAl2026} synthesize rational occupation measures for a fixed input distribution. We lift these to kernels representing all initial states and use D-finite contraction to infer nonrational outputs.

\paragraph{Equivalence of probabilistic programs.}
Chen et al.~\cite{ChenKatoenKlinkenbergWinkler2022} use second-order PGFs to decide equivalence between universally almost-surely terminating ReDiP loops with loop-free bodies and given loop-free specifications. Klinkenberg et al.~\cite{KlinkenbergBlumenthalChenHaaseKatoen2024} extend this approach to conditioning and parameter synthesis within user-supplied specification structures. Both methods can establish loop--loop equivalence through a common specification. Our rational kernels remove this intermediate specification and are strictly more expressive than loop-free ReDiP witnesses.

Relational methods connect executions through couplings. Probabilistic product programs~\cite{BartheGregoireHsuStrub2017} express coupling proofs, while Clutch~\cite{GregersenEtAl2024} supports asynchronous couplings for contextual equivalence of higher-order programs with mutable state. Albarghouthi and Hsu~\cite{AlbarghouthiHsu2018} synthesize couplings and relational invariants via constraints, requiring synchronization at loop heads (i.e., both loop guards agree at each coupled iteration). Our method instead compares independently synthesized semantic summaries, without constructing an execution correspondence. Among our equivalence examples, only Parameterized Bernoulli appears amenable to the proof rule of Albarghouthi and Hsu~\cite{AlbarghouthiHsu2018}. APEX~\cite{KieferEtAl2012} uses automata to check equivalence of open probabilistic programs over finite data types. Complementarily, Chatterjee et al.~\cite{ChatterjeeEtAl2024Refutation,ChatterjeeEtAl2025Conditioning} automatically refute equivalence of infinite-state programs by finding statistics that distinguish their output distributions.

\paragraph{Semantics of probabilistic programs.}
Kozen~\cite{Kozen1981} interprets programs as linear distribution transformers and loops as least fixed points; Klinkenberg et al.~\cite{klinkenberg2020generating} instantiate this semantics using PGFs. Occupation-based reasoning has roots in the Markov-chain approach of Sharir et al.~\cite{DBLP:journals/siamcomp/SharirPH84}. Expectation-transformer calculi~\cite{McIverMorgan2005} provide a dual, backward view. Other frameworks address Bayesian observations~\cite{BorgstromEtAl2013,DBLP:journals/toplas/OlmedoGJKKM18} and nested queries with recursion~\cite{ZhangAmin2022}; posterior normalization falls outside the linear operation captured by kernel contraction.

\paragraph{Probabilistic program verification.}
Quantitative invariant synthesis~\cite{BatzEtAl2023} and martingale-based analysis~\cite{ChakarovSankaranarayanan2013} bound expectations, probabilities, and running times; Feng et al.~\cite{FengChenSuKaminskiKatoenZhan2023} derive lower bounds even for possibly divergent programs. Resource bounds~\cite{NgoCarbonneauxHoffmann2018} and loop truncation~\cite{LinLiangFeng2025} establish finite expected runtimes, while other work proves almost-sure termination of parameterized concurrent systems under finitary fairness~\cite{LengalEtAl2017}. Our certificates require finite expected iteration counts from each initial state, a stronger property than almost-sure termination. Polar~\cite{MoosbruggerEtAl2022} uses recurrences to compute exact higher moments of loop variables, while GuBPI~\cite{BeutnerOngZaiser2022} and Diabolo~\cite{ZaiserMurawskiOng2025} provide guaranteed posterior bounds for recursive or loopy programs. Diabolo bounds entire discrete distributions using residual masses and eventually geometric bounds. Distributional invariants~\cite{ZilkenEtAl2026} and probabilistic separation logics such as Lilac~\cite{LiAhmedHoltzen2023} express distribution-level properties, including sampling correctness and independence. Distributional invariants constrain distributions at program points; occupation measures accumulate visits throughout execution.

\section{Conclusion, Limitations, and Future Work}
\label{sec:conclusion}

We presented probabilistic loop kernels, which capture a loop's distribution transformer through second-order occupation measures and provide a common basis for exact inference and equivalence verification. We developed a sound method for synthesizing rational kernels, with certification of nonnegativity and finite mass for every initial state. Kernel contraction enables exact inference of nonrational output distributions using D-finite series, while kernel equality supports automated (parameterized) equivalence checking beyond loop-free ReDiP specifications. Our implementation and case studies demonstrate the applicability of kernels to infinite-state probabilistic loops.

Our method has two main limitations. Nonnegativity certification relies on heuristics, as the underlying decision problem remains open even for univariate rational series~\cite{ouaknine2014positivity}. Rational occupation-measure templates also limit the loops for which we can synthesize kernels. Future work includes avoiding explicit nonnegativity checks and extending synthesis to more expressive closed forms. Another promising direction is to extend symbolic execution to D-finite generating functions to support more expressive operations. This class is closed under operations such as restriction by linear guards, which can be implemented through constructions similar to kernel contraction.

\begin{acks}
This work has been partially funded by the NSFC under grant No.\ 62572427, by
the ZJNSF Major Program (No.\ LD24F020013), by the Huawei Cooperation Project
(No.\ TC20250422031), by the CCF-Huawei Populus Grove Fund
(No.\ CCF-HuaweiSY202503), by the CASC Open Fund (No.\ LHCESET202502), by the
NSFC under grant No.\ 62402038 and 62192730, and by the Fundamental Research
Funds for the Central Universities of China (No.\ 226-2024-00140).
\end{acks}

\section*{Data-Availability Statement}
Our tool SOOM and all benchmarks are open source and available at
\url{https://anonymous.4open.science/r/SOOM-31E9}.

\bibliography{references}

@book{Wilf2006,
  author    = {Herbert S. Wilf},
  title     = {Generatingfunctionology},
  edition   = {3},
  publisher = {A K Peters},
  address   = {Wellesley, MA},
  year      = {2006},
  isbn      = {978-1-56881-279-3},
  url       = {https://www2.math.upenn.edu/~wilf/DownldGF.html}
}

@book{McIverMorgan2005,
  author       = {Annabelle McIver and
                  Carroll Morgan},
  title        = {Abstraction, Refinement and Proof for Probabilistic Systems},
  series       = {Monographs in Computer Science},
  publisher    = {Springer},
  year         = {2005}
}

@article{Kozen1981,
  author       = {Dexter Kozen},
  title        = {Semantics of Probabilistic Programs},
  journal      = {J. Comput. Syst. Sci.},
  volume       = {22},
  number       = {3},
  pages        = {328--350},
  year         = {1981}
}

@inproceedings{klinkenberg2020generating,
  author       = {Lutz Klinkenberg and
                  Kevin Batz and
                  Benjamin Lucien Kaminski and
                  Joost{-}Pieter Katoen and
                  Joshua Moerman and
                  Tobias Winkler},
  title        = {Generating Functions for Probabilistic Programs},
  booktitle    = {{LOPSTR}},
  series       = {Lecture Notes in Computer Science},
  volume       = {12561},
  pages        = {231--248},
  publisher    = {Springer},
  year         = {2020}
}

@inproceedings{ChenKatoenKlinkenbergWinkler2022,
  author       = {Mingshuai Chen and
                  Joost{-}Pieter Katoen and
                  Lutz Klinkenberg and
                  Tobias Winkler},
  title        = {Does a Program Yield the Right Distribution? - Verifying Probabilistic
                  Programs via Generating Functions},
  booktitle    = {{CAV} {(1)}},
  series       = {Lecture Notes in Computer Science},
  volume       = {13371},
  pages        = {79--101},
  publisher    = {Springer},
  year         = {2022}
}

@article{KlinkenbergBlumenthalChenHaaseKatoen2024,
  author       = {Lutz Klinkenberg and
                  Christian Blumenthal and
                  Mingshuai Chen and
                  Darion Haase and
                  Joost{-}Pieter Katoen},
  title        = {Exact Bayesian Inference for Loopy Probabilistic Programs using Generating
                  Functions},
  journal      = {Proc. {ACM} Program. Lang.},
  volume       = {8},
  number       = {{OOPSLA1}},
  pages        = {923--953},
  year         = {2024}
}

@article{FengChenSuKaminskiKatoenZhan2023,
  author       = {Shenghua Feng and
                  Mingshuai Chen and
                  Han Su and
                  Benjamin Lucien Kaminski and
                  Joost{-}Pieter Katoen and
                  Naijun Zhan},
  title        = {Lower Bounds for Possibly Divergent Probabilistic Programs},
  journal      = {Proc. {ACM} Program. Lang.},
  volume       = {7},
  number       = {{OOPSLA1}},
  pages        = {696--726},
  year         = {2023}
}

@inproceedings{HaaseEtAl2026,
  author       = {Darion Haase and
                  Kevin Batz and
                  Adrian Gallus and
                  Benjamin Lucien Kaminski and
                  Joost{-}Pieter Katoen and
                  Lutz Klinkenberg and
                  Tobias Winkler},
  title        = {Generating Functions Meet Occupation Measures: Invariant Synthesis
                  for Probabilistic Loops},
  booktitle    = {{ESOP} {(1)}},
  series       = {Lecture Notes in Computer Science},
  volume       = {16501},
  pages        = {314--343},
  publisher    = {Springer},
  year         = {2026}
}

@inproceedings{GordonHenzingerNoriRajamani2014,
  author       = {Andrew D. Gordon and
                  Thomas A. Henzinger and
                  Aditya V. Nori and
                  Sriram K. Rajamani},
  title        = {Probabilistic programming},
  booktitle    = {{FOSE}},
  pages        = {167--181},
  publisher    = {{ACM}},
  year         = {2014}
}

@inproceedings{GehrMisailovicVechev2016,
  author       = {Timon Gehr and
                  Sasa Misailovic and
                  Martin T. Vechev},
  title        = {{PSI:} Exact Symbolic Inference for Probabilistic Programs},
  booktitle    = {{CAV} {(1)}},
  series       = {Lecture Notes in Computer Science},
  volume       = {9779},
  pages        = {62--83},
  publisher    = {Springer},
  year         = {2016}
}

@article{HoltzenVanDenBroeckMillstein2020,
  author       = {Steven Holtzen and
                  Guy Van den Broeck and
                  Todd D. Millstein},
  title        = {Scaling exact inference for discrete probabilistic programs},
  journal      = {Proc. {ACM} Program. Lang.},
  volume       = {4},
  number       = {{OOPSLA}},
  pages        = {140:1--140:31},
  year         = {2020}
}

@inproceedings{ZaiserMurawskiOng2023,
  author       = {Fabian Zaiser and
                  Andrzej S. Murawski and
                  Chih{-}Hao Luke Ong},
  title        = {Exact Bayesian Inference on Discrete Models via Probability Generating
                  Functions: {A} Probabilistic Programming Approach},
  booktitle    = {NeurIPS},
  year         = {2023}
}

@article{ZaiserMurawskiOng2025,
  author       = {Fabian Zaiser and
                  Andrzej S. Murawski and
                  C.{-}H. Luke Ong},
  title        = {Guaranteed Bounds on Posterior Distributions of Discrete Probabilistic
                  Programs with Loops},
  journal      = {Proc. {ACM} Program. Lang.},
  volume       = {9},
  number       = {{POPL}},
  pages        = {1104--1135},
  year         = {2025}
}

@inproceedings{BartheGaboardiGregoireHsuStrub2016,
  author       = {Gilles Barthe and
                  Marco Gaboardi and
                  Benjamin Gr{\'{e}}goire and
                  Justin Hsu and
                  Pierre{-}Yves Strub},
  title        = {Proving Differential Privacy via Probabilistic Couplings},
  booktitle    = {{LICS}},
  pages        = {749--758},
  publisher    = {{ACM}},
  year         = {2016}
}

@inproceedings{BartheGregoireHsuStrub2017,
  author       = {Gilles Barthe and
                  Benjamin Gr{\'{e}}goire and
                  Justin Hsu and
                  Pierre{-}Yves Strub},
  title        = {Coupling proofs are probabilistic product programs},
  booktitle    = {{POPL}},
  pages        = {161--174},
  publisher    = {{ACM}},
  year         = {2017}
}

@article{GregersenEtAl2024,
  author       = {Simon Oddershede Gregersen and
                  Alejandro Aguirre and
                  Philipp G. Haselwarter and
                  Joseph Tassarotti and
                  Lars Birkedal},
  title        = {Asynchronous Probabilistic Couplings in Higher-Order Separation Logic},
  journal      = {Proc. {ACM} Program. Lang.},
  volume       = {8},
  number       = {{POPL}},
  pages        = {753--784},
  year         = {2024}
}

@article{LIPSHITZ1988373,
title = {The diagonal of a D-finite power series is D-finite},
journal = {Journal of Algebra},
volume = {113},
number = {2},
pages = {373-378},
year = {1988},
issn = {0021-8693},
doi = {https://doi.org/10.1016/0021-8693(88)90166-4},
url = {https://www.sciencedirect.com/science/article/pii/0021869388901664},
author = {L Lipshitz}
}

@article{ChyzakSalvy1998,
  author       = {Fr{\'{e}}d{\'{e}}ric Chyzak and
                  Bruno Salvy},
  title        = {Non-Commutative Elimination in Ore Algebras Proves Multivariate Identities},
  journal      = {J. Symb. Comput.},
  volume       = {26},
  number       = {2},
  pages        = {187--227},
  year         = {1998}
}

@article{HuangKauers2018,
    title = "D-finite Numbers",
    author = "Hui Huang and Manuel Kauers",
    year = "2018",
    month = aug,
    day = "1",
    doi = "10.1142/S1793042118501099",
    language = "English",
    volume = "14",
    pages = "1827--1848",
    journal = "International Journal of Number Theory",
    issn = "1793-7310",
    publisher = "World Scientific",
    number = "7",
}

@article{ChenKauersLiZhang2019,
  author       = {Shaoshi Chen and
                  Manuel Kauers and
                  Ziming Li and
                  Yi Zhang},
  title        = {Apparent singularities of D-finite systems},
  journal      = {J. Symb. Comput.},
  volume       = {95},
  pages        = {217--237},
  year         = {2019}
}

@book{Kauers2023,
  title={D-finite Functions},
  author={Kauers, Manuel},
  series={Algorithms and Computation in Mathematics},
  volume={30},
  year={2023},
  publisher={Springer}
}

@book{FlajoletSedgewick2009,
  author       = {Philippe Flajolet and
                  Robert Sedgewick},
  title        = {Analytic Combinatorics},
  publisher    = {Cambridge University Press},
  year         = {2009}
}

@book{AtiyahMacdonald1969,
  author       = {Michael Francis Atiyah and
                  I. G. MacDonald},
  title        = {Introduction to commutative algebra},
  publisher    = {Addison-Wesley-Longman},
  year         = {1969}
}

@book{BasuPollackRoy2006,
  author    = {Saugata Basu and Richard Pollack and Marie-Fran{\c c}oise Roy},
  title     = {Algorithms in Real Algebraic Geometry},
  edition   = {2},
  series    = {Algorithms and Computation in Mathematics},
  volume    = {10},
  publisher = {Springer},
  address   = {Berlin, Heidelberg},
  year      = {2006},
  doi       = {10.1007/3-540-33099-2}
}

@article{Roberts1975,
  author       = {Lawrence G. Roberts},
  title        = {{ALOHA} packet system with and without slots and capture},
  journal      = {Comput. Commun. Rev.},
  volume       = {5},
  number       = {2},
  pages        = {28--42},
  year         = {1975}
}

@article{BondLevine2016,
  author       = {Benjamin Bond and
                  Lionel Levine},
  title        = {Abelian Networks I. Foundations and Examples},
  journal      = {{SIAM} J. Discret. Math.},
  volume       = {30},
  number       = {2},
  pages        = {856--874},
  year         = {2016}
}

@inproceedings{HelminkSellinkVaandrager1994,
  author       = {Leen Helmink and
                  M. P. A. Sellink and
                  Frits W. Vaandrager},
  title        = {Proof-Checking a Data Link Protocol},
  booktitle    = {{TYPES}},
  series       = {Lecture Notes in Computer Science},
  volume       = {806},
  pages        = {127--165},
  publisher    = {Springer},
  year         = {1994}
}

@inproceedings{BohnenkampStokHermannsVaandrager2003,
  author       = {Henrik C. Bohnenkamp and
                  Peter van der Stok and
                  Holger Hermanns and
                  Frits W. Vaandrager},
  title        = {Cost-Optimization of the IPv4 Zeroconf Protocol},
  booktitle    = {{DSN}},
  pages        = {531--540},
  publisher    = {{IEEE} Computer Society},
  year         = {2003}
}

@article{DBLP:journals/corr/abs-1809-10756,
  author       = {Jan{-}Willem van de Meent and
                  Brooks Paige and
                  Hongseok Yang and
                  Frank Wood},
  title        = {An Introduction to Probabilistic Programming},
  journal      = {CoRR},
  volume       = {abs/1809.10756},
  year         = {2018}
}

@inproceedings{saheb1978probabilistic,
  author       = {Nasser Saheb{-}Djahromi},
  title        = {Probabilistic {LCF}},
  booktitle    = {{MFCS}},
  series       = {Lecture Notes in Computer Science},
  volume       = {64},
  pages        = {442--451},
  publisher    = {Springer},
  year         = {1978}
}

@article{scenic-mlj22,
  author       = {Daniel J. Fremont and
                  Edward Kim and
                  Tommaso Dreossi and
                  Shromona Ghosh and
                  Xiangyu Yue and
                  Alberto L. Sangiovanni{-}Vincentelli and
                  Sanjit A. Seshia},
  title        = {Scenic: a language for scenario specification and data generation},
  journal      = {Mach. Learn.},
  volume       = {112},
  number       = {10},
  pages        = {3805--3849},
  year         = {2023}
}

@article{DBLP:journals/toplas/OlmedoGJKKM18,
  author       = {Federico Olmedo and
                  Friedrich Gretz and
                  Nils Jansen and
                  Benjamin Lucien Kaminski and
                  Joost{-}Pieter Katoen and
                  Annabelle McIver},
  title        = {Conditioning in Probabilistic Programming},
  journal      = {{ACM} Trans. Program. Lang. Syst.},
  volume       = {40},
  number       = {1},
  pages        = {4:1--4:50},
  year         = {2018}
}

@book{Schrijver1986,
  author    = {Alexander Schrijver},
  title     = {Theory of Linear and Integer Programming},
  publisher = {John Wiley {\&} Sons},
  address   = {Chichester},
  year      = {1986},
  isbn      = {0-471-90854-1},
  url       = {https://ir.cwi.nl/pub/10206}
}

@article{DBLP:journals/siamcomp/SharirPH84,
  author       = {Micha Sharir and
                  Amir Pnueli and
                  Sergiu Hart},
  title        = {Verification of Probabilistic Programs},
  journal      = {{SIAM} J. Comput.},
  volume       = {13},
  number       = {2},
  pages        = {292--314},
  year         = {1984}
}

@article{Pitman_1977, 
  title={Occupation measures for Markov chains}, 
  volume={9}, 
  _DOI={10.2307/1425817}, 
  number={1}, 
  journal={Advances in Applied Probability}, 
  author={Pitman, J. W.}, 
  year={1977}, 
  pages={69–86}
}

@inproceedings{SaadRinardMansinghka2021,
  author       = {Feras A. Saad and
                  Martin C. Rinard and
                  Vikash K. Mansinghka},
  title        = {{SPPL:} probabilistic programming with fast exact symbolic inference},
  booktitle    = {{PLDI}},
  pages        = {804--819},
  publisher    = {{ACM}},
  year         = {2021}
}

@article{ChiangMcDonaldShan2023,
  author       = {David Chiang and
                  Colin McDonald and
                  Chung{-}chieh Shan},
  title        = {Exact Recursive Probabilistic Programming},
  journal      = {Proc. {ACM} Program. Lang.},
  volume       = {7},
  number       = {{OOPSLA1}},
  pages        = {665--695},
  year         = {2023}
}

@inproceedings{TorresRuizEtAl2024,
  author       = {Mateo Torres{-}Ruiz and
                  Robin Piedeleu and
                  Alexandra Silva and
                  Fabio Zanasi},
  title        = {On Iteration in Discrete Probabilistic Programming},
  booktitle    = {{FSCD}},
  series       = {LIPIcs},
  volume       = {299},
  pages        = {20:1--20:21},
  publisher    = {Schloss Dagstuhl - Leibniz-Zentrum f{\"{u}}r Informatik},
  year         = {2024}
}

@article{LiZhang2025Geni,
  author       = {Jianlin Li and
                  Yizhou Zhang},
  title        = {Compiling with Generating Functions},
  journal      = {Proc. {ACM} Program. Lang.},
  volume       = {9},
  number       = {{ICFP}},
  pages        = {830--854},
  year         = {2025}
}

@inproceedings{GeisslerWinkler2025,
  author       = {Dominik Gei{\ss}ler and
                  Tobias Winkler},
  title        = {Weighted Automata for Exact Inference in Discrete Probabilistic Programs},
  booktitle    = {{ICTAC}},
  series       = {Lecture Notes in Computer Science},
  volume       = {16237},
  pages        = {261--278},
  publisher    = {Springer},
  year         = {2025}
}

@inproceedings{AlbarghouthiHsu2018,
  author       = {Aws Albarghouthi and
                  Justin Hsu},
  title        = {Constraint-Based Synthesis of Coupling Proofs},
  booktitle    = {{CAV} {(1)}},
  series       = {Lecture Notes in Computer Science},
  volume       = {10981},
  pages        = {327--346},
  publisher    = {Springer},
  year         = {2018}
}

@article{ChatterjeeEtAl2024Refutation,
  author       = {Krishnendu Chatterjee and
                  Ehsan Kafshdar Goharshady and
                  Petr Novotn{\'{y}} and
                  Dorde Zikelic},
  title        = {Equivalence and Similarity Refutation for Probabilistic Programs},
  journal      = {Proc. {ACM} Program. Lang.},
  volume       = {8},
  number       = {{PLDI}},
  pages        = {2098--2122},
  year         = {2024}
}

@inproceedings{ChatterjeeEtAl2025Conditioning,
  author       = {Krishnendu Chatterjee and
                  Ehsan Kafshdar Goharshady and
                  Petr Novotn{\'{y}} and
                  Dorde Zikelic},
  title        = {Refuting Equivalence in Probabilistic Programs with Conditioning},
  booktitle    = {{TACAS} {(2)}},
  series       = {Lecture Notes in Computer Science},
  volume       = {15697},
  pages        = {279--300},
  publisher    = {Springer},
  year         = {2025}
}

@inproceedings{KieferEtAl2012,
  author       = {Stefan Kiefer and
                  Andrzej S. Murawski and
                  Jo{\"{e}}l Ouaknine and
                  Bj{\"{o}}rn Wachter and
                  James Worrell},
  title        = {{APEX:} An Analyzer for Open Probabilistic Programs},
  booktitle    = {{CAV}},
  series       = {Lecture Notes in Computer Science},
  volume       = {7358},
  pages        = {693--698},
  publisher    = {Springer},
  year         = {2012}
}

@article{BorgstromEtAl2013,
  author       = {Johannes Borgstr{\"{o}}m and
                  Andrew D. Gordon and
                  Michael Greenberg and
                  James Margetson and
                  Jurgen Van Gael},
  title        = {Measure Transformer Semantics for Bayesian Machine Learning},
  journal      = {Log. Methods Comput. Sci.},
  volume       = {9},
  number       = {3},
  year         = {2013}
}

@article{ZhangAmin2022,
  author       = {Yizhou Zhang and
                  Nada Amin},
  title        = {Reasoning about "reasoning about reasoning": semantics and contextual
                  equivalence for probabilistic programs with nested queries and recursion},
  journal      = {Proc. {ACM} Program. Lang.},
  volume       = {6},
  number       = {{POPL}},
  pages        = {1--28},
  year         = {2022}
}

@inproceedings{BatzEtAl2023,
  author       = {Kevin Batz and
                  Mingshuai Chen and
                  Sebastian Junges and
                  Benjamin Lucien Kaminski and
                  Joost{-}Pieter Katoen and
                  Christoph Matheja},
  title        = {Probabilistic Program Verification via Inductive Synthesis of Inductive
                  Invariants},
  booktitle    = {{TACAS} {(2)}},
  series       = {Lecture Notes in Computer Science},
  volume       = {13994},
  pages        = {410--429},
  publisher    = {Springer},
  year         = {2023}
}

@inproceedings{ChakarovSankaranarayanan2013,
  author       = {Aleksandar Chakarov and
                  Sriram Sankaranarayanan},
  title        = {Probabilistic Program Analysis with Martingales},
  booktitle    = {{CAV}},
  series       = {Lecture Notes in Computer Science},
  volume       = {8044},
  pages        = {511--526},
  publisher    = {Springer},
  year         = {2013}
}

@article{MoosbruggerEtAl2022,
  author       = {Marcel Moosbrugger and
                  Miroslav Stankovic and
                  Ezio Bartocci and
                  Laura Kov{\'{a}}cs},
  title        = {This is the moment for probabilistic loops},
  journal      = {Proc. {ACM} Program. Lang.},
  volume       = {6},
  number       = {{OOPSLA2}},
  pages        = {1497--1525},
  year         = {2022}
}

@inproceedings{BeutnerOngZaiser2022,
  author       = {Raven Beutner and
                  C.{-}H. Luke Ong and
                  Fabian Zaiser},
  title        = {Guaranteed bounds for posterior inference in universal probabilistic
                  programming},
  booktitle    = {{PLDI}},
  pages        = {536--551},
  publisher    = {{ACM}},
  year         = {2022}
}

@inproceedings{ZilkenEtAl2026,
  author       = {Daniel Zilken and
                  Kevin Batz and
                  Joost{-}Pieter Katoen and
                  Tobias Winkler},
  title        = {Verifying Sampling Algorithms via Distributional Invariants},
  booktitle    = {{FM} {(1)}},
  series       = {Lecture Notes in Computer Science},
  volume       = {16556},
  pages        = {259--278},
  publisher    = {Springer},
  year         = {2026}
}

@article{LiAhmedHoltzen2023,
  author       = {John M. Li and
                  Amal Ahmed and
                  Steven Holtzen},
  title        = {Lilac: {A} Modal Separation Logic for Conditional Probability},
  journal      = {Proc. {ACM} Program. Lang.},
  volume       = {7},
  number       = {{PLDI}},
  pages        = {148--171},
  year         = {2023}
}

@inproceedings{NgoCarbonneauxHoffmann2018,
  author       = {Van Chan Ngo and
                  Quentin Carbonneaux and
                  Jan Hoffmann},
  title        = {Bounded expectations: resource analysis for probabilistic programs},
  booktitle    = {{PLDI}},
  pages        = {496--512},
  publisher    = {{ACM}},
  year         = {2018}
}

@inproceedings{LinLiangFeng2025,
  author       = {Rongen Lin and
                  Hongjin Liang and
                  Xinyu Feng},
  title        = {Verifying Algorithmic Versions of the Lov{\'{a}}sz Local Lemma},
  booktitle    = {{ESOP} {(1)}},
  series       = {Lecture Notes in Computer Science},
  volume       = {15694},
  pages        = {379--407},
  publisher    = {Springer},
  year         = {2025}
}

@inproceedings{LengalEtAl2017,
  author       = {Ondrej Leng{\'{a}}l and
                  Anthony Widjaja Lin and
                  Rupak Majumdar and
                  Philipp R{\"{u}}mmer},
  title        = {Fair Termination for Parameterized Probabilistic Concurrent Systems},
  booktitle    = {{TACAS} {(1)}},
  series       = {Lecture Notes in Computer Science},
  volume       = {10205},
  pages        = {499--517},
  year         = {2017}
}

@article{DELESCOVES2025255,
title = {Positive moments forever: {U}ndecidable and decidable cases},
journal = {Linear Algebra Its Appl.},
volume = {722},
pages = {255--275},
year = {2025},
author = {Gemma {De les Coves} and Joshua Graf and Andreas Klingler and Tim Netzer}
}

@article{BauerFrinkKreckel2002,
  author       = {Christian Bauer and
                  Alexander Frink and
                  Richard Kreckel},
  title        = {Introduction to the GiNaC Framework for Symbolic Computation within
                  the {C++} Programming Language},
  journal      = {J. Symb. Comput.},
  volume       = {33},
  number       = {1},
  pages        = {1--12},
  year         = {2002}
}

@article{MeurerEtAl2017,
  author       = {Aaron Meurer and
                  Christopher P. Smith and
                  Mateusz Paprocki and
                  Ondrej Cert{\'{\i}}k and
                  Sergey B. Kirpichev and
                  Matthew Rocklin and
                  Amit Kumar and
                  Sergiu Ivanov and
                  Jason Keith Moore and
                  Sartaj Singh and
                  Thilina Rathnayake and
                  Sean Vig and
                  Brian E. Granger and
                  Richard P. Muller and
                  Francesco Bonazzi and
                  Harsh Gupta and
                  Shivam Vats and
                  Fredrik Johansson and
                  Fabian Pedregosa and
                  Matthew J. Curry and
                  Andy R. Terrel and
                  Step{\'{a}}n Roucka and
                  Ashutosh Saboo and
                  Isuru Fernando and
                  Sumith Kulal and
                  Robert Cimrman and
                  Anthony M. Scopatz},
  title        = {SymPy: symbolic computing in Python},
  journal      = {PeerJ Comput. Sci.},
  volume       = {3},
  pages        = {e103},
  year         = {2017}
}

@inproceedings{deMouraBjorner2008,
  author       = {Leonardo Mendon{\c{c}}a de Moura and
                  Nikolaj S. Bj{\o}rner},
  title        = {{Z3:} An Efficient {SMT} Solver},
  booktitle    = {{TACAS}},
  series       = {Lecture Notes in Computer Science},
  volume       = {4963},
  pages        = {337--340},
  publisher    = {Springer},
  year         = {2008}
}

@incollection{KauersJaroschekJohansson2015,
  author       = {Manuel Kauers and
                  Maximilian Jaroschek and
                  Fredrik Johansson},
  title        = {Ore Polynomials in Sage},
  booktitle    = {Computer Algebra and Polynomials},
  series       = {Lecture Notes in Computer Science},
  volume       = {8942},
  pages        = {105--125},
  publisher    = {Springer},
  year         = {2015}
}

@inproceedings{ouaknine2014positivity,
  author       = {Jo{\"{e}}l Ouaknine and
                  James Worrell},
  title        = {Positivity Problems for Low-Order Linear Recurrence Sequences},
  booktitle    = {{SODA}},
  pages        = {366--379},
  publisher    = {{SIAM}},
  year         = {2014}
}

@manual{sagemath,
    label        = {Sag95},
    author       = {{The Sage Developers}},
    title        = {{S}age{M}ath, the {S}age {M}athematics {S}oftware {S}ystem},
    url          = {https://www.sagemath.org},
    version      = {10.8.13},
    year         = {2026},
    note         = {DOI 10.5281/zenodo.6259615},
}

\clearpage
\appendix
\crefalias{section}{appendix}
\section*{Appendix}\label{sec:appendix}

\section{Kernel Contraction: Algorithm and Proof}
\label{app:kernel-contraction}

Algorithm~\ref{alg:kernel-contraction} constructs the finite representation asserted by \cref{thm:effective-kernel-contraction}. Its inputs satisfy that theorem's hypotheses, and the output is an annihilating system $A$ together with a finite map $I$ of determining initial coefficients.

\begin{algorithm}[H]
    \caption{Computing a finite representation of kernel contraction.}
    \label{alg:kernel-contraction}
    \small
    \begin{tabularx}{\linewidth}{@{}r@{\quad}X@{}}
        & \textbf{Input:} Effective D-finite representations of $\gf{\mu}$ and $\kernel{L}$. \\
        & \textbf{Output:} $(A,I)$, uniquely representing $G=\gf{\mu}\contract \kernel{L}$. \\
        \midrule
        1 & $H\gets\operatorname{PartialHadamard}(\gf{\mu},\kernel{L},\inputvars)$ \\
        2 & $A\gets\operatorname{SpecializeAnnihilator}(H,\inputvars=\onesvec)$ \\
        3 & $B\gets\operatorname{DeterminingIndices}(A)$ \\
        4 & $I\gets\emptyset$ \\
        5 & \textbf{for each} $\tau\in B$ \textbf{do} \\
        6 & \hspace*{1em}$h_\tau(t)\gets\coeff{\statevars^\tau}{H(t,\ldots,t,\statevars)}$ \\
        7 & \hspace*{1em}$q_\tau(t)\gets h_\tau(t)/(1-t)$ \\
        8 & \hspace*{1em}$(R_\tau,J_\tau)\gets\operatorname{PRecursiveRepresentation}(q_\tau)$ \\
        9 & \hspace*{1em}$I[\tau]\gets\operatorname{LimitSequence}(R_\tau,J_\tau)$ \\
        10 & \textbf{end for} \\
        11 & \textbf{return} $(A,I)$
    \end{tabularx}
\end{algorithm}

The specialization in line~2 is interpreted coefficientwise and handles singular specialization points as described below. The finite set $B$ in line~3 consists of coefficient indices. Since $\coeff{t^N}{q_\tau(t)}=\sum_{n=0}^N\coeff{t^n}{h_\tau(t)}$, line~8 produces a recurrence $R_\tau$ and sufficient finite initial terms $J_\tau$ for the coefficient partial sums. The constructor $\operatorname{LimitSequence}$ records the exact limit of the specified sequence as a symbolic constant; no numerical evaluation of the limit is required.

\restateEffectiveKernelContraction*

\begin{proof}
The effective Hadamard-product and specialization algorithms of Chyzak and Salvy~\cite{ChyzakSalvy1998} compute a D-finite annihilating system for $G$ from one for $H=\gf{\mu}\hadamard_{\inputvars}\kernel{L}$. Input markers are specialized to one successively. For operators differentiating only in output variables, clear denominators and remove common powers of the specialization factor before substitution. The coefficientwise convergence established in \cref{thm:kernel-contraction} then allows the annihilating equations to pass to the limit, including at a singular specialization point.

To select sufficient initial coefficients, fix a graded monomial order. The indicial-polynomial construction of Chen et al.~\cite[Proposition~5.3 and Theorem~5.6]{ChenKauersLiZhang2019} effectively yields a finite set $B\subseteq\Naturals^d$, where $d$ is the number of output variables, containing the exponent of the first nonzero term of every nonzero formal power-series solution of the computed system. Consequently, two solutions agreeing at all coefficients indexed by $B$ must coincide: otherwise their difference would have a first nonzero coefficient at an index in $B$.

For each $\tau\in B$, compute the D-finite series $h_\tau$, a recurrence for its coefficient partial sums, and the finite initial terms of that recurrence. \cref{eq:contraction-initial-values} represents the required coefficient as the limit of this sequence. Nonnegativity and the mass bound guarantee convergence, and \cref{thm:kernel-contraction} identifies the limit with $\coeff{\statevars^\tau}{G}$. Together with the preceding uniqueness argument, this proves soundness. All symbolic operations terminate, $B$ is finite, and recording each recurrence and its initial terms requires no numerical evaluation of the limit. Hence the procedure terminates on every input satisfying the hypotheses, proving completeness.
\end{proof}

\section{Proofs}
\label{app:automatic-kernel-synthesis}

\subsection{Coefficientwise Occupation Semantics}
\label{app:proof-coefficientwise-occupation}

\restateCoefficientwiseOccupation*

\begin{proof}
\cref{eq:lifted-transformer} and coefficientwise restriction give $\coeff{\inputvars^{\sigma}}{\liftloopstep(H)}=\loopstep\bigl(\coeff{\inputvars^{\sigma}}{H}\bigr)$ for every $H$. By \cref{eq:universal-input}, $\coeff{\inputvars^{\sigma}}{\univinput}=\statevars^\sigma$. Induction on $n$ yields $\coeff{\inputvars^{\sigma}}{\liftloopstep^{n}(\univinput)}=\loopstep^{n}(\statevars^\sigma)$. Coefficient extraction commutes with countable nonnegative sums, so Equations~\cref{eq:second-order-om} and~\cref{eq:occupation-measure} give the claim.
\end{proof}

\subsection{Kernel Adequacy}
\label{app:proof-kernel-adequacy}

\restateKernelAdequacy*

\begin{proof}
Note restriction commutes with extracting $\inputvars$-coefficients. \cref{thm:second-order-om} therefore gives $\coeff{\inputvars^{\sigma}}{\kernel{L}}=\restrict{\om{L}{\statevars^\sigma}}{\neg\varphi}$. By \cref{sec:prelim-om}, this equals $\sem{L}(\statevars^\sigma)$. Its mass deficit is the probability of nontermination from $\sigma$.
\end{proof}

\subsection{Universal Least-Fixed-Point Certificate}
\label{app:proof-universal-certificate}

\restateUniversalCertificate*

\begin{proof}
First, assume Conditions~1 and~2 and put $R_\sigma=\coeff{\inputvars^\sigma}{R}$. The residual $E_\sigma=R_\sigma-\bigl(\statevars^\sigma+\sem{C}(\restrict{R_\sigma}{\varphi})\bigr)$ is nonnegative by Condition~1 and has finite mass by Condition~2. Taking mass and using mass preservation of $C$ gives
\[
    \mass{E_\sigma}
    \eeq \mass{R_\sigma}-1-\mass{\restrict{R_\sigma}{\varphi}}
    \eeq \mass{\restrict{R_\sigma}{\neg\varphi}}-1~.
\]
Since $E_\sigma$ is nonnegative, its mass is zero if and only if $E_\sigma=0$. Thus Condition~3 is equivalent to $E_\sigma=0$ for every $\sigma$, which is exactly equality in Condition~1.

Under the three conditions, Park induction gives $\som{L}\coeffle R$. For each $\sigma$, the measure $O_\sigma=\coeff{\inputvars^{\sigma}}{\som{L}}$ therefore has finite mass. Since this holds for every initial state and the body preserves mass, $L$ terminates almost surely from every state. By \cref{thm:kernel-adequacy}, each exit measure $\restrict{O_\sigma}{\neg\varphi}$ has unit mass. Condition~3 and $\restrict{O_\sigma}{\neg\varphi}\coeffle\coeff{\inputvars^{\sigma}}{(\restrict{R}{\neg\varphi})}$ imply equality of these exit measures.

It remains to establish equality at continuing states. Fix $\sigma$ and set $H=\coeff{\inputvars^{\sigma}}{R}-O_\sigma$. This subtraction is well-defined by Condition~2. We have $H\coeffge0$ and $\restrict{H}{\neg\varphi}=0$. Write $\loopstep(M)=\sem{C}(\restrict{M}{\varphi})$. Subtracting the fixed-point equation for $O_\sigma$ from the superinvariant inequality for $\coeff{\inputvars^{\sigma}}{R}$ gives $H\coeffge \loopstep(H)$, hence $H\coeffge \loopstep^n(H)$ for every $n$. If $H$ assigned positive mass to some state $s$, almost-sure termination from $s$ would give an $n$ for which $\restrict{\loopstep^n(\statevars^s)}{\neg\varphi}$ has positive mass. Then $\restrict{\loopstep^n(H)}{\neg\varphi}$ would also have positive mass, contradicting $\restrict{H}{\neg\varphi}=0$. Thus $H=0$ for every $\sigma$, and $R=\som{L}$.
\end{proof}

\subsection{Correctness of Kernel Contraction}
\label{app:proof-kernel-contraction}

\restateKernelContractionCorrectness*

\begin{proof}
By \cref{thm:kernel-adequacy}, $\coeff{\inputvars^{\sigma}}{\kernel{L}}=\sem{L}(\statevars^\sigma)$. For each final state $\tau$, \cref{eq:dirac-decomposition} therefore gives
\begin{equation*}
    \coeff{\statevars^{\tau}}{(\gf{\mu}\contract \kernel{L})}
    \eeq \sum\nolimits_{\sigma\in \states}\mu(\sigma)
       \coeff{\statevars^\tau}{\sem{L}(\statevars^\sigma)}
    \eeq \coeff{\statevars^\tau}{\sem{L}(\gf{\mu}(\statevars))}~.
\end{equation*}
The loop semantics maps $\gf{\mu}(\statevars)$ to a PGF of mass at most $\mass{\gf{\mu}}$, so every coefficient of the contraction is finite and \cref{eq:kernel-contraction-correctness} follows. The argument also covers infinite-support inputs and possibly divergent loops.
\end{proof}

\subsection{Kernel Characterization of Loop Equivalence}
\label{app:proof-kernel-equivalence}

\restateKernelEquivalence*

\begin{proof}
Suppose $L_1\equiv L_2$. Each monomial $\statevars^\sigma$ is the PGF of a point mass, so \cref{thm:kernel-adequacy} gives $\coeff{\inputvars^{\sigma}}{\kernel{L_1}}=\sem{L_1}(\statevars^\sigma)=\sem{L_2}(\statevars^\sigma)=\coeff{\inputvars^{\sigma}}{\kernel{L_2}}$ for every $\sigma\in \states$. Hence the kernels are equal. Conversely, equality of the kernels and the same theorem imply equality of the output PGFs on every $\statevars^\sigma$. For any input subdistribution $\mu$, \cref{eq:dirac-decomposition} extends this equality to $\gf{\mu}$ by a monotone sum over $\sigma\in \states$. Thus $L_1\equiv L_2$.
\end{proof}

\subsection{Soundness of Symbolic Execution}
\label{app:proof-sound-symbolic-execution}

\cref{tab:redip-guards} gives the guard rules used by the ReDiP program operations in \cref{tab:redip-programs}. Here $\oneseries:=\sum_{\sigma\in\states}\statevars^\sigma=\prod_{x\in\progvars}(1-\statevar{x})^{-1}$ is the series with every coefficient equal to $1$, and $\hadamard$ denotes the coefficientwise Hadamard product in all state variables.

\begin{table}[htbp]
    \centering
    \footnotesize
    \setlength{\tabcolsep}{4pt}
    \renewcommand{\arraystretch}{1.2}
    \caption{ReDiP guards: syntax, mathematical semantics, and symbolic operations, where $x\in\progvars$, $n\in\Naturals$, and $p\in[0,1]$. The inputs are a series $F\in\fps{\ennreals}{\statevars}$ and a rational expression $R$ intended to represent $F$, with $f_\sigma=\coeff{\statevars^\sigma}{F}$. Symbolic operations are subject to the algebraic definedness conditions of \cref{sec:redip-rational-kernels}.}
    \label{tab:redip-guards}
\begin{tabularx}{\linewidth}{@{}>{\raggedright\arraybackslash}p{0.25\linewidth}>{\raggedright\arraybackslash}p{0.36\linewidth}>{\raggedright\arraybackslash}X@{}}
    \toprule
    $\varphi$ & $\restrict{F}{\varphi}$ & $\symguard{\varphi}(R)$ \\
    \midrule
    $\kw{true}$ & $F$ & $R$ \\
    $x<n$ & $\sum_{\sigma:\,\sigma(x)<n}f_\sigma\statevars^\sigma$ & $\sum_{j=0}^{n-1}\frac{\statevar{x}^j}{j!}\subst{\bigl(\partial_{\statevar{x}}^{\,j}R\bigr)}{\statevar{x}}{0}$ \\
    $\kw{flip}(p)$ & $pF$ & $pR$ \\
    $\neg\psi$ & $\bigl(\oneseries-\restrict{\oneseries}{\psi}\bigr)\hadamard F$ & $R-\symguard{\psi}(R)$ \\
    $\psi_1\wedge\psi_2$ & $\restrict{(\restrict{F}{\psi_1})}{\psi_2}$ & $\symguard{\psi_2}(\symguard{\psi_1}(R))$ \\
    \bottomrule
\end{tabularx}
\end{table}

\begin{lemma}[Soundness of symbolic execution on finite measures]
\label{lem:sound-symbolic-execution}
Let $C$ be a loop-free ReDiP program, and let $R$ be a rational closed form representing a nonnegative series $F$ with $\mass{F}<\infty$. Every step of $\symexec{C}(R)$ is algebraically defined and represents its corresponding mathematical operation. In particular,
\begin{equation}
    \symexec{C}(R)\eeq \sem{C}(F)~.
    \label{eq:sound-symbolic-execution}
\end{equation}
The guard operations likewise satisfy $\symguard{\psi}(R)=\restrict{F}{\psi}$ for every ReDiP guard $\psi$.
\end{lemma}

\begin{proof}
If $\mass{F}=0$, nonnegativity gives $F=0$, and all operations return zero. Otherwise, put $m=\mass{F}$. The normalized series $F/m$ is a PGF with rational closed form $R/m$. Closed-form preservation for loop-free ReDiP on PGFs~\cite[Theorem~1]{ChenKatoenKlinkenbergWinkler2022} establishes that the symbolic rules represent the mathematical semantics on this input. The Boolean guard rules in \cref{tab:redip-guards} compose restrictions, while $\kw{flip}(p)$ scales the input by $p$, so the same agreement holds for these guards. All rules are homogeneous in the input; multiplying the normalized computation by $m$ therefore yields \cref{eq:sound-symbolic-execution}.

This argument applies at every intermediate step. Guard restriction cannot increase mass, and loop-free statements preserve the mass of finite inputs. For example, a constant assignment sums the coefficients over the previous value of the assigned variable; these sums are bounded by the input mass. Thus its algebraic specialization agrees with the semantic marginalization, after cancellation of removable factors as specified in \cref{sec:redip-rational-kernels}.
\end{proof}

\subsection{Fixed-Input Output Certification}
\label{app:proof-fixed-input-symbolic-certificate}

\begin{lemma}[Fixed-input output certification]
\label{lem:fixed-input-symbolic-certificate}
Let $L=\kw{while}(\varphi)\{B\}$ have a state-predicate guard and a loop-free ReDiP body. Let $\mu$ be a finite nonnegative measure whose GF $\gf{\mu}$ is represented by a rational closed form $R_\mu$. Suppose a rational closed form $R$ represents a nonnegative series $F$ of finite mass and satisfies
\begin{equation*}
    R\eeq R_\mu+\symexec{B}\bigl(\symguard{\varphi}(R)\bigr)~.
\end{equation*}
Then $F$ satisfies the mathematical occupation equation, and its exit restriction is the exact output:
\begin{equation*}
    F\eeq \gf{\mu}+\sem{B}(\restrict{F}{\varphi})\,,
    \qquad \symguard{\neg\varphi}(R)\eeq \restrict{F}{\neg\varphi}\eeq \sem{L}(\gf{\mu})~.
\end{equation*}
\end{lemma}

\begin{proof}
The restriction $\restrict{F}{\varphi}$ is nonnegative and has mass at most $\mass{F}$. By \cref{lem:sound-symbolic-execution}, $\symexec{B}(\symguard{\varphi}(R))$ represents $\sem{B}(\restrict{F}{\varphi})$. Expanding the symbolic identity therefore gives the mathematical occupation equation. Since $B$ preserves the mass of finite measures, taking mass gives $\mass{F}=\mass{\mu}+\mass{\restrict{F}{\varphi}}$. Together with $\mass{F}=\mass{\restrict{F}{\varphi}}+\mass{\restrict{F}{\neg\varphi}}$ and finiteness, this implies $\mass{\restrict{F}{\neg\varphi}}=\mass{\mu}$. The finite fixed point thus satisfies the exact-output rule of Haase et al.~\cite[Theorem~6]{HaaseEtAl2026}, yielding $\restrict{F}{\neg\varphi}=\sem{L}(\gf{\mu})$. The guard part of \cref{lem:sound-symbolic-execution} identifies this restriction with the series represented by $\symguard{\neg\varphi}(R)$.
\end{proof}

\subsection{Universal Kernel Certification}
\label{app:proof-universal-symbolic-certificate}

\restateUniversalSymbolicCertificate*

\begin{proof}
Fix $\sigma\in \states$ and put $F_\sigma=\coeff{\inputvars^\sigma}{R}$. This coefficient is rational: it can be obtained by finitely many formal derivatives in $\inputvars$ followed by specialization at $\inputvars=\zerovec$. By assumption, it is nonnegative and has finite mass. The symbolic rules act only on state indeterminates and commute with extraction of an input coefficient. For constant assignments, the interchange with summation over the assigned variable is justified by the finite nonnegative coefficient sums in $F_\sigma$; the other rules commute formally. \cref{lem:sound-symbolic-execution} thus identifies the corresponding coefficient computation with the mathematical body semantics.

Extracting $\coeff{\inputvars^\sigma}{}$ from \cref{eq:universal-symbolic-certificate} therefore gives $F_\sigma=\statevars^\sigma+\sem{B}(\restrict{F_\sigma}{\varphi})$ for every $\sigma$. Hence $R=\univinput+\liftsem{B}(\restrict{R}{\varphi})$ is a mathematical fixed point. This equality implies the superinvariant condition in \cref{thm:universal-certificate}. Since $B$ preserves mass, taking mass coefficientwise gives $\mass{F_\sigma}=1+\mass{\restrict{F_\sigma}{\varphi}}$. Finiteness and the partition $\mass{F_\sigma}=\mass{\restrict{F_\sigma}{\varphi}}+\mass{\restrict{F_\sigma}{\neg\varphi}}$ therefore imply $\mass{\restrict{F_\sigma}{\neg\varphi}}=1$ for every $\sigma$. All three conditions of \cref{thm:universal-certificate} are thus satisfied, so $R=\som{L}$ and $\restrict{R}{\neg\varphi}=\kernel{L}$. The guard rules act coefficientwise as well, giving $\symguard{\neg\varphi}(R)=\restrict{R}{\neg\varphi}$.
\end{proof}

\subsection{Strict Expressiveness of Rational Loop Kernels}
\label{app:proof-rational-kernel-expressiveness}

\restateRationalKernelExpressiveness*

\begin{proof}
For (1), semantic equivalence gives $\kernel{L}=\liftsem{P}(\univinput)$. The universal input $\univinput$ is rational by~\cref{eq:universal-input}, and rational closed-form preservation for loop-free ReDiP extends to SOPs~\cite{ChenKatoenKlinkenbergWinkler2022}. Hence $\kernel{L}$ admits a rational closed form. For (2), take the loop from \cref{ex:nonrational-kernel-contraction}. Its guard is rectangular, its body consists of decrements and an increment, and its kernel is rational. Yet the rational probability input $\gf{\mu}=(3-\inputvar{a}-\inputvar{b})^{-1}$ yields an output whose restriction to $a=b=0$ has PGF $(9-4\statevar{c})^{-1/2}$. If a loop-free ReDiP program were equivalent to $L$, rational-input preservation~\cite{ChenKatoenKlinkenbergWinkler2022} would make its complete output PGF rational. Setting $\statevar{a}=\statevar{b}=0$ would then yield a rational series, contradicting this expression.
\end{proof}

\subsection{Coefficient-Field Invariance}
\label{app:proof-coefficient-field-invariance}

\restateCoefficientFieldInvariance*

\begin{proof}
The isomorphism $\iota$ preserves addition, subtraction, multiplication, and division by nonzero rational functions. Since it fixes every indeterminate, it also commutes with differentiation in $\statevars$ and with every defined rational substitution in these indeterminates. For the latter, choose a representation whose denominator remains nonzero under substitution; applying $\iota$ before or after the substitution gives the same quotient. Cancellation does not affect this conclusion because $\iota$ preserves rational identities.

We first prove the guard identity by induction on $\psi$. The rules for $\kw{true}$ and $\kw{flip}(p)$ use only the identity and scalar multiplication. The rule for $x<n$ is a finite sum of derivatives followed by specialization at $\statevar{x}=0$, so it commutes with $\iota$. Negation and conjunction follow by subtraction and composition, respectively.

We then induct on the loop-free program $C$. The identity for $\kw{skip}$ is immediate. Constant assignment uses multiplication by $\statevar{x}^n$ and specialization at $\statevar{x}=1$; truncated decrement uses specialization at $\statevar{x}=0$, subtraction, and division by $\statevar{x}$. For $x\mathrel{+}=\kw{iid}(D,y)$, the substitution $\statevar{y}\mapsto \statevar{y} d_D(\statevar{x})$ is unchanged by $\iota$, since $d_D$ has real coefficients and contains no input markers. Thus every primitive rule commutes with $\iota$. Sequential composition follows by composing the induction hypotheses, and conditionals follow from the guard identity, the branch hypotheses, and addition. This proves the commuting diagram on the stipulated domain of algebraically defined computations.
\end{proof}

\subsection{Template-Based Kernel Synthesis}
\label{app:proof-template-kernel-synthesis}

\begin{theorem}[Template-based kernel synthesis]
\label{thm:template-kernel-synthesis}
Let $L=\kw{while}(\varphi)\{B\}$ have a state-predicate guard and a loop-free ReDiP body, and let $I$ be a template of the form~\eqref{eq:kernel-template}. Suppose a valuation $\tau$ in $\ratfield{\Reals}{\inputvars}$ satisfies $\synconstraints{I}$. If $R=I[\tau]$ is a rational closed form representing a nonnegative series with $\mass{\coeff{\inputvars^\sigma}{R}}<\infty$ for every $\sigma\in \states$, then
\begin{equation*}
    \symguard{\neg\varphi}(R)\eeq \kernel{L}~.
\end{equation*}
\end{theorem}

\begin{proof}
The equations in $\synconstraints{I}$ set every coefficient of the cross-multiplied polynomial identity to zero. After applying $\tau$, that identity therefore holds over $\ratfield{\Reals}{\inputvars}$. The denominator conditions in $\synconstraints{I}$ ensure that every factor used to clear denominators is nonzero after instantiation and that each intermediate rational expression has a denominator nonzero at the joint origin. Thus the instantiated symbolic computation is algebraically defined, clearing denominators is reversible, and we obtain
\begin{equation*}
    R\eeq \univinput+\symexec{B}(\symguard{\varphi}(R))
\end{equation*}
in $\ratfield{\ratfield{\Reals}{\inputvars}}{\statevars}$. \cref{thm:coefficient-field-invariance} gives the same identity in $\ratfield{\Reals}{\inputvars,\statevars}$. The hypotheses on the expansion of $R$ and the mass of every input coefficient are precisely the remaining assumptions of \cref{thm:universal-symbolic-certificate}. That theorem yields $R=\som{L}$ and $\symguard{\neg\varphi}(R)=\kernel{L}$.
\end{proof}

\subsection{Coefficientwise Finite Mass}
\label{app:proof-coefficientwise-finite-mass}

\restateCoefficientwiseFiniteMass*

\begin{proof}
Put $H(\inputvars,t)=R(\inputvars,t,\ldots,t)=P/Q$ and $q(t)=Q(\zerovec,t)$. Write the nonnegative expansion of $R$ as $\sum_{\sigma,\eta}r_{\sigma,\eta}\inputvars^\sigma\statevars^\eta$, and set
\begin{equation*}
    h_\sigma(t)\eeq \coeff{\inputvars^\sigma}{H}
    \eeq \sum\nolimits_{m\geq0}\left(\sum\nolimits_{\eta:\,\eta_1+\cdots+\eta_d=m}
        r_{\sigma,\eta}\right)t^m~.
\end{equation*}
The inner sums are finite, so radial substitution is well-defined formally. Nonnegativity gives
\begin{equation*}
    \mass{\coeff{\inputvars^\sigma}{R}}
    \eeq \sum\nolimits_{m\geq0}\coeff{t^m}{h_\sigma(t)}
    \eeq \lim\nolimits_{t\uparrow1}h_\sigma(t)\,,
\end{equation*}
where the last expression denotes the nonnegative series evaluation, possibly infinite. Moreover, extracting an input coefficient by differentiation of $P/Q$ and evaluation at $\inputvars=\zerovec$ shows that
$h_\sigma\in\polyring{\Reals}{t,q(t)^{-1}}$. In particular, every $h_\sigma$ is rational and regular at $t=0$, and all its possible finite poles are zeros of $q$.

\emph{Sufficiency.}
Suppose $q(t)\neq0$ for all $t\in(0,1]$. Each rational function $h_\sigma$ is then regular throughout $[0,1]$. If its Taylor series had a finite radius of convergence $\rho\leq1$, Pringsheim's theorem~\cite[Theorem~IV.6]{FlajoletSedgewick2009} would make the positive real point $\rho$ a singularity, because its coefficients are nonnegative. This contradicts regularity on $[0,1]$. The radius is therefore greater than $1$, and the coefficient sum $\mass{\coeff{\inputvars^\sigma}{R}}$ is finite.

\emph{Necessity.}
Suppose every input coefficient has finite mass. Each $h_\sigma$ then converges absolutely on the closed unit disk and is analytic in its interior. Its rational continuation has no pole at $t=1$ either: the finite coefficient sum bounds $h_\sigma(t)$ as $t\uparrow1$, whereas a rational pole would be unbounded. Thus every $h_\sigma$ is regular at every real $r\in(0,1]$.

Fix such an $r$. We show that this simultaneous regularity prevents the jointly reduced denominator from vanishing at $(\zerovec,r)$. Consider the Noetherian local ring
\begin{equation*}
    \mathcal O\eeq \polyring{\Reals}{\inputvars,t}_{(\inputvar{1},\ldots,\inputvar{d},t-r)}\,,
    \qquad J\eeq (\inputvar{1},\ldots,\inputvar{d})\mathcal O~.
\end{equation*}
Its elements are rational functions admitting a denominator nonzero at $(\zerovec,r)$. For every $N\geq1$, the truncation
$H_{<N}=\sum_{\sigma_1+\cdots+\sigma_d<N}h_\sigma(t)\inputvars^\sigma$
belongs to $\mathcal O$, since its finitely many coefficient functions are regular at $r$. The formal identity $QH=P$ implies
\begin{equation*}
    P-QH_{<N}\in J^N\,,
    \qquad\text{hence}\qquad P\in Q\mathcal O+J^N~.
\end{equation*}
Indeed, the difference is a polynomial in $\inputvars$ with coefficients regular at $r$, and all its terms of total $\inputvars$-degree less than $N$ vanish. Krull's intersection theorem applied to the finite $\mathcal O$-module $\mathcal O/Q\mathcal O$ gives
$\bigcap_{N\geq1}J^N(\mathcal O/Q\mathcal O)=0$~\cite[Corollary~10.19]{AtiyahMacdonald1969}.
It follows that $P\in Q\mathcal O$. Thus $DP=QC$ for some polynomials $C,D\in\polyring{\Reals}{\inputvars,t}$ with $D(\zerovec,r)\neq0$. Since $P$ and $Q$ are coprime, unique factorization implies $Q\mid D$. Therefore $Q(\zerovec,r)\neq0$. As $r\in(0,1]$ was arbitrary, the required condition follows.
\end{proof}

\subsection{Parameterized Synthesis and Exact Finite-Mass Checking}
\label{app:parameterized-finite-mass}

For a loop $L(\params)$, template synthesis over $\ratfield{\Reals}{\inputvars,\params}$ produces a candidate $R_{\params}$ together with a constraint $\syncondition(\params)$ ensuring parameter admissibility, a rational closed form, and an algebraically defined symbolic fixed-point identity. This constraint retains the parameter conditions introduced during solving. Nonnegativity certification supplies a sufficient constraint $\nonnegcondition$, while finite-mass checking supplies $\fmcondition$. The certified parameter region is
\begin{equation*}
    \certcondition(\params)
    \dcoloneq \syncondition(\params)
      \wedge\nonnegcondition(\params)
      \wedge\fmcondition(\params)~.
\end{equation*}
For every valuation satisfying $\certcondition$, \cref{thm:universal-certificate} and \cref{thm:template-kernel-synthesis} establish UPAST of the instantiated loop and certify $R_{\params}=\som{L(\params)}$. The corresponding kernel is $\kernel{L(\params)}=\restrict{R_{\params}}{\neg\varphi_{\params}}$, where $\varphi_{\params}$ is the instantiated loop guard. Thus synthesis returns both a sound parameter region and a kernel formula valid throughout that region. Nonnegativity certification is incomplete, so this region need not contain every valuation for which the candidate is valid; excluded symbolic cases also require separate synthesis.

For two loops, intersecting their certified parameter regions with the kernel-equality constraint gives a sound region of equivalent parameter pairs, as required in \cref{sec:parameterized-loop-equivalence}.

The fixed-valuation criterion requires reduction after specializing the parameters. For example, the family $R_p(X)=1+p/(1-X)$ has nonnegative coefficients for $p\geq0$. Its generically reduced denominator $1-X$ would reject every valuation, although $R_0=1$ has finite mass. The following result accounts for such exceptional cancellations. Its exactness concerns finite mass under the stated nonnegativity assumption; it does not decide that assumption.

\begin{theorem}[Exact parameterized finite-mass checking]
\label{thm:parameterized-finite-mass}
Let $P,Q\in\polyring{\Reals}{\params,\inputvars,\statevars}$ have real algebraic coefficients, and set $R_{\boldsymbol a}=P_{\boldsymbol a}/Q_{\boldsymbol a}$ after parameter specialization. Let $D\subseteq\Reals^m$ be given by a semialgebraic formula with real algebraic coefficients, and suppose $Q_{\boldsymbol a}$ is not the zero polynomial for every $\boldsymbol a\in D$. One can effectively compute a quantifier-free semialgebraic formula $\fmcondition(\params)$ such that, for every $\boldsymbol a\in D$ for which $R_{\boldsymbol a}$ admits a formal expansion at the joint origin with nonnegative coefficients,
\begin{equation*}
    \fmcondition(\boldsymbol a)
    \quad\Longleftrightarrow\quad
    \forall\sigma\in \states:\ \mass{\coeff{\inputvars^\sigma}{R_{\boldsymbol a}}}<\infty~.
\end{equation*}
The characterization includes valuations at which specialization creates additional common factors in the numerator and denominator.
\end{theorem}

\begin{proof}
For each valuation covered by the statement, \cref{thm:coefficientwise-finite-mass} characterizes finite mass by the absence of zeros on $(0,1]$ in the denominator obtained after specialization, radial substitution, and reduction. We encode the existence of a suitable representation by a finite first-order formula over the reals. This avoids assuming that generic reduction remains valid after specialization.

Let $M$ bound the total degrees of $P$ and $Q$ in $(\inputvars,\statevars)$, excluding the parameters. Introduce polynomial templates $N,V\in\polyring{\Reals}{\inputvars,\statevars}$ and $A,B\in\polyring{\Reals}{\inputvars,t}$, all of total degree at most $M$, with real coefficient variables collected in $\boldsymbol c$. Write $W^{\mathrm{rad}}(\inputvars,t)=W(\inputvars,t,\ldots,t)$ for radial substitution. Consider the formula
\begin{equation*}
\begin{aligned}
    \Psi(\params)\dcoloneq D(\params)\ \wedge\
    \exists\boldsymbol c\;\bigl(&PV=QN
        \ \wedge\ V(\zerovec,\zerovec)\neq0\\
        &{}\wedge\ N^{\mathrm{rad}}B=V^{\mathrm{rad}}A
        \ \wedge\ B(\zerovec,0)\neq0\\
        &{}\wedge\ \forall t\,
        (0<t\leq1\ \Longrightarrow\ B(\zerovec,t)\neq0)\bigr)~.
\end{aligned}
\end{equation*}
Here the two polynomial identities abbreviate the finite systems obtained by equating coefficients in their respective indeterminates; $D(\params)$ denotes the formula defining $D$. Consequently, $\Psi$ is a first-order real-algebraic formula with finitely many variables and real algebraic coefficients. Effective quantifier elimination~\cite[Chapter~14]{BasuPollackRoy2006} computes an equivalent quantifier-free formula $\fmcondition$.

To prove soundness, fix a valuation $\boldsymbol a$ satisfying $\Psi$ and the nonnegativity assumption. Since $Q_{\boldsymbol a}\neq0$ and $V(\zerovec,\zerovec)\neq0$, the first identity gives $R_{\boldsymbol a}=N/V$, with a well-defined expansion at the origin. Radial substitution is therefore legitimate, and the second identity gives $R_{\boldsymbol a}(\inputvars,t,\ldots,t)=A/B$. This quotient need not be reduced. Its reduced denominator divides $B$, however, so it remains nonzero at $(\zerovec,t)$ for every $t\in(0,1]$. \cref{thm:coefficientwise-finite-mass} now yields finite mass for every input coefficient.

Conversely, suppose $R_{\boldsymbol a}$ has a nonnegative expansion and every input coefficient has finite mass. Reduce $P_{\boldsymbol a}/Q_{\boldsymbol a}$ to $N/V$. Because this rational function admits a formal power-series expansion at the origin, its reduced denominator satisfies $V(\zerovec,\zerovec)\neq0$. One way to see this is to use the local ring at the joint origin: truncating the formal series and applying Krull's intersection theorem to the quotient by $(V)$ gives $N\in(V)$ in that local ring. Coprimality then forces $V$ to be a unit there, as in the necessity proof of \cref{thm:coefficientwise-finite-mass}.

Reduction and specialization do not increase total degree, so $N$ and $V$ have degree at most $M$. Their radial substitutions have degree at most $M$ as well. Reduce $N^{\mathrm{rad}}/V^{\mathrm{rad}}$ to $A/B$; the resulting polynomials again have degree at most $M$, and $B(\zerovec,0)\neq0$. \cref{thm:coefficientwise-finite-mass} gives $B(\zerovec,t)\neq0$ for every $t\in(0,1]$. These four polynomials therefore witness $\Psi(\boldsymbol a)$. This construction specializes before each reduction, so it includes additional cancellations at exceptional parameter values.
\end{proof}

On any semialgebraic region where nonnegativity has already been certified, intersecting with $\fmcondition$ gives exactly the valuations with coefficientwise finite mass. This result does not classify parameters at which the supplied quotient has an identically zero specialized denominator; such valuations require a separately defined candidate.

\section{Additional Case-Study Details}
\label{app:case-studies}

The geometric distribution used in the programs has support $\Naturals$ and PGF $p/(1-(1-p)X)$. In the concrete inference runs reported below, outputs agree with independent reference formulas and have mass one.

\subsection{ALOHA: Complete Joint Output}
\label{app:aloha-output}

For the input of \cref{ex:case-aloha}, retain symbolic $\rho,r,d$. Let $s=1-r$ and
\begin{equation*}
    \xi\eeq \frac{\statevar{\pvar{served}}d\statevar{\pvar{slots}}}{1-(1-d)\statevar{\pvar{slots}}}\,,
    \qquad D\eeq \sqrt{1-4\rho rs\xi^2}\,,\qquad C\eeq \frac{2}{1+D}\,,
\end{equation*}
where the square-root branch satisfies $\evalat{D}{\xi=0}=1$. The complete contraction of~\cref{eq:case-aloha-kernel} is
\begin{equation*}
    \gf{\mu}\contract \kernel{L}
    \eeq (1-\rho)\left[
        1+\frac{\rho\xi}{D}
        \left(\frac{r\statevar{b}}{1-\rho r\xi C\statevar{b}}
             +\frac{s\statevar{a}}{1-\rho s\xi C\statevar{a}}\right)
    \right]~.
\end{equation*}
An additional productive-event run omits the slot update from \cref{fig:case-aloha}; its kernel and output follow by taking $\xi=\statevar{\pvar{served}}$, with $\rho,r$ as in \cref{ex:case-aloha}.

Certification rejects the non-progress points $(p,q)=(0,0),(1,1)$ for $a=b=1$, consistently with~\cref{eq:case-aloha-relation}.

\subsection{Feedback Network: Kernels and Complete Outputs}
\label{app:feedback}

For the programs in \cref{ex:case-feedback}, every main-processing step consumes one unit of fuel and creates at most one check. Hence an entry with budget $n$ and $k$ pending checks executes at most $2n+k$ loop iterations, giving occupation mass at most $2n+k+1$.

\subsubsection{Common kernel}
\label{app:feedback-kernel}

For compactness, write
\begin{equation*}
    S\eeq \statevar{w_1}\left(\frac12+\frac13\statevar{w_2}\right)\,,
    \qquad R\eeq \frac16\statevar{w_1}\statevar{w_2}~.
\end{equation*}
These encode a main-processing step together with its possible check: $S$ completes one task, whereas $R$ returns it to the first queue. Both consume one unit of fuel. When the second queue is initially empty, the common kernel is $\kernel{0}(\inputvar{\pvar{jobs1}})$, where
\begin{equation*}
    \kernel{0}(u)\eeq
    \frac{\displaystyle
        \frac{1-\inputvar{\pvar{fuel}}R}{1-\inputvar{\pvar{fuel}}\statevar{\pvar{fuel}}}
        +\frac{u\statevar{\pvar{jobs1}}}{1-u\statevar{\pvar{jobs1}}}}
    {1-\inputvar{\pvar{fuel}}R-u\inputvar{\pvar{fuel}}S}~.
\end{equation*}
To include arbitrary initial checks, define
\begin{equation*}
    \eta\eeq \frac{\inputvar{\pvar{jobs2}}\statevar{w_2}}
              {3-2\inputvar{\pvar{jobs2}}\statevar{w_2}}~.
\end{equation*}
The full kernel is
\begin{equation}
    \kernel{L}\eeq
    \frac{3}{3-2\inputvar{\pvar{jobs2}}\statevar{w_2}}
    \frac{\inputvar{\pvar{jobs1}}\kernel{0}(\inputvar{\pvar{jobs1}})-\eta \kernel{0}(\eta)}
         {\inputvar{\pvar{jobs1}}-\eta}~.
    \label{eq:app-feedback-kernel}
\end{equation}
The divided difference has a removable singularity; after cancellation, this is a rational closed form regular at the joint origin. One way to derive it is to drain the initial second queue first, counting each check and adding a task to the first queue with probability $1/3$, then apply $\kernel{0}$. The synthesized kernels of both priorities agree with~\cref{eq:app-feedback-kernel}. Setting all output indeterminates to one gives $\bigl((1-\inputvar{\pvar{jobs1}})(1-\inputvar{\pvar{jobs2}})(1-\inputvar{\pvar{fuel}})\bigr)^{-1}$, confirming mass one for every entry.

\subsubsection{Complete output for the correlated algebraic input}
\label{app:feedback-output}

The input in~\cref{eq:case-feedback-input} is constructed from a shared intensity $\Lambda$ with a Gamma distribution of shape and rate both $1/2$. Conditional on $\Lambda$, the initial queue lengths are independent $\operatorname{Poisson}(\Lambda)$ variables; marginalizing $\Lambda$ makes them positively correlated. Independently, the initial budget is $\operatorname{Geometric}(1/5)$. The latent intensity defines the discrete input distribution and is not a program variable.

For this $\gf{\mu}$, retain the remaining task count and budget in addition to the two costs. With $\feedbackgf$ from \cref{eq:case-feedback-output}, put
\begin{equation*}
    D\eeq \sqrt{5-\frac43\statevar{w_2}
       -\left(2+\frac23\statevar{w_2}\right)\statevar{\pvar{jobs1}}}~.
\end{equation*}
The square roots use the branches $\feedbackgf(\zerovec)=1/\sqrt5$ and $D(\zerovec)=\sqrt5$. The complete output is
\begin{equation*}
    G_{\mathrm{full}}\eeq \gf{\mu}\contract \kernel{L}
    \eeq \frac{\feedbackgf}{5-4\statevar{\pvar{fuel}}}
     +\frac{2(3+\statevar{w_2})\statevar{\pvar{jobs1}}\feedbackgf^2}
      {(15-2\statevar{w_1}\statevar{w_2})D(1+D\feedbackgf)}~.
\end{equation*}
The first term describes completion with a possibly unused budget; the second describes budget exhaustion with unfinished tasks. The second queue is empty at every exit. Applying the projection described in \cref{ex:case-feedback} recovers \cref{eq:case-feedback-output}.

\subsubsection{A rational-input witness against loop-free specifications}
\label{app:feedback-nonrational}

To establish the expressiveness claim in \cref{ex:case-feedback}, we use the same kernels with a second input. Let $\Pr(M=m)=2^{-m-1}$, set $\pvar{jobs1}=M$, $\pvar{fuel}=2M$, and initially set the second queue and both costs to zero. This allocates two units of shared budget per initial task and has the rational PGF
\begin{equation*}
    \gf{\nu}\eeq \frac{1}{2-\inputvar{\pvar{jobs1}}\inputvar{\pvar{fuel}}^2}~.
\end{equation*}
Let $G_\nu=\gf{\nu}\contract\kernel{L}$. Its restriction to exact-budget completion, after marginalizing the checking cost, is
\begin{equation}
    \evalat*{G_\nu}{\statevar{\pvar{jobs1}}=\statevar{\pvar{fuel}}=0,\,\statevar{w_2}=1}
    \eeq \frac14\left(1+\frac{1}{\sqrt{1-5\statevar{w_1}^2/18}}\right)~.
    \label{eq:app-feedback-nonrational}
\end{equation}
The square root has constant term $1$. For $M=m\geq1$, each unit of fuel completes a task with probability $5/6$ or returns it with probability $1/6$. Completing the $m$th task on the $2m$th main-processing step therefore has probability $\binom{2m-1}{m-1}(5/6)^m(1/6)^m$. Summing against $2^{-m-1}$, together with the empty input, yields~\cref{eq:app-feedback-nonrational}. This is an unnormalized event slice. The quadratic under its square root has two simple roots, so the slice, and hence the full output, is nonrational. Rational-input preservation for loop-free ReDiP~\cite{ChenKatoenKlinkenbergWinkler2022} excludes any equivalent loop-free ReDiP program on the stated entries and full observations. This argument uses $\gf{\nu}$, independently of the nonrational input in the main inference experiment.

\subsection{BRP: Packet Abstractions and Output Distributions}
\label{app:brp-program}

The packet-level inference implementation realizes \cref{fig:case-brp} using three nested choices with success probability $1-\ell$, yielding unconditional branch weights $(1-\ell),(1-\ell)\ell,(1-\ell)\ell^2,\ell^3$.
A negative test changes only the $q_F$ branch's cost to $4$, with $\ell=1/4$ and branch weights from~\cref{eq:case-brp-relation}. The tool detects inequivalence: from $n=1$, the original produces $\pvar{sent}=0,\pvar{attempts}=3$ with probability $1/64$, whereas the modified program assigns this event probability zero.

For any retry limit $M\geq1$, write $\statevar{\pvar{att}}$ for the marker of $\pvar{attempts}$ and define the successful and failed single-packet contributions
\begin{equation*}
    S_M\eeq (1-\ell)\statevar{\pvar{sent}}\statevar{\pvar{att}}
      \sum\nolimits_{j=0}^{M-1}(\ell\statevar{\pvar{att}})^j\,,
    \qquad B_M\eeq (\ell\statevar{\pvar{att}})^M~.
\end{equation*}
The observation kernel used in \cref{ex:case-brp} and its contraction with $\gf{\mu}=e^{\lambda(\inputvar{n}-1)}$ have the forms
\begin{equation*}
    \begin{aligned}
    \kernel{L}'&\eeq \frac{\statevar{\pvar{success}}}{1-\inputvar{n}S_M}
          +\frac{\inputvar{n}B_M}{(1-\inputvar{n})(1-\inputvar{n}S_M)}\,,\\
    \gf{\mu}\contract \kernel{L}'
       &\eeq \statevar{\pvar{success}}e^{\lambda(S_M-1)}
          +B_M\frac{1-e^{\lambda(S_M-1)}}{1-S_M}~.
    \end{aligned}
\end{equation*}
The quotient has removable value $\lambda$ at $S_M=1$. Setting the cost markers to one gives $\Pr(\pvar{success}=1)=e^{-\lambda\ell^M}$.

Besides the two $M=3$ runs in \cref{ex:case-brp}, we run the attempt-level program with $M=10,\ell=1/1000,\lambda=8{,}000{,}000$. Contraction handles this Poisson workload symbolically, without enumerating initial states.

\end{document}